\documentclass[aps,prd,reprint,preprintnumbers,superscriptaddress,nofootinbib,longbibliography,floatfix]{revtex4-1}

\usepackage[utf8]{inputenc}
\usepackage[T1]{fontenc}
\usepackage{lmodern}
\usepackage[toc,page]{appendix}
\usepackage{microtype}
\usepackage[dvipsnames]{xcolor}
\usepackage{mathtools}

\usepackage{placeins}
\usepackage[caption=false]{subfig}
\usepackage{amsfonts}
\usepackage{hyperref}
\hypersetup{
  colorlinks=true,
  citecolor=blue,
  linkcolor=blue,
  urlcolor=blue
}
\usepackage{float}

\usepackage{verbatim}
\usepackage{amsmath}
\usepackage{physics}
\usepackage{amssymb}
\usepackage{multirow}
\usepackage{slashed}
\usepackage{booktabs} % for \toprule, \midrule, \bottomrule

\usepackage{color}
\definecolor{mit-red}{rgb}{0.64,.12,0.2}
\definecolor{darkred}{rgb}{1.0,0.1,0.1}
\definecolor{darkgreen}{rgb}{0.1,0.7,0.1}
\definecolor{darkblue}{rgb}{0.1,0.1,1.0}
\definecolor{pink}{rgb}{1.0, 0.0, 0.67}

\usepackage{amsmath}

\DeclareRobustCommand{\Sec}[1]{Sec.~\ref{sec:#1}}

\DeclareRobustCommand{\App}[1]{App.~\ref{app:#1}}

\DeclareRobustCommand{\Tab}[1]{Table~\ref{tab:#1}}

\DeclareRobustCommand{\Fig}[1]{Fig.~\ref{fig:#1}}

\DeclareRobustCommand{\Eq}[1]{Eq.~(\ref{eq:#1})}
\DeclareRobustCommand{\Eqs}[2]{Eqs.~(\ref{eq:#1}) and (\ref{eq:#2})}
\DeclareRobustCommand{\Reference}[1]{Ref.~\cite{#1}}

\def\cO{\mathcal{O}}

\def\bE{\mathbb{E}}

\def\cL{\mathcal{L}}

\def\sig{\text{Sig}}
\def\bkg{\text{Bkg}}
\def\var{\text{Var}}
\def\SPD{\text{SPD}}

\newcommand{\method}{{Weight-and-C}}

\begin{document}

\title{\method{}: Getting More Power from Bump Hunts for (Almost) Free}

\preprint{MIT-CTP/6183}

\author{Rikab Gambhir}
\email{gambhirb@ucmail.uc.edu}
\affiliation{Department of Physics, University of Cincinnati, Cincinnati, Ohio 45221, USA}

\author{Radha Mastandrea}
\email{rmastand@uchicago.edu}
\affiliation{Enrico Fermi Institute, The University of Chicago, Chicago, IL 60637, USA}
\affiliation{Data Science Institute, The University of Chicago, Chicago, IL 60637, USA}

\author{Jesse~Thaler}
\email{jthaler@mit.edu}
\affiliation{Center for Theoretical Physics -- a Leinweber Institute, Massachusetts Institute of Technology, Cambridge, MA 02139, USA}
\affiliation{Institut des Hautes \'Etudes Scientifiques, 91440 Bures-sur-Yvette, France}
\affiliation{Institut de Physique Th\'eorique, CEA Paris-Saclay, 91191 Gif-sur-Yvette, France}
\affiliation{The NSF Institute for Artificial Intelligence and Fundamental Interactions}

\begin{abstract}
Many new physics searches in collider physics reduce to the question: \emph{is there a bump or not?}
Traditional ``Cut-and-Count'' bump hunts cut on a function $f(x)$ of signal-vs-background discriminating features $x$ in the hopes of enriching a signal and improving the chances of finding the signal through a binned Poissonian likelihood test.
We show that there is a better use of the discriminating function $f(x)$: as an \emph{event weight} rather than a cut.
We formalize the idea of event weighting within the context of anomaly detection as ``\method{}'', highlighting two desirable properties.
First, \method{} is \emph{calibrated} and therefore gives reliable $p$-values out of the box; it is not subject to miscalibration effects that Cut-and-Count analyses may have under too-strict selection cuts.
Second, \method{} is \emph{at least as powerful} as Cut-and-Count analyses as the discriminator $f(x)$ approaches the signal-to-background likelihood ratio, and it is still powerful even when the likelihood ratio is only an approximation.
This weighting method can be easily applied to any Cut-and-Count analysis with no additional network training or calibration required.
We show that \method{} outperforms standard Cut-and-Count analyses on a set of anomaly detection tasks, including toy experiments and the LHC Olympics dataset, to extract calibrated significances.

\end{abstract}

\maketitle
{\small
\tableofcontents
}

\section{Introduction}

\begin{figure*}[t!]
    \centering
    \includegraphics[width=0.95\linewidth]{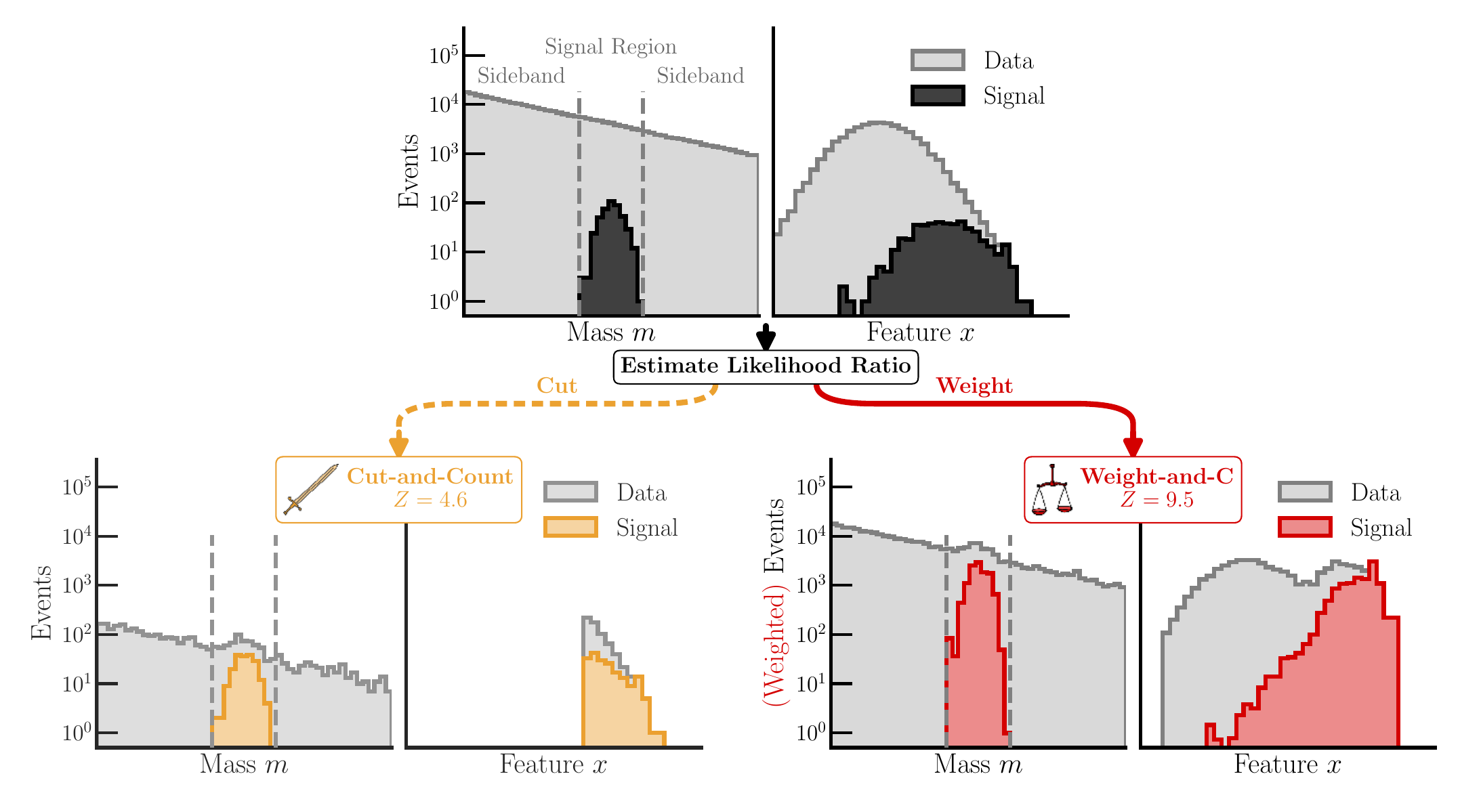}
    \caption{A schematic of the \method{} procedure as applied to bump hunting in particle physics. We are interested in looking for localized resonances in a mass feature $m$ above the Standard Model background. Standard Cut-and-Count analyses approximate signal-to-background likelihood ratios $\hat{\ell}(x)$ as a function of auxiliary features $x$ and cut on them to elevate the signal-to-background ratio. Our method \method{} reweights events by $\hat{\ell}(x)$, leading to a more powerful test that is guaranteed to be asymptotically calibrated.}
    \label{fig:schematic}
\end{figure*}

The most common discovery route in particle physics is to search for new resonances not predicted by the Standard Model~\cite{Harris:2011bh, Collins:2018epr, Collins:2019jip,ATLAS:2019erb,   ATLAS:2019fgd, CMS:2019gwf,  ATLAS:2020iwa,CMS:2021ctt, ATLAS:2023azi,ATLAS:2023ixc, CMS:2024nsz, ATLAS:2025obc}.
These resonances would present as excesses, or \textit{bumps}, of some signal process above the expected background process in a particular dataset~\cite{Choudalakis:2011qn}, as in the discoveries of the $J/\psi$~\cite{E598:1974sol, SLAC-SP-017:1974ind}, the $\Upsilon$ \cite{E288:1977xhf}, the $Z$~\cite{UA1:1983mne, UA2:1983mlz}, and the Higgs boson~\cite{ATLAS:2012yve, CMS:2012qbp}.
Observing these bumps is challenging for rare signals, so the approach often taken is to filter out as many background events as possible in order to make the signal bump proportionally more visible.
These \textit{Cut-and-Count} analyses are conceptually straightforward and theoretically sound, but we identify three avenues for improvement.
First, a Cut-and-Count typically filters out a large number of events, which can lower the potential statistical significance of bumps.
Second, analyses may become miscalibrated if cuts reduce the statistics of the dataset to below the asymptotic limit, making it difficult to read off a reliable $p$-value for a signal.
Finally, the choice of the optimal cut threshold is usually not obvious, which often requires that we choose a small number of thresholds and hope that one of them will be close to optimal.

In this paper, we introduce a method called ``\method{}'' a drop-in upgrade to Cut-and-Count analyses to address these issues.
We show a schematic of the \method{} method in \Fig{schematic}.
Our method exchanges cutting on machine-learned signal-to-background ratios~\cite{Metodiev:2017vrx, Collins:2018epr} for \emph{weighting} by these ratios, and thus it requires no choice of threshold. 
%
% %
Each event $x$ is assigned a scalar weight $w(x)$, and we work with the per-bin-sum-of-weights $W = \sum_i w(x_i)$~\cite{Bohm:2013gla} rather than the raw bin count.
We will demonstrate two things:
\begin{enumerate}
    \item The weighted profile-likelihood test statistic is calibrated, and it asymptotically follows the expected $\frac{1}{2}\delta + \frac{1}{2}\chi^2$ distribution guaranteed by Wilks' theorem~\cite{Wilks:1938dza,Chernoff:1954,Self:1987}. This enables the automatic extraction of $p$-values without generating expensive pseudoexperiments.
    \item The weighted analysis is at least as powerful as the equivalent Cut-and-Count analysis with a classifier. We show that using the classifier to estimate the optimal weights based on the signal-to-background likelihood ratio~\cite{NP}, $w \approx \ell \equiv \frac{p_\sig}{p_\bkg} $, leads to a theoretically-calculable improvement in significance. 
\end{enumerate}
The weighted analysis is a strict generalization of the ordinary Cut-and-Count: setting $w(x)$ to take values of either zero or unity recovers it exactly.

Using weights to increase signal significances is not a new concept for particle physics~\cite{Barlow:1986ek, Atwood:1991ka, Diehl:1993br}.
In the Higgs boson discovery, events were weighted by a function of their expected signal-to-background ratio to display the diphoton mass spectrum~\cite{ATLAS:2012yve, CMS:2012qbp}, though not to report the discovery significance.
Ref.~\cite{Freytsis_2010} adapted the Matrix Element Method \cite{Kondo:1988yd, Kondo:1991dw} to determine that the best event weight to maximize signal significances is the true signal-to-background likelihood ratio in the context of dark force detection at electron-proton-collisions.
Ref.~\cite{Gambhir_2025} applied an earlier version of \method{} to ``rediscover'' the upsilon resonances in the CMS Open Data~\cite{ODPortal}, though without explicit theoretically calculated guarantees about its calibration and power.
Ref.~\cite{yang2026continuouseventweightingresonance} also considered the signal-to-background likelihood ratio as an event weight, and they applied it to the CMS Open Data in the $H \rightarrow \gamma \gamma$ channel. 
The method \method{} that we present is a modified version of the weighting method presented in Ref.~\cite{Gambhir_2025}.
Our extensions place \method{} on solid theoretical grounding for powerful, well-calibrated bump hunts.

In \Sec{review}, we review the statistics behind the standard Poissonian bump hunt and Cut-and-Count experiments.
In \Sec{new_method}, we introduce \method{} and derive statements about its calibration and power.
In \Sec{toy_experiments}, we explore \method{} on toy bump hunt datasets, and we compare its performance to the Cut-and-Count analysis.
In \Sec{lhco_example}, we repeat the comparison studies on a more realistic example of simulated particle collision data: the LHC Olympics R\&D dataset~\cite{Kasieczka:2021xcg, LHCOlympics}.
We conclude in \Sec{conclusions}. 
Further derivations, discussions, and supplemental plots may be found in the Appendices.

\section{Review: Bump Hunts}\label{sec:poisson}
\label{sec:review}

We begin by reviewing the ordinary one-dimensional bump hunt with an eye towards how \method{} will modify this standard pipeline.
First, we present a generic bump hunt, and then we discuss weakly-supervised Cut-and-Count analyses as a special case.\footnote{Much of what we will say will also apply straightforwardly to supervised analyses. We adopt the language of anomaly detection because it is the ``hardest'', most generalized version of a bump hunt.}
The purpose of this section is pedagogical and to fix notation used throughout this paper.

\subsection{Hypothesis Tests}

Our goal is to determine whether a given dataset is more compatible with a single smooth background or a localized excess of events upon a smooth background.
Let $m$ be the variable in which the signal may be localized.
We bin its range into $M_{\rm  Bins}$ bins, designate a contiguous block of $M_{\rm SR}$ bins as the \emph{signal region} (SR) where we expect the signal to be, and call the remaining $M_{\rm Bins} - M_{\rm SR} \equiv M_{\rm SB}$ bins the \emph{sidebands} (SB), where no signal is expected. 
In each bin $b$ we observe a count $N_b$, which we model as a Poisson process with mean $\lambda_b = \lambda(m_b)$. 
Throughout, $b$ labels bins and $i$ labels individual events.

The central premise of resonant anomaly detection is that the mean $\lambda(m)$ is unknown but \emph{smooth}.\footnote{This is the most general case --- ordinary bump hunts, where aspects of the signal or background distribution may be known, are just special cases of this.}
In particular, we assume $\lambda(m)$ is a smooth parameterized function $\lambda_\bkg(m; \theta)$ with nuisance parameters $\theta$, such as a low-degree polynomial.
A resonant signal adds a localized excess $\lambda_\sig(m; \eta)$ supported predominantly in the SR, where $\eta$ are parameters describing the signal (e.g.\ the parameters of a Gaussian).
In this work, we make the simplifying choice to take $\lambda_\sig$ to be constant across the SR, i.e.\ $\lambda_\sig(m; \eta) = \lambda_\sig$. 
In our likelihoods, we also choose to treat the SR as a single wide bin so that we are completely agnostic to the shape of the signal and only sensitive to the count, so $M_{\rm SR}$ indicates the size of this region. 
We define the \emph{total expected signal} $S$ and the \emph{total expected background} $B$ in the signal region as 
\begin{align}
    S &\equiv \int_{\rm SR} dm\,  \lambda_{\sig
    }(m);  \\
    B &\equiv \int_{\rm SR} dm\, \lambda_{\bkg}(m; \theta) =  \sum_{b \in \text{SR}} \lambda_{\bkg}(m_b; \theta).
\end{align}
Note that $S$ and $B$ are physical totals over the SR, independent of binning choice, while the $\lambda$'s are bin-dependent densities and scale like $B \sim \lambda_{\bkg} M_{\rm Bins}$ --- that is, all fits to physical counts are to $\int dm\, \lambda $ rather than just $\lambda$.

We define the signal fraction as
\begin{align}
    \mu \equiv \frac{S}{S + B}
\end{align}
which describes the expected fraction of events in the SR due to signal. 
We are interested in checking for the presence of a signal, which we quantify by the statement $\lambda_\sig > 0$ (equivalently, $\mu > 0$).
We may formulate two hypotheses:
\begin{itemize}
    \item \textbf{Null ($H_0$)}: Every bin $b$ is well-described by the mean $\lambda_\bkg(m_b; \theta)$ for some $\theta$. Equivalently, $\mu = 0$.
    \item \textbf{Alternate ($H_1$)}: Every SB bin $b$ is well-described by the mean $\lambda_\bkg(m_b; \theta)$, and the SR is well-described by the mean $\int dm\, \lambda_\bkg(m_b; \theta) + \lambda_\sig$ for some $\theta$ and positive $\lambda_\sig$. Equivalently, $\mu > 0$.
\end{itemize}
These hypotheses characterize our bump hunt task.

\subsection{The Likelihood and Test Statistic}

To select between $H_0$ and $H_1$, we need a test statistic $t$ computed from data that will be large when the data prefers $H_1$ and small otherwise.
In the presence of nuisance parameters,  a powerful discriminant between the two hypotheses $H_0$ and $H_1$ is their (profile) likelihood ratio~\cite{Cowan:2010js}.\footnote{There is no uniformly ``most powerful'' test in the presence of nuisance parameters and composite hypotheses at finite statistics in the Neyman-Pearson sense~\cite{NP}. However, the profile likelihood approaches the most powerful test as $B \to \infty$.}
We choose this to be our test statistic.

For a single bin $b$, the log-probability of measuring a bin count $N_b$ is
\begin{align}
    -2\log\mathcal{\rm Pois}(N_b | \lambda_b) 
    &= -2\left(-\lambda_b + N_b \log \lambda_b \right. \nonumber\\
    &\qquad\left. - \log \Gamma(N_b + 1)\right).
\end{align}
Since bins are assumed to be independent, the log-probabilities across bins add linearly.
The log-likelihood $\log \cL$ for the full experiment measuring a set of bin counts $\{N\}$ is therefore 
\begin{align}
     \log \cL(\{N\} | \{\theta\}_\textrm{Bkg}, \lambda_\sig) &= \sum_{b\in {\rm SB}} \log \cL(N_b | \lambda_{\bkg,b})\\ &+ \sum_{b\in {\rm SR}} \log \cL(N_b | \lambda_{\bkg,b} + \lambda_{\sig}). \label{eq:poisson_likelihood}
\end{align}
Here, $\lambda_{\bkg, b} = \lambda_\bkg(m_b; \theta)$ are implicitly functions of the nuisance parameters $\theta$, which we suppress for notational simplicity.
We take $\{\theta\}_\textrm{Bkg}$ to be the collection of parameters $\theta$ in the function $\lambda_\bkg(m_b; \theta)$.

Then, we can define a test statistic $t(\{N\})$ by \emph{profiling} (maximizing) over the nuisance parameters and taking the likelihood-ratio (difference in log space) as
\begin{align}
    t^{\rm Pois}(\{N\}) = -2&\bigg(\underbrace{\max_{\lambda_\bkg^\theta}\log \cL(\{N\} | \{\theta\}_\textrm{Bkg}, 0)}_{\text{``Null Term''}}  \nonumber \\
    &- \underbrace{\max_{\lambda_\bkg^\theta, \lambda_\sig} \log \cL(\{N\} | \{\theta\}_\textrm{Bkg}, \lambda_\sig)}_{\textrm{``Alternate Term''}} \bigg) .\label{eq:test_statistic_poisson}
\end{align}
This test statistic may be used to calculate the significance of a potential signal and derive a $p$-value by comparing an observed test statistic to what we would expect under the null hypothesis.

\subsection{Calibration of the Poissonian Test Statistic}
\label{sec:poissonian_calibration}

It is essential that a test statistic be calibrated: the distribution of the test statistic under the null hypothesis  needs to be known in order to calculate a $p$-value.
Without calibration, reported significances may be misleading. 

Wilks' Theorem \cite{Wilks:1938dza}, and its generalizations to parameters on a boundary~\cite{Chernoff:1954,Self:1987},  promise that under general regularity conditions, the distribution of the test statistic under the null hypothesis asymptotically approaches a variant of a  $\chi^2$ distribution as the number of samples increases.
In anomaly detection, we are only interested in the case where $\mu \geq$ 0, so we set all test statistics consistent with negative $\mu$ to 0. 
In this case, we have
\begin{align}
    p^{\rm Null}(t) = \frac{1}{2}\delta(t) + \frac{1}{2}p_{\chi^2}^{(1)}(t) + \mathcal{O}\left(\frac{1}{B^{1/2}}\right), \label{eq:Wilkes}
\end{align}
where $p_{\chi^2}^{(\nu)}$ is the probability density of a $\chi^2$ distribution with $\nu$ degrees of freedom.
We will call this distribution the $\frac{1}{2}\chi^2$ distribution.

The $\mathcal{O}\left(\frac{1}{B^{1/2}}\right)$ correction has a universal form
\begin{align}
    \Delta p^{\rm Null}(t) &=  \frac{\gamma_1}{12}\sqrt{\frac{2}{\pi}}\, \delta(t) - \frac{\gamma_1}{12}\sqrt{t}\, p_{\chi^2}^{(1)}(t) + \mathcal{O}(B^{-1}).\label{eq:wilks_correction}
\end{align}
We derive \Eqs{Wilkes}{wilks_correction} in \App{wilks}.
Here, $\gamma_1$ is the skewness of the signal estimator $\hat S$ under the null, the first correction to the Gaussian of the central limit theorem.
In the case where the true background is a flat degree-0 polynomial, we can calculate
\begin{align}
    \gamma_1 = \frac{1-2\rho}{\sqrt{B(1-\rho)}} \xrightarrow{\rho \to 0} \frac{1}{\sqrt{B}} \label{eq:correction}
\end{align}
where $\rho = \frac{M_{\rm SR}}{M_{\rm Bins}}$ is the fraction of background events expected to be found in the SR under a flat background, which is the fractional width of the SR compared to the full range.
Specifically, $\rho$ is the fractional information loss due to the presence of nuisance parameters --- we will clarify this in \Sec{significance_poisson}.
In the non-flat case, $\gamma_1$ is also expected to scale as $\frac{1}{\sqrt{B}}$, though with a different coefficient.
For low-statistics analyses, this implies we cannot assume that Poisson test statistics are calibrated by default.
Moreover, the correction itself increases with $t$, so a low statistics test that is reliable at small significances may become unreliable at large significances. 

An essential assumption of Wilks' theorem is that the background model $\lambda(m; \theta)$ must actually describe the background correctly for some choice of $\theta$.
If the background is mismodeled (e.g.\ the wrong functional form is chosen), the mismodeling in each bin grows like $N_b$ while statistical fluctuations grow like $\sqrt{N_b}$.
The test statistic $t$ then grows linearly with $N$ and can badly deviate from the asymptotic distribution.
For such cases, we can mitigate this effect with the \emph{well-tempered likelihood}~\cite{nachman2026welltemperedlikelihoodhonestconfidence}.
This scales the test-statistic with a correction factor $\gamma$
\begin{align}
    t \to t' = \frac{t}{\gamma}. \label{eq:well_tempered_t}
\end{align}
Here, the factor $\gamma \geq 1$ absorbs mismodeling effects; see \App{full_test} for more details and definitions.

\subsection{Significance of the Poissonian Test Statistic}\label{sec:significance_poisson}

Once a test statistic is calibrated (i.e.\ its distribution under the null is known) --- and not before --- the power of the test can be computed. 
A test is powerful if, when the alternate is true, it has a small false negative rate. 
That is, when $\lambda_\sig > 0$, we would like $t$ to be as large as possible so that the corresponding $p$-value is as small as possible.

The $p$-value of an observed test statistic $t_{\rm Obs}$ is the probability of observing a test statistic at least as extreme as $t_{\rm Obs}$ under the null.
Because the null distribution is a $\frac{1}{2}\chi^2$ up to small corrections, $z_{\rm Obs} = \sqrt{t_{\rm Obs}}$ is (half)-Gaussian. The $p$-value is then
\begin{align}
    p \equiv P(t > t_{\rm Obs} | H_0) = 1-\Phi(\sqrt{t_{\rm Obs}}),
\end{align}
where $\Phi$ is the unit Gaussian CDF.
It is useful to define the \emph{significance} as
\begin{align}
    Z &\equiv \Phi^{-1}(1-p),
\end{align}
which describes how many standard deviations away from the mean $z = \sqrt{t}$ is under the null.

We can quantify the power of the test through its \emph{expected} significance $Z$ under the presence of actual signal.
If there are $S$ total (expected) signal events and $B$ total (expected) background events, the common rule-of-thumb heuristic for the expected significance is
\begin{align}
    Z_{\rm Thumb} = \frac{S}{\sqrt{B}}.
\end{align}
This estimate only holds if both $S$ and $B$ are large, $B \gg S$, and there are no nuisance parameters or other uncertainties (i.e.\ $S$ and $B$ are perfectly known) --- it is very rare for these assumptions to hold! 

We can obtain a more refined estimate of the expected test statistic (in this case, the median).
This can be done by evaluating the test statistic on the ``Asimov dataset'' $A$, under which random variables take their expected mean values (equivalently, their median values, because each random variable is approximately Gaussian).
We provide the full derivation in \App{median_t}.
Quoting the result, we find for the median test statistic 
\begin{align}
    \text{med}[t] &= \ \frac{S^2}{B}(1-\rho)\left[ 1 + \mathcal{O}\left(\frac{S}{B}\right)\right] \label{eq:median_t}
\end{align}
(recall that  $\rho = \frac{M_{\rm SR}}{M_{\rm Bins}}$ for a flat background).
Since $z = \sqrt{t}$ is half-Gaussian, the median significance is
\begin{align}
    \text{med}[z] = \frac{S}{\sqrt{B}}\sqrt{1-\rho}\left[ 1 + \mathcal{O}\left(\frac{S}{B}\right)\right] .\label{eq:median_z}
\end{align}
The factor $\sqrt{1-\rho}$ is the ``punishment'' for not knowing the total background $B$.\footnote{In general, if $B$ itself has some uncertainty $\sigma_{\bkg}$, then the rule-of-thumb heuristic is $Z = \frac{S}{\sqrt{B + \sigma^2_\bkg}}$. This is analogous to $\rho$, which is also nonzero if there is uncertainty on the background.}
In general, $\rho$ is the ``information fraction'' lost in estimating $\hat{S}$ due to profiling over nuisance parameters.
More precisely, if
\begin{align}
    I_{\alpha\beta} \equiv \sum_b \frac{1}{\lambda_b}\pdv{\lambda_b}{\alpha}\pdv{\lambda_b}{\beta}\label{eq:full_fisher}
\end{align}
is the Fisher information matrix of the Poisson likelihood with parameters $\alpha = (S, \{\theta\})$, such that $\text{Var}[\hat{S}] = 1/I_{SS} = B$ when the nuisance parameters are exactly known, profiling out the nuisance parameters increases the variance of $\hat{S}$ by a factor
\begin{align}\label{eq:rho_variance}
    \frac{1}{\text{Var}[\hat{S}]} &= I_{SS} - I_{S\theta }I_{\theta \theta}^{-1}I_{\theta S} \nonumber \\
    &\equiv I_{SS}(1 - \rho).
\end{align}
The quantity $I_{SS}(1 - \rho)$ is the effective Fisher information after profiling away nuisances.
That is, because we do not know the background precisely and must profile, we are punished with a loss of information characterized by $\rho$.
For a flat degree-0 fit, $\rho$ is simply the fractional width of the SR, where the background is extrapolated from the SB and therefore uncertain.\footnote{To illustrate how the $\sqrt{1-\rho}$ factor impacts the expected significance, we can use the full Fisher information matrix (\Eq{full_fisher}) with a specific background functional form $\lambda(m; \theta)$ to calculate it. For a degree-7 Legendre polynomial, with a fractional SR width of about one-third (similar to the setup used for the LHCO dataset in \Sec{lhco_example}), we calculate that the expected Poisson significance is reduced from the rule-of-thumb heuristic by a factor of $\sqrt{1-\rho} \approx 0.2$, with further reductions possible due to leakage of signal outside the SR and the well-tempering factor $\gamma$.}

\subsection{A Simple Extension: Cut-and-Counts}
\label{sec:cut_and_count_review}
The Poissonian bump hunts of the previous section use one variable, the resonant variable $m$.
However, each event typically carries additional features $x$ that can be used to distinguish signal from background.
From these auxiliary observables, we may construct a function $f(x)$ that is hopefully different for signal and background events. 
By \emph{cutting} on this function, $f(x) > f_0$, the aim is to create a signal-enriched dataset, and then we can perform the Poisson-\emph{counting} experiment of \Sec{poisson} on this reduced dataset.
This class of methods is referred to as a ``Cut-and-Count''.

Typically, the cut threshold $f_0$ is chosen based on the $f$-function's \textit{false positive rate} (FPR), defined as 

\begin{align}
\epsilon_\bkg = \frac{\textrm{false positives}}{\textrm{ground truth negatives}}.
\end{align}
Often, a few different $f_0$ values are chosen (``working points'') which correspond to different $\epsilon_\bkg^{-1}$.

We also define the \textit{true positive rate} (TPR) as 

\begin{align}
\epsilon_\sig = \frac{\textrm{true positives}}{\textrm{all assigned positives}},
\end{align}
which is a measure of how good a given $f$-function is at picking out signal events from background events.
In constructing $f$, we should be careful to ensure that the cuts do not \emph{sculpt} the background (that is, the cut function $f(x)$ is sufficiently independent from $m$), otherwise any $f$-based test statistic will be uncalibrated.
The statistics of the Cut-and-Count is \emph{identical} to a Poisson analysis, with all results about calibration and power holding under the substitutions $S \to \epsilon_\sig S$ and $B \to \epsilon_\bkg B$.
We emphasize that the half-chi-square Poisson calibration holds regardless of what the cuts actually are --- whether they be the optimal likelihood ratio, an approximation of it, a random cut, or even a badly chosen cut --- up to $\cO((\epsilon_\bkg B)^{-\frac{1}{2}})$, which is potentially problematic if $\epsilon_\bkg$ is small.
%. 

Statements about the power of the Poissonian test statistic also carry over.
If the features $x$ are informative and the function $f$ is well-chosen, then the increase in signal enrichment may overcome the lower statistics in the reduced dataset and yield a higher signal sensitivity to particular signals.
We simply substitute $S \to \epsilon_\sig S$ and $B \to \epsilon_\bkg B$ into \Eq{median_z} to derive the median significance of the Cut-and-Count as
\begin{align}
    z_A^{\rm Cut} = \frac{\epsilon_\sig S}{\sqrt{\epsilon_\bkg B }} \sqrt{1-\rho}\left[1 + \mathcal{O}\left(\frac{\epsilon_\sig S}{\epsilon_\bkg B}\right)\right].\label{eq:median_z_cut}
\end{align}
It is common to assume that the effective signal is much less than the effective background, but this may not hold, as often (by design) $\epsilon_\sig \gg \epsilon_\bkg$.
It is also common to assume $\rho \ll 1$, i.e.\ that the systematic error on the background is negligible --- which it often isn't. 
Lastly, small $\epsilon_{\bkg}B$ may harm calibration, potentially ruining the interpretation of \Eq{median_z_cut} as a proper Gaussian significance.
If we do unrealistically  assume these issues away, we may find useful the significance improvement characteristic (SIC)~\cite{Gallicchio:2010dq}, defined as 

\begin{equation}
\textrm{SIC} \equiv \frac{\epsilon_\sig}{\sqrt{\epsilon_\bkg}},
\label{eq:naive_sic}
\end{equation}
The SIC is most easily interpreted in the limit of large signal and background \emph{without nuisance parameters}, when the signal significance can be approximated by $Z \approx S / \sqrt{B}$. 
In this case, we see that the SIC corresponds to the multiplicative gain in signal significance by cutting at the specified $\epsilon_\sig$.
The SIC should be at least 1, otherwise the drop in statistics due to cutting is not worth it. 

An advantage of using the SIC as a metric for anomaly detection methods is that it is quick to compute: final significances can be approximated as $Z_{\rm Pois} \times \text{SIC}$, instead of actually performing the full Poissonian bump hunt with all fits and minimizations.
However, we caution against using the SIC as the primary performance metric, as it does not take into account how the lowered statistics affect the nuisance fits, the effects of $\epsilon_\sig \gg \epsilon_\bkg$, and potential small $\epsilon_\bkg$ miscalibration.
This can be quite an overestimation of expected significance.\footnote{We show an empirical example later in \App{standard_lhco}, where the SIC is an overestimate of the true calibrated significance improvement.}
Throughout this paper, all our reported significances are due to Wilks-respecting likelihood fits.

\subsection{What to Cut? The Likelihood Ratio}
\label{sec:f_function}

The construction of the cut function $f$ is somewhat of an art in the particle physics community.
In many ``traditional'' (non-machine-learning) searches, $f$ is built with a set of hand-selected binary cuts on either single features or combinations of features. 
For example, we may select events that pass a given trigger, or combinations of particles within a specific invariant mass window. 
Alternatively, if we have a specific signal in mind, we may construct a tagger (machine-learned or otherwise) to identify that particular signal.

These cuts and taggers $f$ are loosely approximating  the signal-to-background likelihood ratio, 
\begin{equation}
    \ell(x) = \frac{p_\sig(x)}{p_\bkg(x)},
\end{equation}
or a monotonic function thereof, which, by the Neyman-Pearson Lemma~\cite{NP}, is the optimal tagger.

A classifier trained with the binary cross-entropy loss will approximate the likelihood ratio of the two samples.\footnote{Technically it learns $\frac{p_\textrm{Class 1}(x)}{p_\textrm{Class 0}(x) + p_\textrm{Class 1}(x)}$, which can easily be converted into the likelihood ratio.}
In the fully supervised case, our two samples are background-like data (or simulation) and signal-like data (or simulation).
In the weakly supervised case \cite{Metodiev:2017vrx}, our two samples are background-like data (or simulation) and detected data (i.e.\ a mixture model of signal and background). 
If the background-like dataset is a faithful approximation of true background, the classifier will learn a monotonic function of the true signal-to-background likelihood ratio 
\begin{align}
      r(x)   &= \frac{p_\mathrm{Data}(x) }{p_\bkg(x)}  \nonumber\\
      &= \frac{\mu\, p_\mathrm{Signal}(x) + (1-\mu)\,p_\mathrm{Background} }{p_\mathrm{Background}(x)} \nonumber\\
       &= \mu\, \ell(x) + (1-\mu).  
\label{eq:r_weight_def}
\end{align}
We will always use the symbol $\ell$ to refer to the signal-to-background likelihood ratio and the symbol $r$ to refer to the data-to-background likelihood ratio.
Because cutting on $r(x)$ has the same effect as cutting on $\ell(x)$, this distinction matters little for Cut-and-Counts, but it will matter for the weighted \method{}.

In the likely case where the classifier does not learn a perfect approximation of the likelihood ratio, we can still use it to define a suboptimal threshold cut. 
We will denote machine-learned likelihood ratios as $\hat{r}$ and $\hat{\ell}$.

\section{Weighting Instead of Cutting: \method}
\label{sec:new_method}

We now want to ``upgrade'' the Cut-and-Count analysis as defined in \Sec{cut_and_count_review}.
Unlike a Cut-and-Count, which throws away statistics and treats all surviving events the same, we would rather keep as many events as possible and allow events to differ in how signal-like they are using a generic weight function $w(x)$.
It will turn out that the optimal choice of the weighting function $w$ will be the signal-to-background likelihood ratio $\ell$, allowing us to re-use the exact same machine-learned classifiers used for a Cut-and-Count.
This will lead to a more powerful calibrated test statistic than the Cut-and-Count with minimal change to the procedure.

While this method is inspired by the method used in \Reference{Gambhir_2025}, our current  approach differs in three key respects.
First, we separate training and testing sets completely, so the weight determination is completely independent and not double-counted.
Second, we treat the weight variance $\kappa$ (introduced below) as a profiled nuisance parameter, whereas  \Reference{Gambhir_2025} simply measured the sum-of-weights-squared from data.
This profiling encourages that we work with a large number of bins $M_{\rm Bins}$, unlike \Reference{Gambhir_2025}.
Finally, we use the well-tempered statistic of \Eq{well_tempered_t} to account for potential mismodeling in the background function.

\subsection{The \method{} Likelihood and Test Statistic}

Rather than observing just an event count $N_b$, we now observe the sum-of-weights $W_b = \sum_{i \in b} w(x_i)$ per bin.
The probability of observing $W_b$ is given by a Compound Poisson Distribution (CPD). 
The CPD generally has an intractable form, and it depends on the full weight distribution $p_w(w)$ which we have limited knowledge of in the first place --- details about the CPD may be found in \App{sum_of_weights}.

We instead use the \emph{Scaled Poisson Distribution} (SPD)~\cite{Bohm:2013gla}, an approximation to the CPD that depends only on the lowest moments of $p_w(w)$.
For a single bin with $\lambda$ denoting expected events and $\expval{w}$ denoting the expected event weight, the SPD is defined by
%)
%
\begin{align}
    \log \SPD(W | \lambda, \kappa) &= -\frac{\lambda \expval{w}}{\kappa} + \frac{W}{\kappa}\log\left(\frac{\lambda \expval{w}}{\kappa}\right) \nonumber \\ &- \log\Gamma\left(\frac{W}{\kappa } + 1\right) - \log\left(\kappa\right).
    \label{eq:spd}
\end{align}
Here, the parameter $\kappa$ characterizes the variance of the weights, which reproduces the CPD's variance when
\begin{align} \label{eq:kappa_def}
    \kappa = \frac{\expval{w^2}}{\expval{w}}.
\end{align}
If the weight distribution is unknown, $\kappa$ will need to be profiled in the same way $\lambda$ is.\footnote{The reason the distribution of weights is unknown is twofold. First, the weights will be a function of the signal-to-background likelihood ratio, but neither the signal nor the background models are known. Second, even if the models are known, the signal fraction $\mu$ is assumed to be unknown.}
One non-profiling solution would be to set $\hat{\kappa} = \frac{\sum_{j\in b} w_j^2}{\sum_{j\in b} w_j}$ (an empirical estimate of $\kappa$), as was done in \Reference{Gambhir_2025}, using a measurement of $\sum_j w_j^2$.
However, this estimate can have large variance, and properly accounting for this variance requires knowing the joint likelihood for both the sum-of-weights and the sum-of-weights-squared.
This requires that we know about the third and higher moments of the weight distribution, which themselves now need to be estimated or profiled, and so the effects propagate to ever-higher orders.

The SPD matches the first two cumulants of the CPD, and it is a strictly better estimate of the third cumulant of the CPD than the equivalent Gaussian approximation.
We explore the validity of approximating a CPD by an SPD in \App{spd_app}.
For the rest of this paper, we will take for granted that the SPD is a good approximation to the sum-of-weights distribution --- it is in the large $B$ limit.

Since $\lambda$ and $\expval{w}$ always appear in combination, $\expval{w}$ can be absorbed into $\lambda$ (and therefore the nuisance parameters) so that $\lambda$ in the weighted tests is now the expected sum-of-weights $\expval{W}$ rather than the expected sum-of-events $\expval{N}$.
A downstream consequence of this is that unless $\expval{w}$ is independently known, the raw number of signal events (or the raw signal fraction $\mu$) is difficult to estimate with this test.
However, this is no different to the Cut-and-Count, where we can only talk about fiducial cross sections after cuts.

Like the standard Poisson case, the single-bin \Eq{spd} can be converted to a binned likelihood $\log \cL$ by giving the sum-of-weights $W$, the mean total weight $\lambda$, and the variance parameter $\kappa$ each a bin index, $b$.
Then, similar to how $\lambda_b = \lambda(m; \theta)$ ties together different bins with a smooth polynomial parameterized by nuisance parameters $\theta$, we elevate $\kappa_b = \kappa(m; \theta_\kappa)$ to a smooth polynomial parameterized by nuisance parameters $\theta_\kappa$.
In this work, we empirically find that the weight distribution is similar in every bin for the background we consider.
So, we take $\kappa$ to be a flat degree-0 polynomial shared by all bins.

We can write a full test statistic for a set of sum-of-weights observed per-bin, $\{W\}$, as
\begin{align}
    t^{\rm SPD}(\{W\})  = -2&\bigg(\underbrace{\max_{\lambda_\bkg^\theta, \kappa^\theta}\log \cL(\{W\} | \lambda_\bkg^\theta, 0, \kappa^\theta)}_{\text{``Null Term''}}  \nonumber \\
    &- \underbrace{\max_{\lambda_\bkg^\theta, \lambda_\sig, \kappa^\theta} \log \cL(\{W\} | \lambda_\bkg^\theta, \lambda_\sig, \kappa^\theta)}_{\text{``Alternate Term''}} \bigg)\label{eq:test_statistic_spd}
\end{align}
where both $\lambda_\bkg$ and $\kappa$ are profiled over.
This is identical to \Eq{test_statistic_poisson}, with the substitution $\log(\rm Pois) \to \log(\SPD)$ and the extra profiling over $\kappa$.

We could have chosen to add an additional parameter, $\kappa_\sig$, to account for the fact that in the signal hypothesis, the weight distribution in the SR may be different. 
We do not do this for two reasons.
First, this is expected to be subleading: if $\mu$ is small, the signal will only have a marginal impact on the weight distribution.
Second, this adds a second parameter to the hypothesis test that is highly correlated with $\lambda_\sig$, which greatly complicates the calibration of the test statistic.\footnote{Specifically, the test statistic distribution under the null becomes a mixture of $\chi_1^2$ and $\chi_2^2$ distributions whose proportions depend on the unknown correlation between $\kappa$, $\kappa_\sig$ and $\mu$.}

Finally, we note that a Cut-and-Count is a special case of weighting, corresponding to
\begin{align}
    w^{\rm cut}(x) = \Theta(f(x) - f_0),
\label{eq:weight_threshold}
\end{align}
which is 1 if the event passes the cut and 0 otherwise.

\subsection{Calibration of the \method{} Test Statistic}
\label{sec:theory_calibration}

As with any good hypothesis test, we must know the distribution of $t^{\rm SPD}$ under the null to define $p$-values.
We can make universal statements about the calibration and expected significances  for \emph{any} choice of weight function $w$, so long as the weights are not so heavy-tailed that the SPD fails to be a good approximation to the CPD at finite $B$.\footnote{Luckily, machine-learned weights are naturally regulated so this is not an issue in practice. We show an example of this in \Fig{cpd_spd_gaussian}.} 
In this subsection, we present general arguments that \method{} will still follow the $\frac{1}{2}\chi^2$ up to subleading corrections, with a more precise argument presented in \App{wilks}.

We will assume, for now, that the nuisance parameter $\hat\kappa$ takes its true value $\kappa$ of \Eq{kappa_def} and ignore fluctuations --- we will account for them shortly.
Then, because the SPD is very literally a ``scaled Poisson'', the SPD test statistic maps \emph{exactly} onto the pure Poisson test statistic of \Eq{test_statistic_poisson} with the substitution $N_b \to W_b/\kappa$:
\begin{align}
    t^{\rm SPD}(\{W_b\}) = t^{\rm Pois}(\{W_b / \kappa\}) \label{eq:spd_scale}.
\end{align}
Therefore, all intuition about the calibration of the Poisson analysis carries over exactly to the SPD analysis.

Profiling over $\kappa \to \hat{\kappa}$ will only modify the null distribution by $\cO\left(M_{\rm Bins}^{-1}\right)$.
Roughly, this is because the variance of $\hat\kappa$ scales as $\cO\left(M_{\rm Bins}^{-1}\right)$, which perturbs the test statistic by the same degree.
As long as there are many bins from which to draw a $\hat\kappa$ measurement, the calibration is unchanged.
We describe this in more detail in \App{wilks}.

We emphasize that, like with the Cut-and-Count analysis, no statements on calibration depend on the choice of weights themselves.
They could be the optimal likelihood weights, a noisy approximation thereof, random numbers, all ones (in which case the analysis is Poissonian), all ones and zeros (in which case the analysis is a Cut-and-Count), or adversarially designed bad weights (as long as the SPD-to-CPD approximation is good).
We see this as an advantage of our method: we will be approximating the likelihood ratio with machine learning methods, but the \method{} works anyways!

Because the SPD-to-CPD approximation may fail to capture the third moment of the weight distribution, the $\mathcal{O}(B^{-1/2})$ correction to the $\frac{1}{2}\chi^2$ (\Eq{wilks_correction}) proportional to the skewness $\gamma_1$ itself receives larger corrections.
We show this explicitly in \Eq{density_general_incorrect} of \App{wilks}.
These large corrections also dissipate as $B \to \infty$, just more slowly.
We will see this in toy experiments (\Fig{summary_null_high}), where very skewed weight calibrations differ from the $\frac{1}{2}\chi^2$, but still converge as $B$ increases --- as long as the heavy tail is not \emph{infinitely} heavy.

\subsection{Significance of the \method{} Test Statistic}

With calibration in hand, we may now calculate how much extra power \method{} brings us.
As with the previous subsection, we will present general arguments here and save detailed derivations for \App{median_t}.

On the Asimov dataset, the effective signal and background counts are $S\expval{w}_{\sig} / \kappa$ and $B \expval{w}_{\bkg} / \kappa$, which can be plugged directly into \Eq{median_t}.
The weights do not change $\rho$, since $\kappa$ is block-diagonal with the nuisances $\theta$ in the Fisher information matrix, and they do not change the distribution in $m$ if we assume that we do not sculpt.
We therefore find that
\begin{align}
    z_w = \frac{S\expval{w}_\sig}{\sqrt{B \expval{w^2}_\bkg}}\sqrt{1-\rho}\left[1 + \mathcal{O}\left(\frac{S\expval{w}_\sig}{B\expval{w}_{\bkg}}\right)\right]. \label{eq:z_weights}
\end{align}
Effects due to profiling over $\kappa$ only enter at $\cO\left(M_{\rm Bins}^{-1}\right)$.

The corresponding ``Significance Improvement'', in analogy to the SIC of \Eq{naive_sic}, is:
\begin{align}
    \text{SI}_w = \frac{\expval{w}_\sig}{\sqrt{\expval{w^2}_\bkg}}.
\label{eq:si_method}
\end{align}
This exactly reduces to the SIC in the case where weights are either 0 or 1.

It is easy to see here that \method{} is invariant to globally rescaling the weights, which is a necessary property of a weighted analysis.
This is because we should not expect to increase power ``for free'' just by doubling weights; only the relative difference between signal and background is actually important.
Nevertheless, we will find it convenient to normalize our weights such that $\expval{w}_\bkg = 1$ since this makes the numerical likelihood fitting more stable. 

\subsection{What to Weight By? The Likelihood Ratio}
\label{sec:optimality_of_ell}

In analogy to how the optimal cutting function $f$ in a Cut-and-Count is any monotonic function of the signal-to-background likelihood ratio $\ell$, the near-optimal\footnote{We only make the claim that this is near-optimal, since we do not account for potential corrections of the order $M_{\rm Bins}^{-1}$ or higher order in $\mu$.} weight function $w$ for \method{} is also the signal-to-background likelihood ratio (but \emph{not} any monotonic functions thereof).

Based on the Neyman-Pearson lemma, it seems intuitive that the true likelihood ratio $\ell(x)$ would be the optimal weighting function to maximize power.
We will justify this by showing that the significance improvement of \Eq{si_method} is maximized for $w \propto \ell$.
To see this, we begin by relating $\expval{w}_\sig$ to moments over the background: 
\begin{align}
    \expval{w}_\sig &= \int dx \, p_\sig (x) \, w(x) \\ &= \int dx \, w(x) \,\ell(x)\, p_\bkg(x) \nonumber \\
    &= \expval{w\, \ell}_\bkg.
\end{align}
Then, the Cauchy-Schwarz inequality gives
\begin{align}
    \expval{w}_\sig &= \expval{w\, \ell}_\bkg \nonumber \\ 
    & \leq \sqrt{\expval{w^2}_\bkg \expval{\ell^2}_\bkg},
\end{align}
which is saturated only if $w \propto \ell$.
Then, the significance improvement is given by
\begin{align}
    {\rm SI}_w &= \frac{\expval{w}_\sig}{\sqrt{\expval{w^2}_\bkg}} \nonumber \\
    &\leq \frac{\expval{\ell}_\sig}{\sqrt{\expval{\ell^2}_\bkg}}.
\end{align}
Thus, all weight choices other than $w \propto \ell$ lead to a lower expected significance improvement.
This includes cutting, as cutting is merely a choice of weight.

Readers familiar with simulation-based-inference may ask: if we are appealing to the Neyman-Pearson lemma anyways and we already have the likelihood ratio, why bother with weights at all?
Why not simply construct the Neyman-Pearson optimal test statistic?
We explore this in \App{np}: while this \emph{is} more powerful if we have access to the exact $\ell$, the calibration badly fails if we only have access to a machine-learned estimate $\hat{\ell}$.

\subsection{Signal-To-Background vs. Data-To-Background Likelihood Ratios}

In many realistic cases, we cannot access the signal-to-background likelihood ratio $\ell$, but only the data-to-background likelihood ratio $r$.
The former is usually only available when we have access to signal models, while the latter is more common in anomaly detection and is the premise of weak supervision.
However, as proved in the last section (and as we will see empirically in the rest of this paper), $r$-based weights are suboptimal and should be converted to $\ell$-based weights.

In \Sec{f_function}, we stated that a classifier trained to distinguish a background sample from data will learn the data-to-background likelihood ratio, as given by \Eq{r_weight_def}.
This can be rewritten as
\begin{align}
    \ell(x) = \frac{r(x) - (1-\mu)}{\mu} .\label{eq:inverted_ell}
\end{align}
\Eq{inverted_ell} requires knowing $\mu$.
Moreover, it is indeterminate  as $\mu \to 0$. 
There is no such thing as a signal-to-background likelihood if there is no signal --- the signal could have had any distribution $p_{\sig}(x)$.
We therefore assign $\ell \to 1$ as $\mu \to 0$, as no information can be discerned.

Fixing $\ell$ requires a fixed signal model, which would go against the idea of model-agnostic anomaly detection. 
However, there is no contradiction when $\ell$ is derived from $r$ using \Eq{inverted_ell}: when $\ell$ is learned with a weakly supervised classifier trained to discriminate data from background samples, the ``signal'' is implicitly defined as ``whatever data that is not background''.
If there is signal of any kind in the dataset, then the classifier will approximate whatever signal-to-background likelihood ratio best-describes the dataset.
If there is no signal in the dataset, the classifier will learn nothing.
With this perspective, we see the utility of the $r$ weights: while less powerful than the $\ell$ weights, they are meaningfully defined even in the zero-signal case, and they require no estimate of the signal fraction $\mu$.

If we want to estimate $\mu$, we can do it from the mass spectrum alone.
We maximize the Poisson likelihood over $\lambda_\bkg^\theta$ and $\lambda_\sig \geq 0$, as in the alternate term of \Eq{test_statistic_poisson}, on the training and validation events of \App{full_test}.
This ensures these events are not double-counted in the weighted test.\footnote{This differs from the approach taken in \Reference{Gambhir_2025}, where $\mu$ was computed on the full dataset and was therefore double-counted, though the correlations this may have induced were small enough to have not affected calibration.}
With $\hat S$ and $\hat B$ denoting the SR signal and background of this fit, we have $\hat\mu = \hat S/(\hat S + \hat B)$.
Since $r$ has mean 1 over background events by \Eq{r_weight_def}, we first divide $\hat r$ by its mean over a background sample and then set
\begin{align}
    \hat\ell(x) = \frac{{\rm ReLU}\left(\hat r(x) - (1 - \hat\mu)\right)}{\hat\mu}.
    \label{eq:ell_hat}
\end{align}

Dividing by a small $\hat\mu$ may amplify any errors on $\hat r$, and it is undefined at $\mu = 0$.
When $\hat\mu$ is at or below a threshold $\mu_{\rm min} = 10^{-6}$, or when $\hat\ell = 0$ for every event, we therefore use the $\hat r$ weights in place of the $\hat\ell$ weights as a backup, since they need no estimate of $\mu$.

The inversion of \Eq{ell_hat} with $\hat r$ and $\hat\mu$ in place of $r$ and $\mu$ is negative wherever $\hat r < 1 - \hat\mu$.
For the true $r$ and $\mu$ this never happens, since $\ell \geq 0$ means $r \geq 1 - \mu$.
However, for estimated $\hat{r}$, this condition is not guaranteed to hold.
Since the SPD of \Eq{spd} describes a sum of nonnegative weights and has no support at $W < 0$, we therefore set these weights to zero, using the ReLU in \Eq{ell_hat}.
When there is no signal, this is equivalent to a cut of $\epsilon_\bkg \approx 50\%$, an extremely mild cut relative to common working points in Cut-and-Count analyses.
When there is signal, even fewer events are expected to be cut.

Finally, we note that the above only applies to weakly-supervised or unsupervised anomaly detection.
In the supervised case, a direct estimator $\hat{\ell}$ is often available, and so $\hat{\mu}$ extraction may be skipped.

\section{Toy Experiments}
\label{sec:toy_experiments}

In this section, we show the power of the \method{}-derived test statistic on a set of simple toy datasets where we have a large degree of analytic control.
We will evaluate the calibration and power of \method{} for a range of signal strengths and background statistics.
We will also compare \method{} to the standard Poisson test statistic and the Cut-and-Count test statistics.

\subsection{Dataset Outline}

\begin{figure*}[t!]
    \centering
    \includegraphics[width=0.32\linewidth]{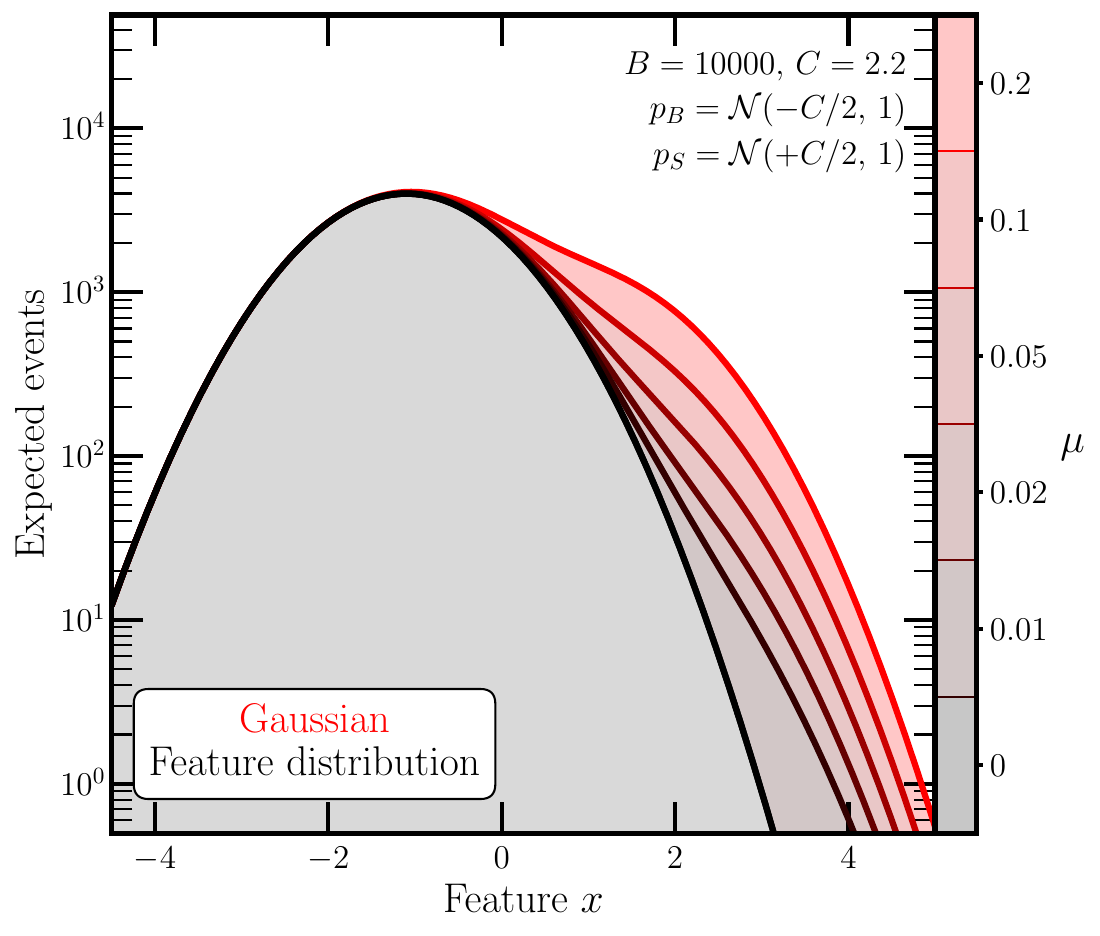}
    \includegraphics[width=0.32\linewidth]{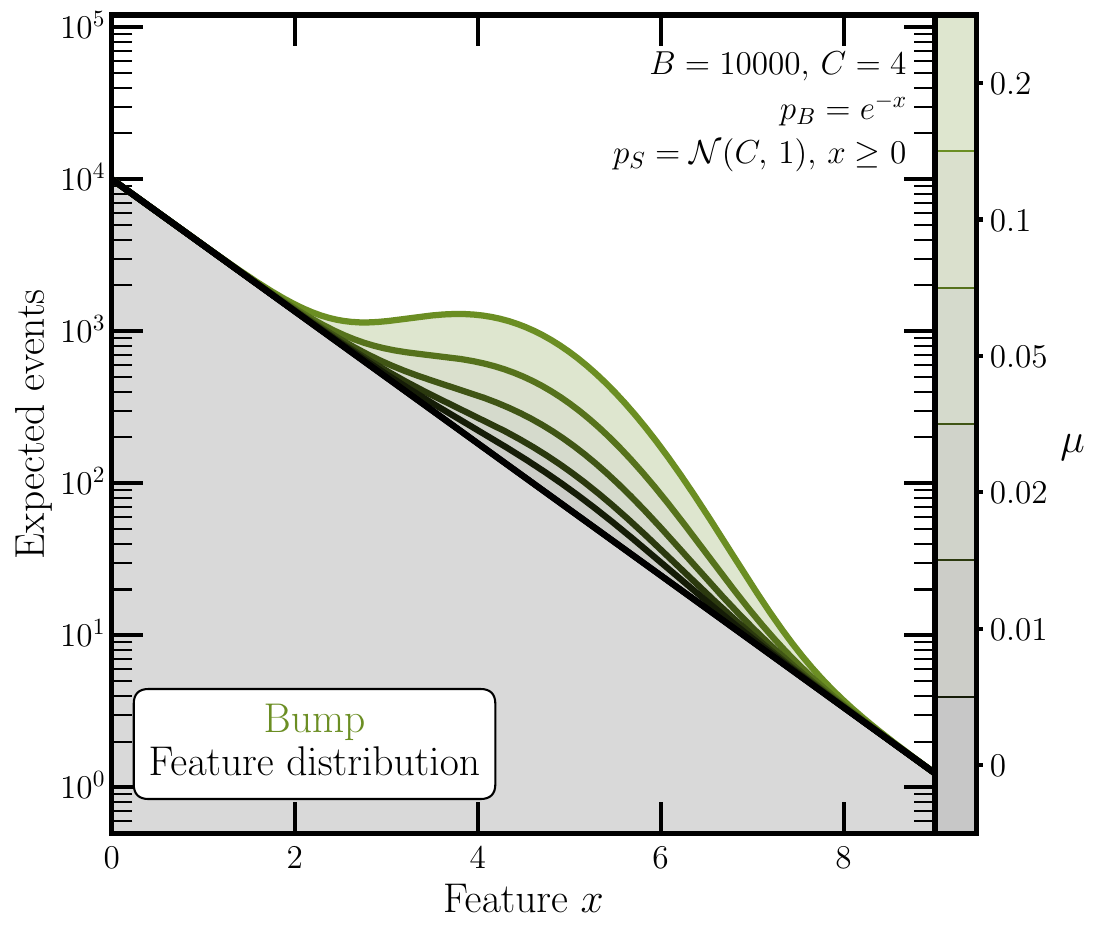}
    \includegraphics[width=0.32\linewidth]{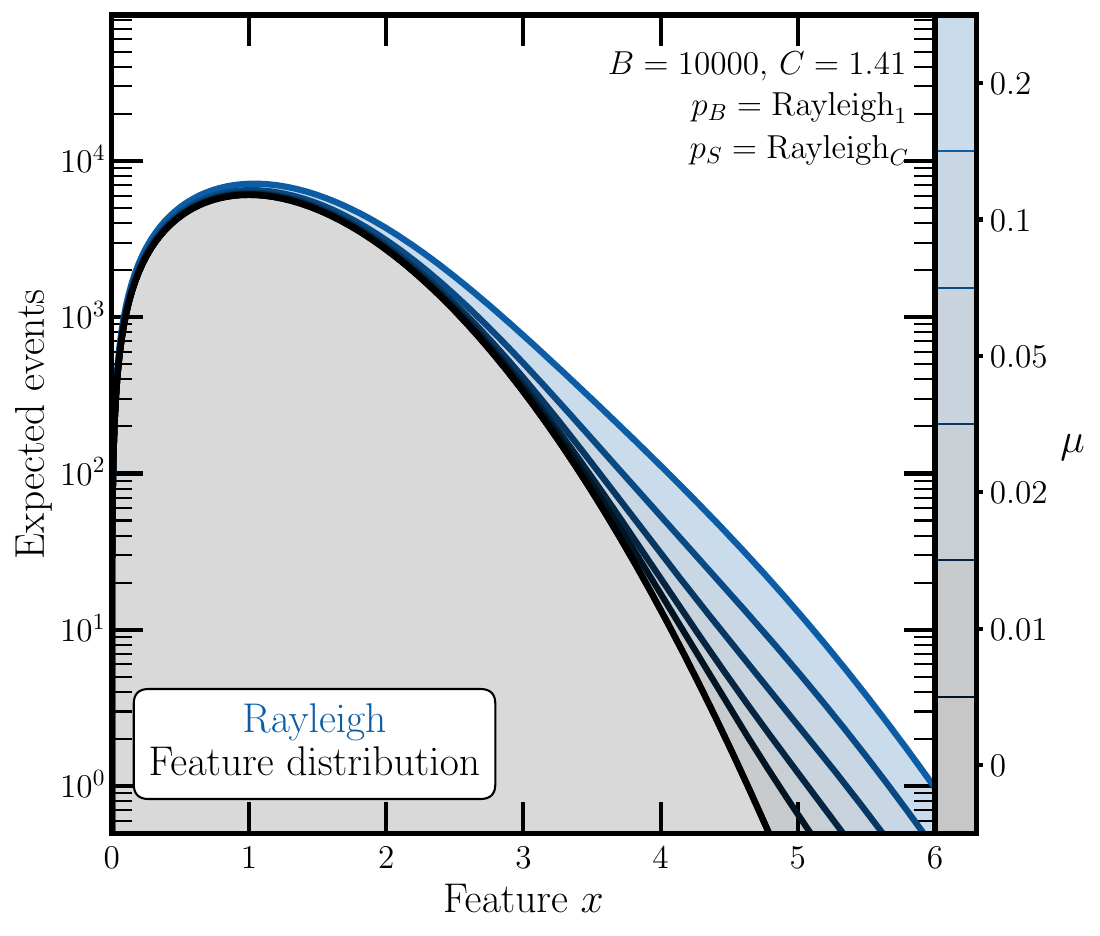}
    \caption{The expected feature distribution $p_{\rm Data}(x) = (1-\mu)p_{\bkg}(x) + \mu p_{\sig}(x)$ for various signal amounts for each of the three toy setups: Gaussian (red), Bump (green), and Rayleigh (blue).
    In gray is the background-only feature distribution. 
    As the signal strength increases, the distribution shifts rightwards, with the color-shaded regions indicating the signal contribution to the full data distribution. 
    }
    \label{fig:toy_example_distributions}
\end{figure*}

\begin{table*}[tpbh]
\centering
\caption{Moments and significance improvements for the Gaussian, Bump, and Rayleigh toys. Note that for the bump, the formulas below use an untruncated Gaussian for the signal, though the true toy is truncated below zero. This gives a sub-percent-level discrepancy in the values of the weights.}
\begin{tabular}{l c|cc|cc|cc}
\hline
 & \color{black}{\textbf{Poisson}} & \multicolumn{2}{c|}{\color{darkred}{\textbf{Gaussian}}} & \multicolumn{2}{c|}{\color{Green}{\textbf{Bump}}} & \multicolumn{2}{c}{\color{darkblue}{\textbf{Rayleigh}}} \\
\cline{2-8}
 & $w = 1$ & $w = \ell$ & $w = r(\mu)$ & $w = \ell$ & $w = r(\mu)$ & $w = \ell$ & $w = r(\mu)$ \\
\hline
$\mathbb{E}_B[w]$   & $1$ & $1$ & $1$ & $1$ & $1$ & $1$ & $1$ \\[4pt]
$\mathbb{E}_S[w]$   & $1$ & $e^{C^2}$ & $1 + \mu\,(e^{C^2}-1)$ & $\dfrac{e^{C+1/4}}{2\sqrt{\pi}}$ & $1 + \mu\left(\dfrac{e^{C+1/4}}{2\sqrt{\pi}}-1\right)$ & $\dfrac{1}{C^2(2-C^2)}$ & $1 + \mu\left(\tfrac{1}{C^2(2-C^2)}-1\right)$ \\[8pt]
$\mathbb{E}_B[w^2]$ & $1$ & $e^{C^2}$ & $1 + \mu^2\,(e^{C^2}-1)$ & $\dfrac{e^{C+1/4}}{2\sqrt{\pi}}$ & $1 + \mu^2\left(\dfrac{e^{C+1/4}}{2\sqrt{\pi}}-1\right)$ & $\dfrac{1}{C^2(2-C^2)}$ & $1 + \mu^2\left(\tfrac{1}{C^2(2-C^2)}-1\right)$ \\[8pt]
\hline\hline
$Z_w / Z_P$ & $1$ & $e^{C^2/2}$ & $\dfrac{1 + \mu\,(e^{C^2}-1)}{\sqrt{1+\mu^2\,(e^{C^2}-1)}}$ & $\dfrac{e^{C/2+1/8}}{(4\pi)^{1/4}}$ & $\dfrac{1 + \mu\left(\frac{e^{C+1/4}}{2\sqrt{\pi}}-1\right)}{\sqrt{1 + \mu^2\left(\frac{e^{C+1/4}}{2\sqrt{\pi}}-1\right)}}$ & $\dfrac{1}{C\sqrt{2-C^2}}$ & $\dfrac{1 + \mu\left(\frac{1}{C^2(2-C^2)}-1\right)}{\sqrt{1 + \mu^2\left(\frac{1}{C^2(2-C^2)}-1\right)}}$ \\[12pt]
\hline
\label{tab:toy_moments}
\end{tabular}
\end{table*}

We construct three different toy signals and backgrounds which differ in their feature distributions $p_x(x)$.
Each has a parameter $C$  that controls the separation between signal and background.
These are:
\begin{enumerate}
    \item \textbf{\color{red}Gaussian Features}: we choose $p_{\bkg}(x) \sim \mathcal{N}(-C/2, 1)$ and $p_{\sig}(x) \sim \mathcal{N}(+C/2, 1)$, i.e.\ the signal and background features are Gaussians separated by $C$ standard deviations.
    We choose this for its particularly simple analytic form.
    \item \textbf{\color{Green}Exponential Bump Features}: we choose an exponentially falling background $p_\bkg(x) = e^{-x}$ on $x \geq 0$ and a Gaussian signal $p_\sig(x) \sim \mathcal{N}(C, 1)$, truncated to $x \geq 0$. 
    Unlike the other two toys, the signal sits in the bulk of the background rather than in its tail, so the optimal cut is non-monotonic in $x$.
    \item \textbf{\color{darkblue}Rayleigh Features}: we choose $x$ to be drawn from a Rayleigh distribution, $\mathcal{R}(x) = \frac{x}{\sigma^2}e^{-x^2/2\sigma^2}$.
    We take $\sigma^2_{\bkg} = 1$ and $\sigma^2_\sig = C^2$.
    This example is reminiscent of leading-log quark/gluon tagging with angularities~\cite{Larkoski:2019nwj, Larkoski:2020jyz}. This toy has two interesting features:
    First, near $C^2 = 2$, the moments of the weights $\expval{\ell}_\sig = \expval{\ell^2}_\bkg$ diverge.
    In fact, the third moment $\expval{\ell^3}_\bkg$, related to the skew $\gamma_1$, is already infinite for $C^2 > 3/2$.
    Here, the SPD is an ``infinitely bad'' approximation to the CPD.
    For high $C^2$, we can therefore test the limits of \method{}.
    Second, a Cut-and-Count using the optimal $\ell$ classifier will \emph{always} have a SIC below 1 for $1 < C^2 < 2$, given by
    \begin{align}
        \text{SIC} = \epsilon_{\bkg}^{\frac{2-C^2}{2C^2}} \label{eq:rayleigh_sic}.
    \end{align}
    That is, even in ideal circumstances, the statistics lost by cutting is \emph{never} worth the signal purity gain.

\end{enumerate}

In \Fig{toy_example_distributions}, we show the expected feature distributions $p_{\rm Data}(x) = (1-\mu)p_{\bkg}(x) + \mu p_{\sig}(x)$ for various signal strengths $\mu$ for each of the toy distributions for a fixed $C$.
In \Tab{toy_moments}, we collect information about the weight distributions of interest ($w = \ell$ and $w = r$) for each toy, which are analytically calculable as a function of the separation parameter $C$.
From this, the expected power improvement over a standard Poisson analysis can be calculated in the asymptotic limit.

For the $m$ distribution, we use a completely flat background with 501 total bins, the middle 5 of which are designated as SR.
The SR has a Poisson mean of $B$ background events and $S$ signal events. 
This has a $\rho \sim 1\%$, which can be safely ignored in all calculations.
More details of the toy setup may be found in \App{full_test}.

\subsection{Test Suite Outline}

We will compare the performance of a variety of tests: the standard Poisson counting test, the Cut-and-Count tests at various FPRs, the full-weights $\ell$-test, and lastly, the pure data-to-background $r$-test.
For the Cut-and-Count test, we will train a binary classifier Boosted Decision Tree (BDT) to approximate the data-to-background ratio $r$ and cut on that.
We will also use the output of this BDT to derive the $\hat{\ell}$ and $\hat{r}$ weights, which we will call ``BDT weights''.
In many realistic settings, we will only have access to these weights derived via a machine-learned classifier.
However, for these toy experiments, we can also write down the idealized ``God-given'' weights ($\ell$ and $r$, without hats), as we have access to the full likelihoods as well as the Asimov expectations.
These weight values are given in \Tab{toy_moments}.

To train the classifier, we use the \textsc{XGBoost} \cite{Chen_2016} package to train an ensemble of BDTs.
We use a test fraction $f=0.75$, and the remaining data takes a train-validation split of 80-20.
For all non-Poisson tests, there is a slight reduction in statistics due to some events ($25\%$) having to be reserved for training and validation.
Not only does a test need to be better than Poisson to be worth it, but it also needs to do so on a slightly reduced dataset.
We provide the full list of hyperparameters and procedural details in  \App{full_test}.

Our full test suite is therefore:
\begin{enumerate}
    \item The standard Poisson counting test;
    \item The ``Cut-and-Count'' test at a variety of fixed FPRs (BDT);
    \item The $r$-weighted test (Asimov, God-given, and BDT);
    \item The $\ell$-weighted test (Asimov, God-given, and BDT).
\end{enumerate}

For both the calibration and significance tests, we generate multiple independent instantiations of the data and calculate the test statistics for various choices of $B$  and $S$.
We choose $C = 2.2$ for the Gaussian toy, $C = 4$ for the Bump toy, and $C = 1.41$ for the Rayleigh toy, as these lead to highly-separated signals.
We show results for a variety of signal strengths: 5000 instantiations for $\mu = 0$ to test the calibration, and 500 tests each for $\mu$'s logarithmically spaced between $10^{-3}$ and $10^{-1/3}$ to test the expected significance.

\subsection{Calibration Tests}
\label{sec:toy_calibration}

\begin{figure*}[p]
    \centering
\includegraphics[width=0.99\linewidth]{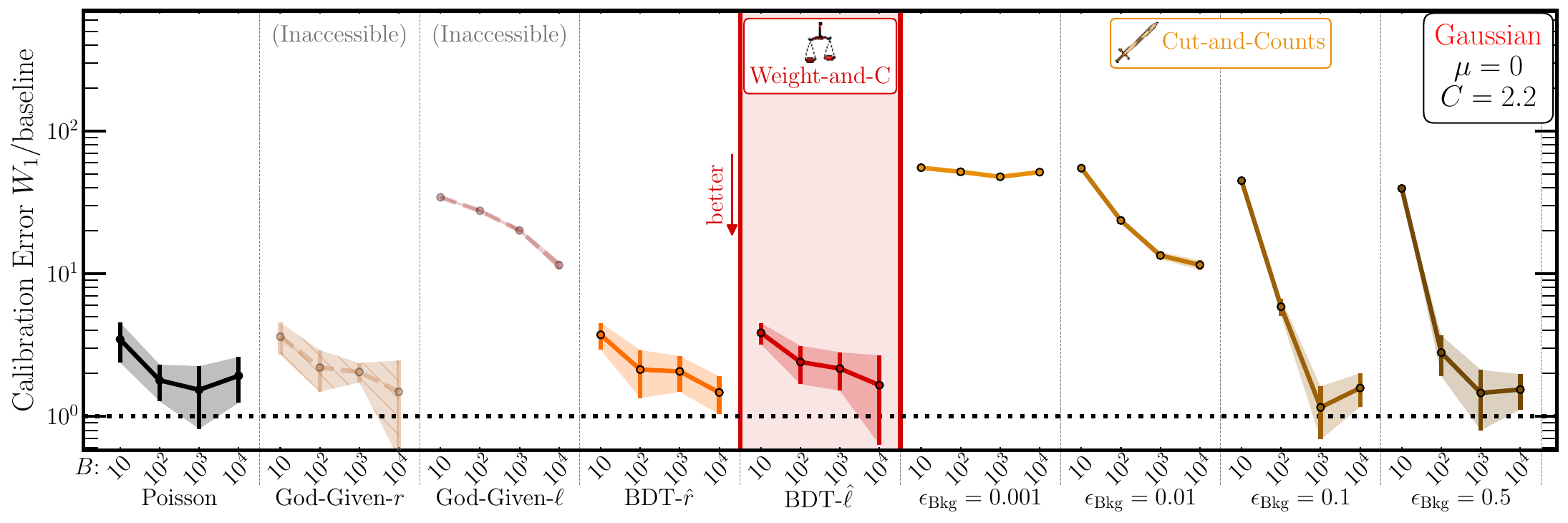}
\includegraphics[width=0.99\linewidth]{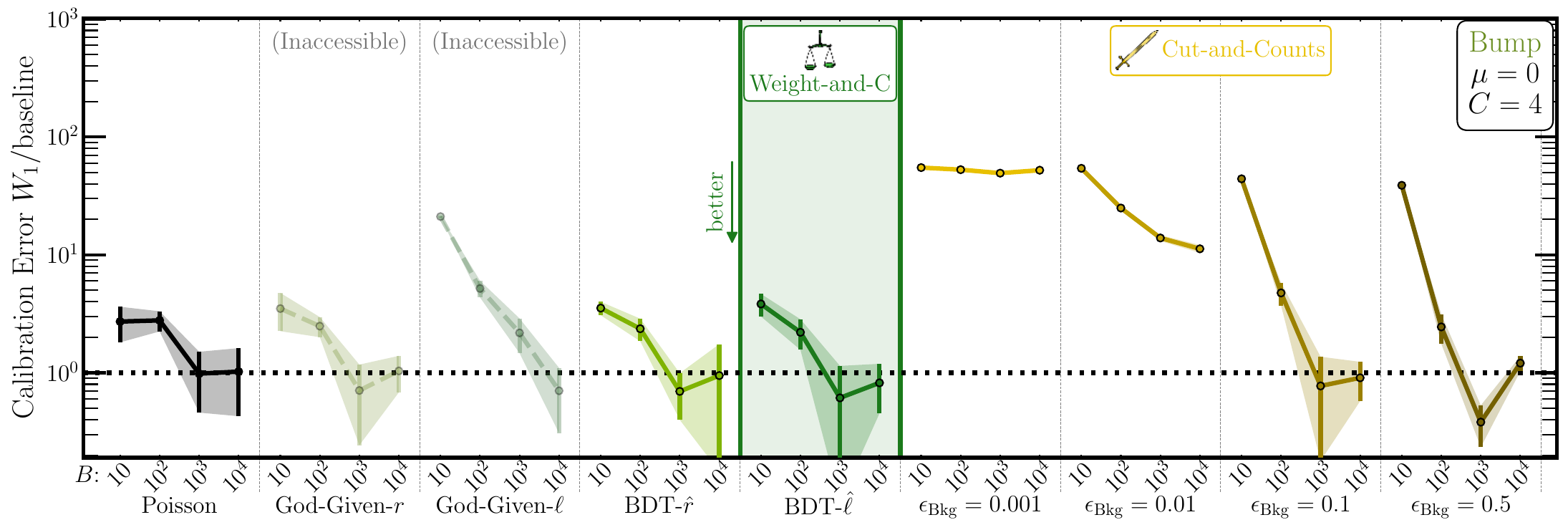}
\includegraphics[width=0.99\linewidth]{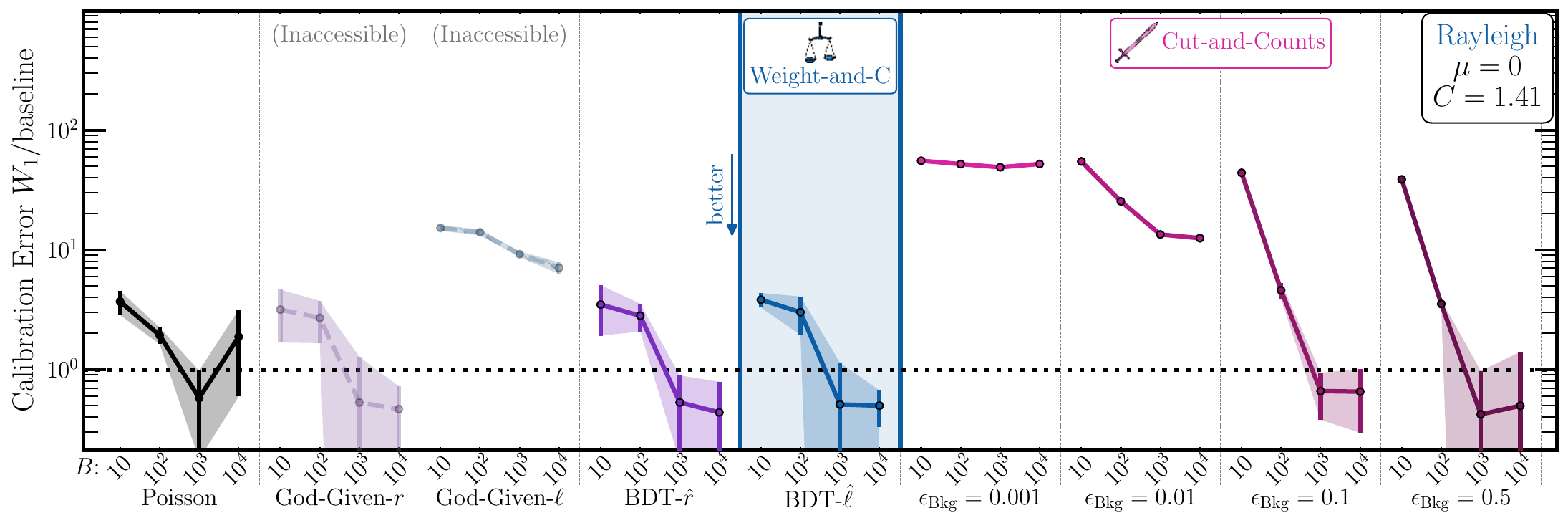}
    \caption{Calibration error of every test for the toys (Gaussian, Bump, and Rayleigh) from top to bottom, with $B$ increasing from left to right. Each curve is $(W_1/\text{baseline})$ over the null pseudoexperiments, with $W_1$ and its baseline as defined in the text. A point consistent with the baseline, or lower, is considered a good calibration.}
    \label{fig:summary_null_high}
\end{figure*}

Before checking the expected significance, we emphasize it is vital to check the null calibration.
Wilks' theorem promises this should be free, but in this section, we will numerically confirm this.

We summarize the results of our calibration study in \Fig{summary_null_high}.
As a scalar summary to describe how well-calibrated each test is, we calculate the Wasserstein $W_1$ distance between the empirical $p(t)$ distribution and the expected $\frac{1}{2}\chi^2$ distribution, compared to the baseline $W_1$ of random $\frac{1}{2}\chi^2$ draws.
A lower $W_1$ value is better.
Full histograms of the test statistics can be found in \App{toy_calib_plot_dump}, where the precise $\frac{1}{2}\chi^2$-shape can be directly seen for every single test.

All tests, with the exception of the low-FPR Cut-and-Counts and the God-given $\ell$ tests, follow the asymptotic $\frac{1}{2}\chi^2$ shape well within uncertainties, as desired, approaching closer as $B$ increases.
With 5000 pseudoexperiments, we can only reliably test up to approximately $3\sigma$. 
With the exception of the God-given $\ell$ test,\footnote{We expect the God-given $\ell$ tests may differ because while there is no signal in these calibration datasets, the formulas for the God-given $\ell$ weights are different.} the three toys are expected to behave roughly identically.

 For the Cut-and-Counts, the calibration fails badly at low $B$ and low FPRs. 
This is simply a matter of low statistics and is approximately in line with the $\mathcal{O}(\frac{1}{\sqrt{B}})$ asymptotic correction of \Eq{correction}.
Because \method{} only makes an extremely mild cut to remove negative-weight events (approximately an FPR of 50\%), it does not suffer this issue.
At high separations, $\ell$ has a high skew, and this can challenge the approximation of the CPD as an SPD as discussed in \Sec{new_method} and \App{sum_of_weights}.
This adds a large correction to the $\mathcal{O}(B^{-1/2})$ terms of \Eq{wilks_correction}.
However, we do see the calibration improve with $B$ slowly for the Gaussian and Bump toys, as expected.
We explain this correction quantitatively in \Eq{spd_correction} of \App{wilks}.
Because the Rayleigh $\ell$ has extreme variance and infinite skew for $C = 1.41 \approx \sqrt{2}$, the SPD approximation to the CPD is almost-infinitely bad, and so the improvement up to $B = $ 10000 is minimal (though we should expect that eventually this will improve at high enough $B$).
We have checked that if the separation $C$ is lowered, then the God-given $\ell$ weights are better calibrated, and the less-skewed BDT-derived weights do not suffer this issue, indicating this skew mismatch is the real culprit, and everything aligns with our expectations.

The BDT derived weights of \method{} do not suffer this issue for two reasons.
First, a BDT acts as a natural regulator on $\ell$, reducing skew.
Second, while $\ell$ is signal-strength independent, $\hat{\ell}$ is derived from $\hat{r}$, which is expected to just be 1 --- that is, the BDT-$\hat{\ell}$ weights do not carry any actual information if there is no signal.
Equivalently, $\ell$ is not well-defined in the absence of signal.

Of course, if a test does not follow the $\frac{1}{2}\chi^2$ or any other asymptotic distribution, that does not mean the test must be thrown away.
However, it must then be calibrated by hand either using pseudoexperiments or some other technique.
Even then, the manual calibration is not guaranteed to be universal, possibly requiring additional assumptions about how the test may change between simulation sets, control sets, and final test data.
We emphasize then that the first main benefit of \method{} is that the calibration is free: \textbf{as long as the original Poisson test and background fit are well-behaved and follow the asymptotic distribution, so will the BDT-derived weighted test!}

\subsection{Significance Results}
\label{sec:toy_power}

Having checked the calibration, we can now check the expected significances of the toys for our different tests.

\begin{figure*}[p]
    \centering
\includegraphics[width=0.99\linewidth]{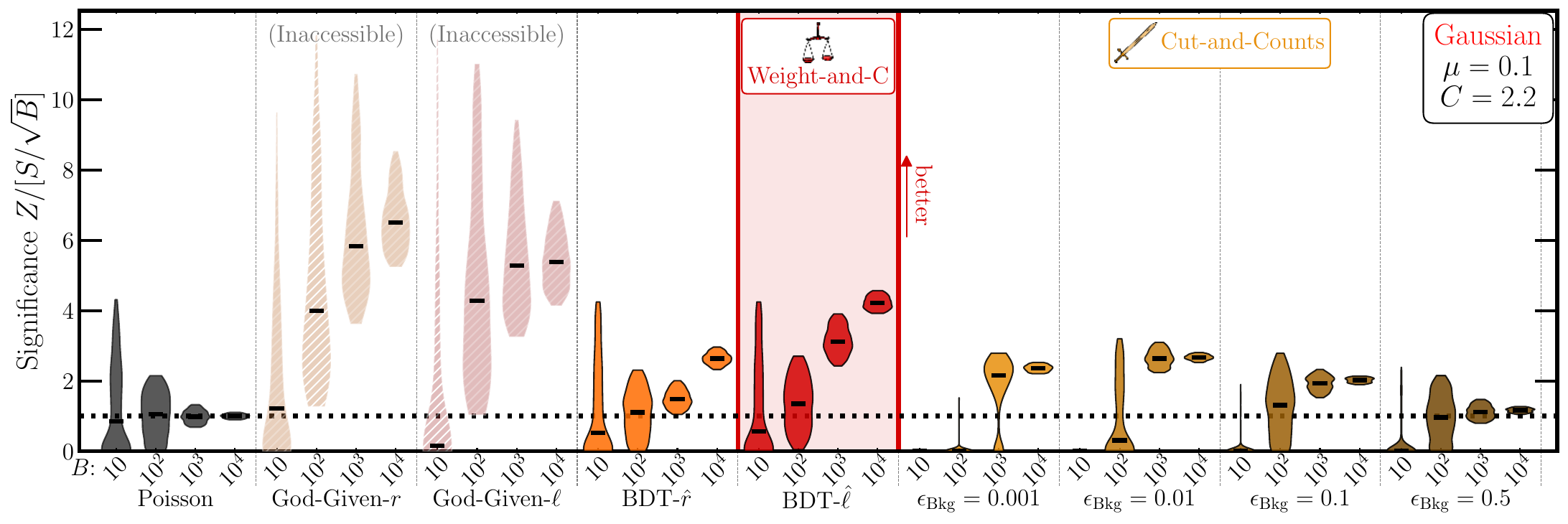}
\includegraphics[width=0.99\linewidth]{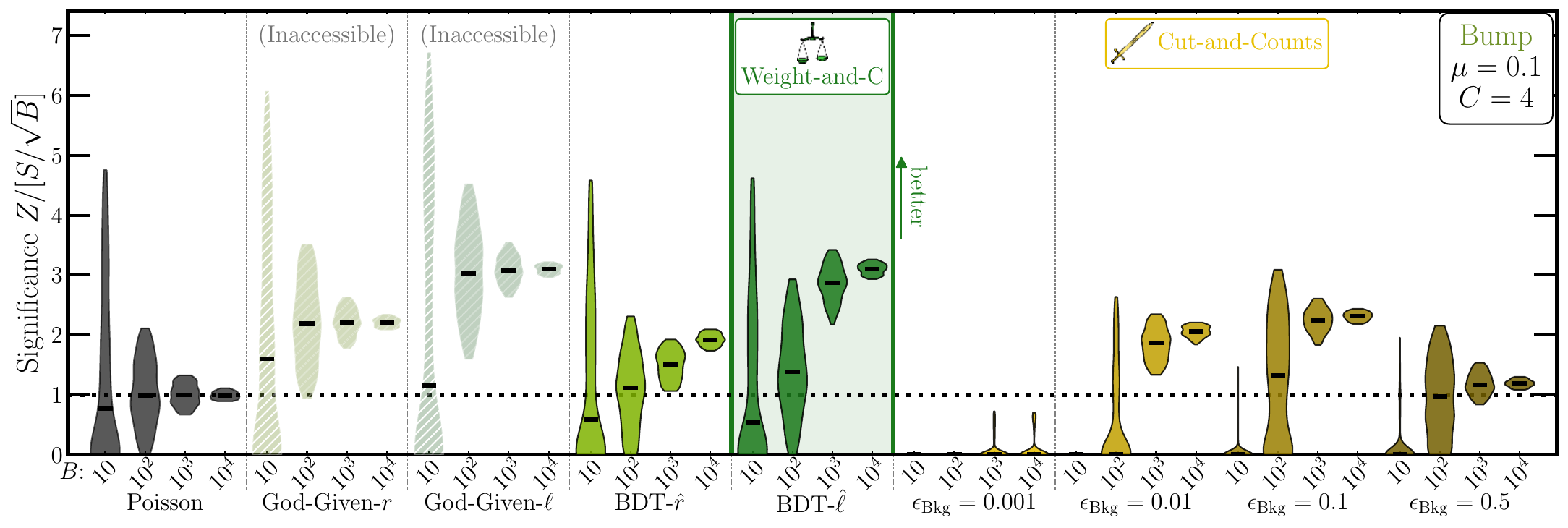}
\includegraphics[width=0.99\linewidth]{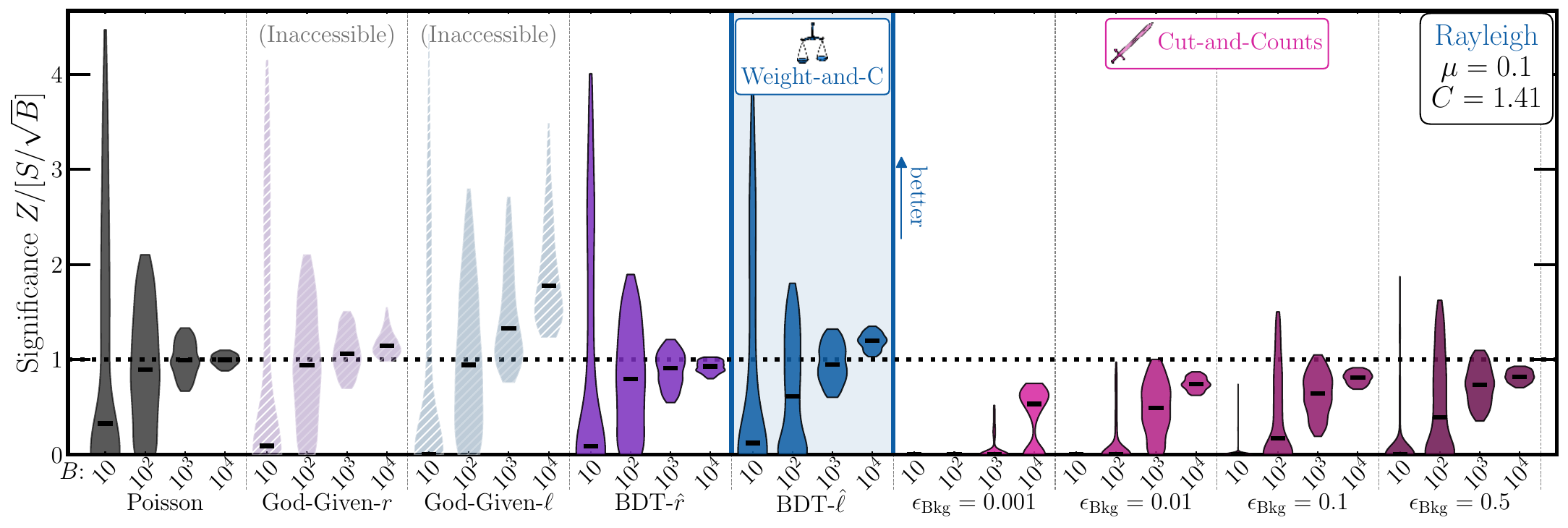}
    \caption{Significance of every test at $\mu = 0.1$ for the toys (Gaussian, Bump, and Rayleigh) from top to bottom. 
    Each violin is the distribution over the pseudoexperiments of $Z = \sqrt{t}$ divided by $S/\sqrt{B}$, the Asimov significance of the Poisson test in the $\rho \to 0 $ limit. Each violin has its median marked with a dark black line.
    Each set of 4 violins are the different values of $B$.
    The horizontal dotted line marks 1, so a violin above it beats the Poisson test. 
    }
    \label{fig:summary_sensitivity_high}
\end{figure*}

We summarize the results in \Fig{summary_sensitivity_high} for $\mu = 0.1$.
Full results of the expected $Z$ as a function of $\mu$ may be found in \App{toy_power_plot_dump}.
For each toy, test, and background count, we show a violin plot of $Z / (S/\sqrt{B})$ --- in these units, the median $Z / (S/\sqrt{B})$ of the pure Poisson tests in black should be close to 1, which it is.
Recall that for the non-Poisson tests, the effective test set size is 75\% of the total, since we use 25\% of the total events for training and validating the BDT.

In all cases, the God-given $\ell$ weights provide a massive increase in expected significance.
The more realistic BDT-$\hat{\ell}$ weights do not quite match the performance of the God-given weights, owing to noise in both the estimate of $\hat{\mu}$ and $\hat{r}$ by the BDT.
But, they are typically better than the Poisson and Cut-and-Count tests for a given $B$.
The story is similar for the pure data-to-background $r$ weights, and they are largely qualitatively similar to $\ell$ --- this is because $\mu$ is rather large here, and the difference becomes more appreciable at smaller $\mu$, as is shown in \App{toy_power_plot_dump}.
The Cut-and-Counts are never better than the BDT $\hat\ell$ tests. 

\begin{figure}
    \centering
    \includegraphics[width=0.95\linewidth]{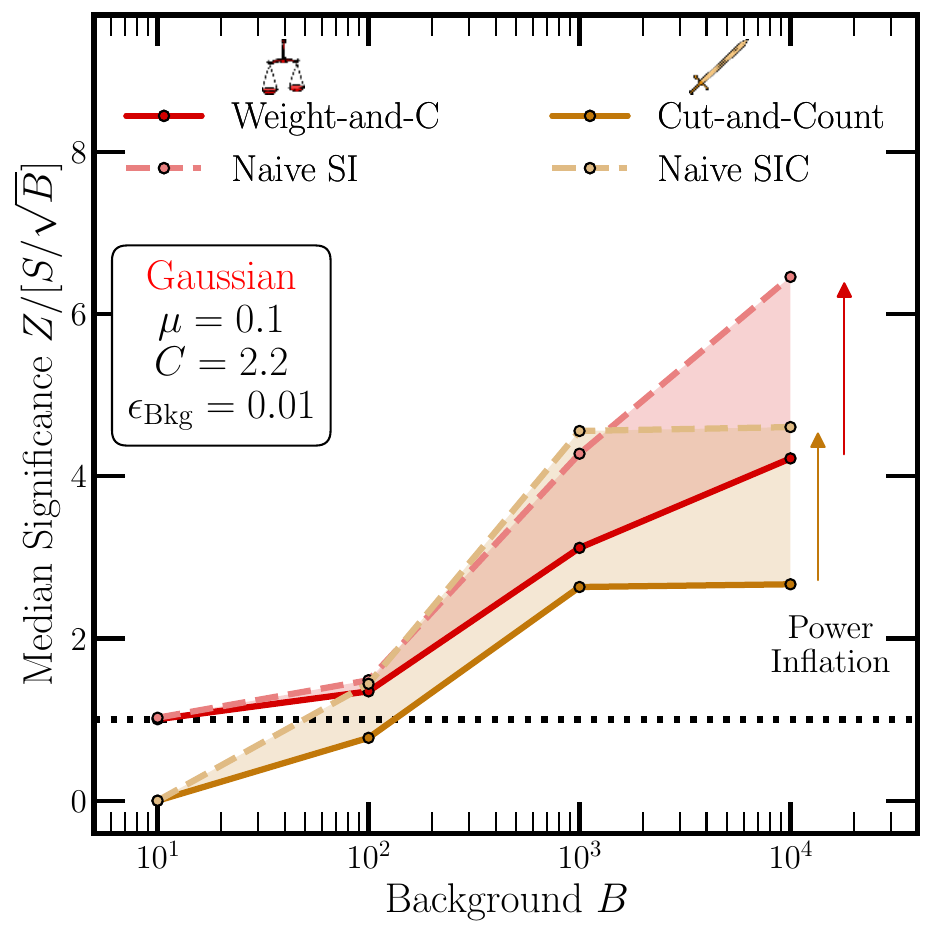}
    \caption{Classifier-only metrics compared to calibrated significances for the Gaussian toy at $\mu = 0.1$ as a function of $B$. Solid lines are the median $Z = \sqrt{t}$ of the BDT-$\hat\ell$ weighted test and of the BDT Cut-and-Count at $\epsilon_\bkg = 0.01$, divided by $S/\sqrt{B}$. Dashed lines, labeled ``Naive SI'' and ``Naive SIC'', are the medians of the significance improvement SI$_w$ and of the significance improvement characteristic SIC from true labels on independent samples. The shaded gap between a dashed line and its solid line, marked ``Power Inflation'', is how much the classifier-only metric overstates the calibrated significance.}
    \label{fig:placeholder}
\end{figure}

In \Fig{placeholder}, we compare the calibrated significances to
 the SIC, $\frac{\epsilon_\sig}{\sqrt{\epsilon_{\bkg}}}$, which is a common classifier-only metric to report.
There is a vast gap between the ``true'' significance and the SIC, highlighting the danger of using SIC as the sole metric for a test's power.
We also show the SI$_w = \frac{\expval{w}_\sig}{\sqrt{\expval{w^2}_\bkg}}$, which is the same classifier-only metric applied to the weights for an apples-to-apples comparison.
Even with this uncalibrated metric, however, \method{} is \emph{still} more powerful.

In general, performance improvements over the Poisson baseline increase with $\mu$, which is shown in \App{toy_power_plot_dump}.
The Asimov, God-given, and BDT derived results also begin to converge as $\mu$ increases.
For extremely small $\mu$, \method{} can occasionally be worse than the pure Poisson analysis on account of having a slightly smaller dataset and extra parameters ($\kappa$) to profile, though even in these cases it still outperforms the Cut-and-Count.
Note that the Asimov predictions for $\ell$ in \Tab{toy_moments} suffer a discontinuity at $\mu = 0$, as it predicts an increase in significance even if the significance happens to be zero, as shown by the Asimov curves tending to a constant.

The Rayleigh tests are a special case since for $1 < C^2 < 2$, the optimal SIC is always below 1.
This does not limit the weighted test whatsoever, although the relative gain in power using weights for this toy is modest compared to the others.
However, this particular dataset exemplifies our main conclusion nicely: there are extreme cases where one should \emph{never} cut, but weighting is still advantageous.

These results highlight the second main benefit of \method{}: \textbf{using your BDT to weigh events rather than cut events is never worse on average, and it can often lead to sizable improvements!}

\section{Physics Application: Finding a Resonance}
\label{sec:lhco_example}

In this section, we will apply \method{} to a common benchmark in particle physics: the LHC Olympics (LHCO) 2020 R\&D dataset \cite{Kasieczka:2021xcg, LHCOlympics}.
The overall setup is very similar to the previous section: we have a resonant mass variable $m_{JJ}$ (which we will define below) and  multiple auxiliary features on which to define a signal-to-background likelihood function, which can be readily learned by a BDT.

We will evaluate the Poisson, BDT-$\hat{r}$ weights, BDT-$\hat{\ell}$-weights, and the BDT Cut-and-Count analyses at the FPRs of [0.3, 0.1, 0.03, 0.01, and 0.003].
We cannot show results for the God-given $r$ and $\ell$ weight tests as we do not have access to the true likelihoods for our signal and background processes (as would be the case for many realistic analyses).

\subsection{LHCO Dataset Outline}

The LHC Olympics 2020 R\&D dataset contains simulated LHC events modeling proton-proton ($pp$) collisions that result in two \textit{jets}, collimated sprays of particles.
Each event contains up to 700 particles with the kinematic observables transverse momentum $p_T$, pseudorapidity $\eta$, and azimuthal angle $\phi$. 

The background process consists of Standard Model Quantum Chromodynamics (QCD) dijet events comprised of quarks $q$ and gluons $g$. 
The signal process is a heavy resonance decay: $pp \rightarrow Z' \rightarrow X(\rightarrow qq)Y(\rightarrow qq)$, where we have produced three \textit{beyond the Standard Model} particles: $Z'$, $X$, and $Y$ with masses of 3.5 TeV, 500 GeV, and
100 GeV respectively. 
We enforce that events have at least one large-radius jet ($R$ = 1) with $p_T > $ 1.2 TeV.
The events are generated with
Pythia 8.219 \cite{Sjostrand:2006za,Sjostrand:2014zea}, and Delphes 3.4.1 \cite{deFavereau:2013fsa}.

Our mass variable is the dijet mass $m_{JJ}$, which roughly corresponds to the mass of the $Z'$. 
For our auxiliary observables, we choose the mass of the lighter jet $m_{J_1}$, the difference in the jet masses $\Delta m_{JJ}$, and the $n$-subjettiness \cite{Thaler_2011} variables $\tau_{{21}_{J_1}}$ and $\tau_{{21}_{J_2}}$.

In addition to the main LHCO dataset, we will also make use of the ``LHCO extended background set'', an independently-generated set of background samples in the [3.3, 3.7] TeV mass window (introduced in \Reference{Hallin:2021wme}). 
These will be used to train our BDT binary classifier.
Since this extended background set follows exactly the same distribution as the LHCO background, we have no background mismodeling errors to account for, and our BDT is thus an ``idealized anomaly detector''~\cite{Hallin:2021wme}.

\subsection{Brief Overview of Analysis Choices}

For an exhaustive explanation of our analysis choices, we refer to \App{full_test}.
Here, we just note a few of the more important choices.
We choose a SR of [3.3, 3.7] TeV and a SB window of [2.9, 4.1] TeV (exclusive of the SR).
Unlike for the toys, we do not know for a fact that our background model (a degree-7 polynomial) is a good background fit, and this can potentially cause miscalibration.
Recall that the free calibration of the weighted \method{} is only guaranteed if the original pure-Poisson analysis is well-calibrated.
To address this, we use the \emph{well-tempered} likelihood~\cite{nachman2026welltemperedlikelihoodhonestconfidence}, which provides a small correction to the test statistic that mitigates potential mismodeling.

\subsection{Calibration Tests}

By Wilks' theorem, all of the tests (Poisson, BDT-weighted, and the high-statistics BDT Cut-and-Counts) should be calibrated for free. 
However, for safety and for illustrative purposes, we will confirm that this is the case.
We construct 1000 null pseudoexperiments by drawing 1000 random instantiations with a mean of 40,014 events across the entire SB-SR-SB mass window (representing 10\% of the total available events), without replacement --- we cannot do bootstrapping on the full 100\%, as if we sample with replacement, there will be undesirable non-Poissonian overlap between the events in our train and test sets. The reduced set has a much more mild $10\%$ overlap, enough to safely neglect.
Since the well-tempering procedure will suppress mismodeling errors that scale with event count, we assume if the calibration holds with  10\% of the total available events, it will also hold with 100\% of the available events.

\begin{figure}
    \centering
    \includegraphics[width=\linewidth]{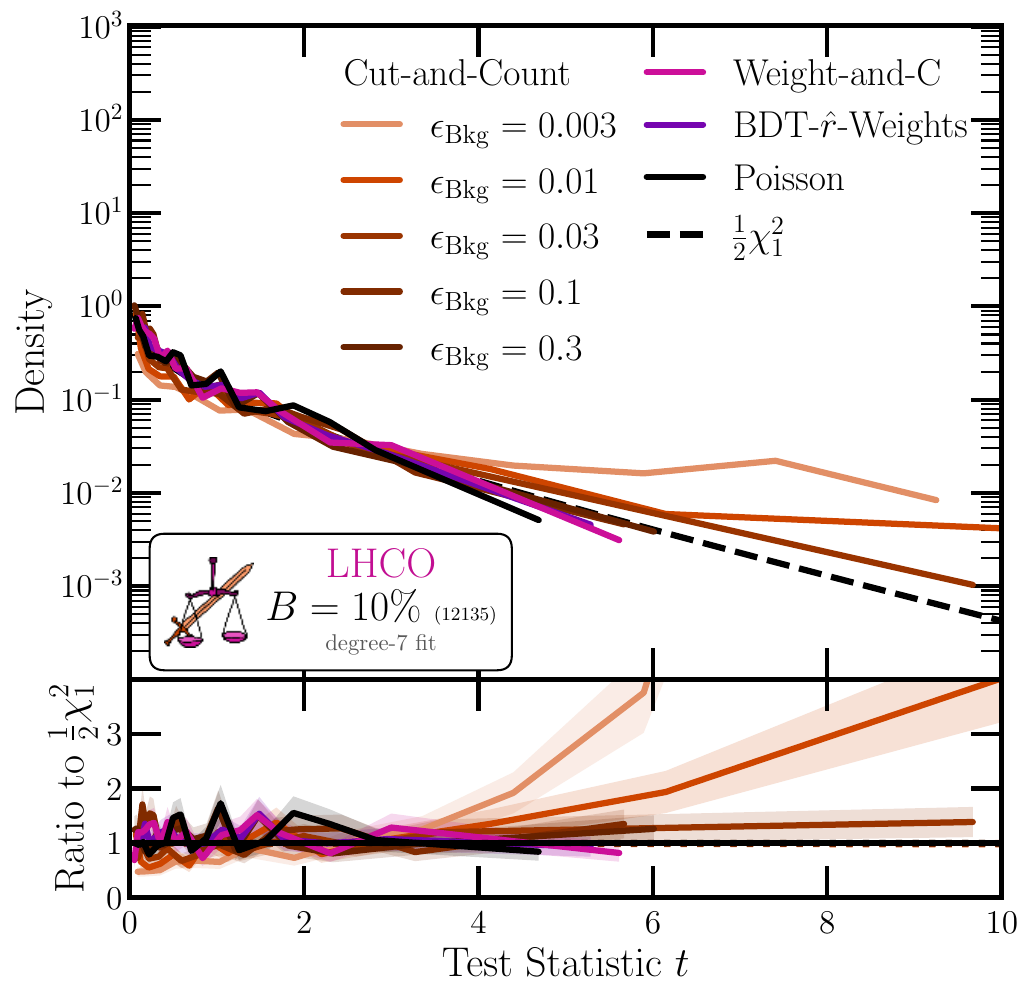}
    \caption{Calibration results for the LHCO dataset example: histograms of the test statistics for BDT-$\hat{\ell}$, BDT-$\hat{r}$, and BDT Cut-and-Count tests at a range of FPRs ($\epsilon_\bkg$). Calibrated tests should follow a $\frac{1}{2}\chi^2$ distribution (dashed black line). Histograms represent 1000 null (background-only) pseudoexperiments, each drawn from 10\% of the available LHCO data. }
    \label{fig:lhco_calibration}
\end{figure}

In \Fig{lhco_calibration}, we show the distributions of the test statistics across 1000 null pseudoexperiments for the BDT Cut-and-Count analyses, BDT-$\hat{\ell}$ weights, and BDT-$\hat{r}$ weights.
Overall, the behavior matches what we saw for the toy datasets in \Sec{toy_calibration}.
Both the BDT-$\hat{\ell}$ and BDT-$\hat{r}$ weight analyses are well-calibrated. 
The BDT Cut-and-Count analyses are calibrated for only the high-to-moderate FPR cutoffs.
Below $\epsilon_\bkg \approx 0.03$, the test statistic distributions for the Cut-and-Count analyses become noticeably uncalibrated, tending to produce more false positives, in line with our expectation of $\mathcal{O}((\epsilon_\bkg B)^{-1/2})$ errors. 
We emphasize, however, that this does not necessarily imply they will be uncalibrated on the full $100\%$ of events, as the $\mathcal{O}((\epsilon_\bkg B)^{-1/2})$ correction should reduce (though a tenfold increase in statistics is expected to only reduce the correction by a factor $\sim \sqrt{10}$, so the $\epsilon_\bkg = 0.003$ cut may still be uncalibrated at high $t$ on the full set).

\subsection{Significance Results}
\label{sec:lhco_power_results}

Having confirmed the calibration, we next evaluate the expected significance of our tests. 
We consider a range of signal injections unequally spaced spanning from $\mu$ = $10^{-3}$ to $10^{-1}$.
For each $\mu$, we create 10 dataset instantiations by taking 100\% of the available background events (note that the background is fixed for every pseudoexperiment; recall that we cannot sample with replacement).
We inject a number of signal events across the SB-SR-SB mass range such that $S = \mu B/(1-\mu)$ is the mean number of events in the SR.

\begin{figure}
    \centering
    \includegraphics[width=\linewidth]{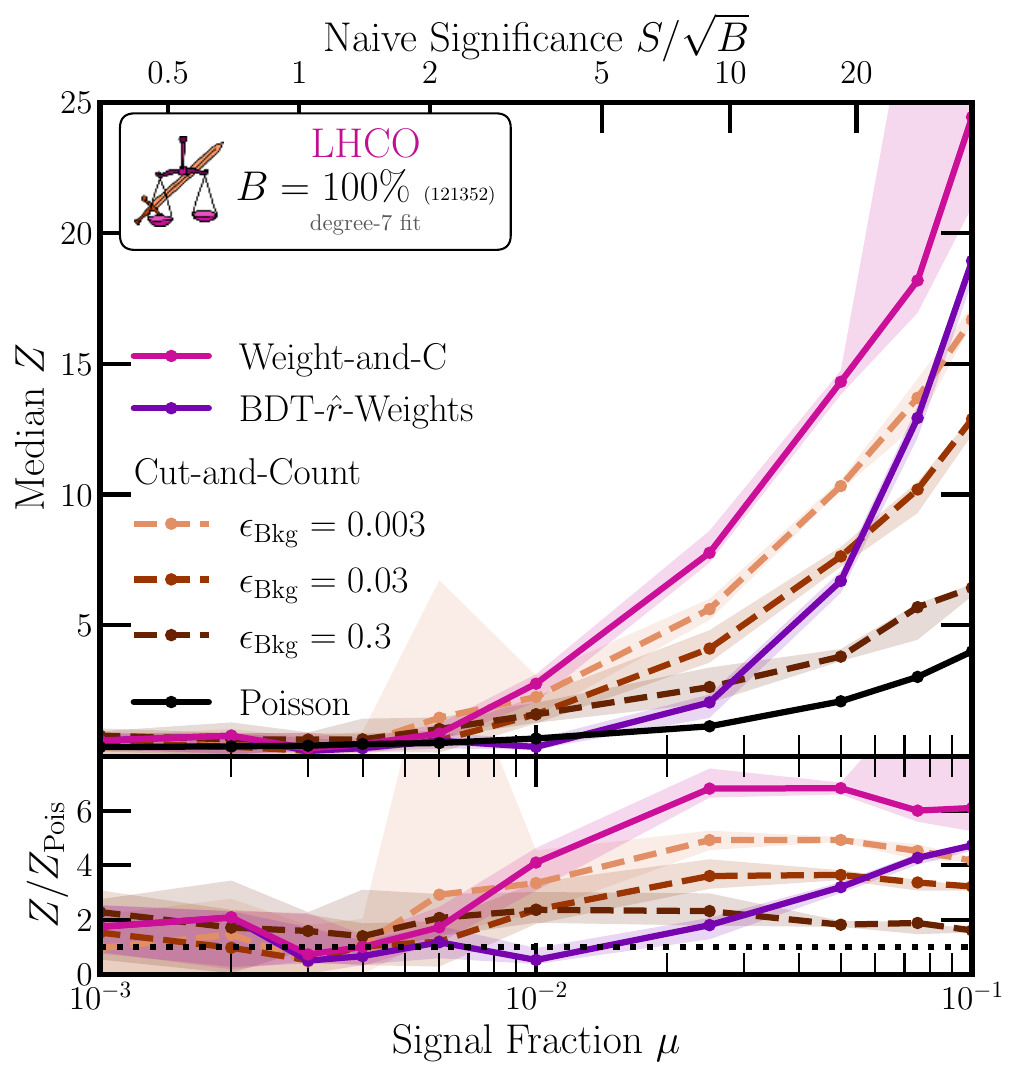}
    \caption{Significance results for the LHCO dataset example: significances for BDT-$\hat{\ell}$, BDT-$\hat{r}$, and BDT Cut-and-Count tests as a function of the signal strength $\mu$. Errorbands show the 25-75 percentiles across 10 pseudoexperiments, each drawn from 100\% of the available LHCO data. }
    \label{fig:lhco_power}
\end{figure}

In \Fig{lhco_power}, we show the significance for all of the considered methods as a function of the injected signal fraction $\mu$.
We have omitted the curves for $\epsilon_\bkg = 0.01$ and $0.1$ to reduce visual clutter, though they behave qualitatively similarly.
We do not show the commonly reported ``$\max$ SIC'' metric here, since it is uncalibrated and thus highly misleading to compare against.
However, we do discuss the SIC in \App{standard_lhco} for comparison with other LHCO studies.
Above $\mu \approx 10^{-2}$, the BDT-$\hat{\ell}$ weights provide the most powerful test by quite a large margin, providing significances significantly larger than those of the closest BDT Cut-and-Count tests we show ($\epsilon_\bkg = 0.003$).
We also note that, as evidenced by \Fig{lhco_calibration}, the low-statistics cut-and-counts may suffer miscalibration on the full dataset, so their displayed significance may be inflated (especially at higher $\mu$).
Below $\mu \approx 10^{-2}$, all of the tests are comparable within errorbands.
The BDT-$\hat{r}$ weights are the worst-performing method for most of the probed signal range, only beating out the BDT-Cut-and-Count tests above $\mu \approx  5\times10^{-2}$.
However, this is not necessarily surprising: we showed in \Sec{optimality_of_ell} that the optimal weights are the $\ell$ weights, so we should expect the BDT-$\hat{\ell}$ weights to also outperform the BDT-$\hat{r}$ weights.
We note that as $\mu$ increases, the performance of the BDT-$\hat{r}$ weights approaches that of the BDT-$\hat{\ell}$ weights, which is to be expected as $\lim_{\mu \rightarrow 1} r(x) = \ell(x)$.

\begin{figure*}
    \centering
    \includegraphics[width=\linewidth]{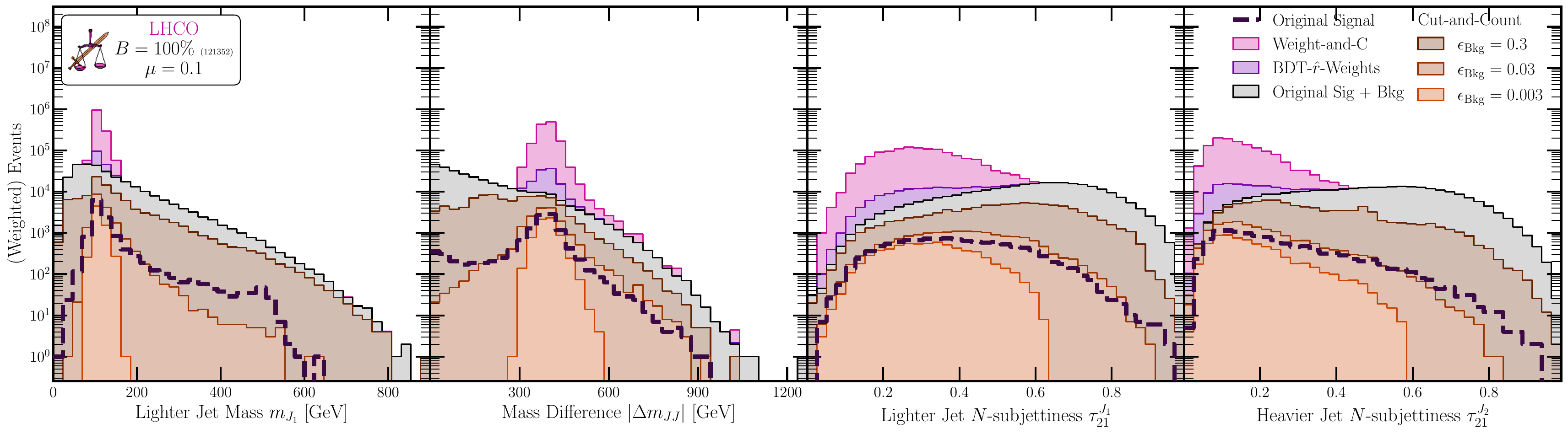}
    \caption{The four LHCO features, before and after cutting or weighting by the BDT score. For clarity, we also show the uncut detected data at a signal fraction $\mu=0.1$ as well as the signal-only distributions. These are not stacked histograms, but rather histograms layered on top of each other, so each layer has strictly more (weighted) events than the last.}
    \label{fig:lhco_features_cuts}
\end{figure*}

\begin{figure*}
    \centering
    \includegraphics[width=0.49\linewidth]{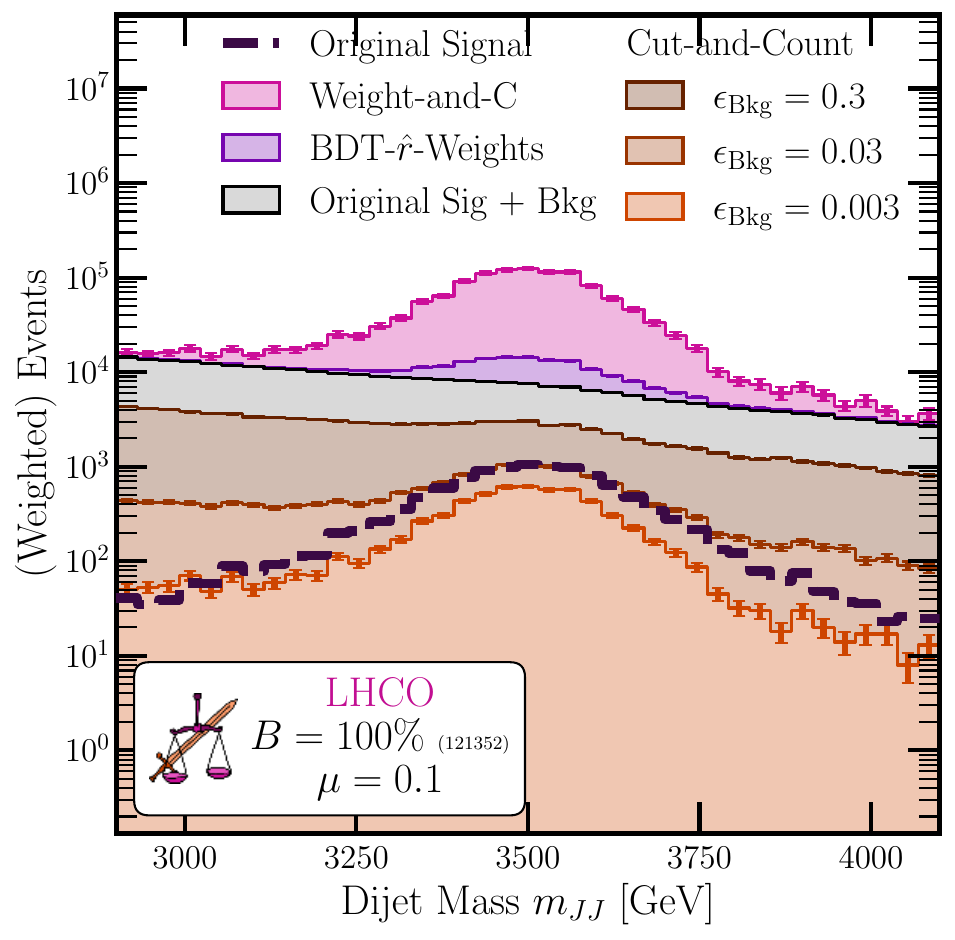}
    \caption{The LHCO dijet mass $m_{JJ}$, before and after cutting or weighting by the BDT score. For clarity, we also show the uncut detected data at a signal fraction $\mu=0.1$ as well as the signal-only distributions. Errorbars are shown on each bin: Poisson errors for the cuts, and SPD-weighted errors for the weighted distributions. These are not stacked histograms, but rather histograms layered on top of each other, so each layer has strictly more (weighted) events than the last.}
    \label{fig:lhco_mass_cuts}
\end{figure*}

Readers familiar with the LHCO literature may notice that our cited significances are a fair bit lower than what is usually given.
In particular, we show BDT Cut-and-Count analyses achieving a significance of much less than 5 for $\mu = 6\times10^{-3}$, while many other works show significances closer to 10 for the same $\mu$.
In \App{standard_lhco}, we examine these differences in more detail.

To visualize the effects of the BDT: in \Fig{lhco_features_cuts} we plot histograms of the four LHCO features.
We show both histograms after cutting on the BDT score at the specific FPR $\epsilon_\bkg$, and after reweighting by the BDT-$\hat{\ell}$ and BDT-$\hat{r}$ weights.
In addition, we show the uncut detected data at a signal fraction $\mu=0.1$ in gray, and we show the original signal distributions as dashed lines.
These plots indicate that the BDT, and therefore the likelihood ratio, is learning to isolate genuine signal: the post-weighted and post-cut histograms closely resemble those of the true signal.

In \Fig{lhco_mass_cuts}, we plot the histogram of the mass variable $m_{JJ}$ after cutting or weighting by the BDT score.
We clearly see the advantages of weighting over cutting: both methods create datasets whose feature distributions have a relatively higher signal fraction, but weighting increases the effective\footnote{The errorbars of the weighted analysis are technically larger by a factor $\sqrt\kappa$ in each bin, so we cannot solely look at the pure weighted event count. Even so, the errorbars on \Fig{lhco_mass_cuts} are minuscule.}  statistics while cutting reduces statistics.

\section{Conclusions}
\label{sec:conclusions}

In this work, we have introduced a new method, \method{}, which is a natural extension of machine-learning Cut-and-Count bump hunt analyses that can be used to elevate signal significances.
If you are already training a classifier to learn the likelihood ratio of signal to background and cutting on that likelihood ratio, then using that same classifier for \method{} requires minimal additional compute: only profiling one more parameter and a cheap Poisson-only $\hat\mu$-extraction (in weakly-supervised or unsupervised analyses).
The benefits of using \method{} are two-fold. 
First, it avoids miscalibration effects that can occur in Cut-and-Count analyses when large cuts reduce the statistics.
In light of the calibration results that we have shown in this work, we encourage the community to always show improvements in terms of calibrated test statistics going forwards, as opposed to just showing classifier-based metrics.
Second, \method{} gives a significance that is at least as powerful as a Cut-and-Count analysis, often more so, with the significance gains increasing with the signal strength. 
For rare signals, we stress that \method{} is no worse than a Cut-and-Count test in every case we tested.

In this work, we have attempted to be careful and thorough in analyzing the properties of \method{}.
However, there remain some aspects that we could not cover and would hope to see expanded upon in future works.
We do not fully investigate the impacts of imperfect BDT training on the mismodeling of the $\hat{\ell}$ and $\hat{r}$ --- while imperfect training still gives a valid test, we have shown that it will be a suboptimal one. 
Since we used an ``idealized anomaly detector'' as our binary classifier (which is trained on ``perfect'' background samples), we did not characterize how systematic uncertainties from background mismodeling would have affected the power of \method{}. 
We would expect these uncertainties to reduce the power of \method{} but not affect the calibration. 
Also, while our framework allows for a generic parameterized $\kappa(m)$, and we expect all results about calibration and power to generically hold, we have only tested profiling over a constant $k$, and we have not studied its effect on power or fits.

As noted in the introduction, the \method{} developed in this work is a more sophisticated version of a method developed in Ref.~\cite{Gambhir_2025}, where we used an earlier version of the BDT-$\hat{\ell}$ weights test to ``rediscover'' the upsilon resonances in the CMS Open Data.
The method of Ref.~\cite{Gambhir_2025} suffered several obstructions to a universal free calibration, including $k$-folding over the test data and estimating $\hat{\mu}$ over all data (leading to double-counting), measuring $\kappa$ rather than profiling it (which suffers if the measurement is low-stats), and a lack of well-tempering to mitigate background mismodeling.
All of these issues have been addressed in formulating \method{}.
We stress that \method{} is not specific to weakly supervised anomaly detection, but is broadly applicable to supervised bump hunts with known or easily accessible $\ell$ weights.

Armed with this new and improved version of \method{}, we plan to expand upon Ref.~\cite{Gambhir_2025} with a sliding window new physics search across the full dimuon mass range in CMS Open Data.  
We hope that this current work has encouraged the bump hunting particle physics community to try out \method{} in their next analyses, both with simulated R\&D benchmarks data and real detected data, and we are excited to wait and see what signals may be found. 

\section*{Code and Data}

All analysis code can be found at \url{https://github.com/rikab/SPDLikelihoods}.
All analysis, results, and figures in this manuscript may be reproduced with the code in this repository.
In particular, we recommend making use of our $\texttt{calc\_test\_statisic}$ function, which can calculate the profiled test statistics we define for any \method{} or Cut-and-Count test and any choice of background function.
The code can be installed as a \texttt{pip} package with 
\begin{align}
    &\texttt{pip install} \nonumber \\
    &\qquad\texttt{git+https://github.com/rikab/SPDLikelihoods} \nonumber
\end{align}
with a simple example available in the \texttt{README} to test the method.

The toy datasets we used may be generated with the code found in this repository.
The LHCO datasets we used may be found at \cite{LHCOlympics}.

\section*{Acknowledgments}

We are thankful to Ben Nachman for early contributions to this work.
We would also like to thank David Shih, Marie Hein, and Ben Nachman for their helpful feedback on the final manuscript.

R.G.\ is supported by the U.S.\ National Science Foundation under grant numbers OAC-2103889, OAC-2411215, and OAC-2417682, and by the U.S.\ Department of Energy Office of High Energy Physics under grant number DE-SC1019775.
R.M.\ is supported by the AI in Science Fellowship, a program of Schmidt Sciences.
This research was conducted using computational resources and services provided by the University of Chicago’s Research Computing Center.
J.T.\ is supported by the U.S.\ National Science Foundation (NSF) under Cooperative Agreement PHY-2019786 (The NSF AI Institute for Artificial Intelligence and Fundamental Interactions, http://iaifi.org/),
by the U.S.\ Department of Energy Office of High Energy Physics under grant Contract Number DE-SC0012567, and by the Simons Foundation through Investigator grant 929241.
J.T.\ also thanks the Institut des Hautes \'Etudes Scientifiques (IHES) and the Institut de Physique Th\'eorique (IPhT) for providing an inspiring sabbatical environment to initiate this research.

Anthropic products (Claude Opus 4.8, Claude Opus 5.5) were used only for minor code assistance and \LaTeX{} formatting assistance.
The code assistance provided by AI was limited to minor debugging and the creation of efficient runscripts for deploying jobs.
All analysis code and manuscript text is human-written.

\appendix

\section{The Test Statistic and its Properties}\label{app:test_statistic}

In this appendix, we derive two important properties of the test statistic $t$ for the Cut-and-Count and weighted \method{} tests: its distribution under the null  (its calibration) and its median value under a signal (its expected significance).
Recall that the statistics of the Cut-and-Count test are equivalent to the standard Poissonian test with $S \rightarrow \epsilon_\sig S$ and $B \rightarrow \epsilon_\bkg B$.

\subsection{The Null Distribution}\label{app:wilks}

We begin by considering the distribution of the test statistic in the absence of signal, i.e.\ $S = 0$, for the Cut-and-Count (Poissonian) tests.
We will do this by evaluating the full Poissonian test statistic, as given by \Eq{test_statistic_poisson}.

First, we must determine the distribution of $\hat{S}$ after profiling over the nuisance parameters $\theta$. 
We write $\log\cL(S, \theta)$ for \Eq{poisson_likelihood} as a function of $S = M_{\rm SR}\lambda_\sig$ and $\theta$.

Ignoring the bound $\lambda_\sig \geq 0$ for now, the two terms of \Eq{test_statistic_poisson} are the maxima over $\theta$ at $S = 0$ and at the best fit observed $\hat S$:
\begin{align}
    t = -2\left[\max_\theta\log\cL(0, \theta) - \max_\theta\log\cL(\hat S, \theta)\right]. \label{eq:t_profile}
\end{align}
We Taylor expand the alternate term around $\hat{S} = S$ to find
\begin{align}
    t = -2\bigg[&\max_\theta\log\cL(0, \theta) - \max_\theta\log\cL(S, \theta) \nonumber\\ 
    &- \frac{1}{2}(I_{SS} - I_{S\theta}I^{-1}_{\theta \theta}I_{\theta S})(\hat{S}-S)^2 + \mathcal{O}((\hat{S}-S)^3)\bigg].\label{eq:taylor}
\end{align}
At $S = 0$, the constant term of the expansion completely cancels the null term, and the linear term is zero by definition of $\hat{S}$. 
The quadratic term of the Taylor expansion is given by
\begin{align}
    -\frac{\partial^2}{\partial S^2}\max_\theta \log \cL &= I_{SS} - I_{S\theta}I^{-1}_{\theta \theta}I_{\theta S} \nonumber \\
    &\equiv I_{SS}(1-\rho) \\
    &= \frac{1}{\text{Var}[\hat{S}]}.
\end{align}
This follows from the fact that the Fisher information matrix is (by definition) minus the expected second derivative of the log-likelihood, and the maximum over $\theta$ forces $\partial_\theta \log \cL = 0$.
We define $\rho$, as in \Eq{rho_variance}, as the ``fractional information loss'' due to nuisance parameters --- that is, without any nuisance parameters, the full Fisher information is just $I_{SS}$.

The cubic term of this expansion is a skew, and we can justify why it is small by appealing to the Poissonian nature of the likelihood.
Since the bin mean $\lambda_b$ is linear in $S$ in the signal region, with $\pdv{\lambda_b}{S} = 1/M_{\rm SR}$ in the SR, the $n^{\text{th}}$ derivative of the full, unprofiled log likelihood with respect to $S$ is given by (for $n \geq 2$)
\begin{align}
    \frac{\partial^n}{\partial S^n}\log\cL = (-1)^{n-1}(n-1)!\sum_{b\in{\rm SR}}\frac{N_b}{(M_{\rm SR}\lambda_b)^n}.
    \label{eq:signal_derivatives}
\end{align}
Replacing $N_b$ with its expectation value $\lambda_b = B/M_{\rm SR}$ and evaluating the $n=2$ derivative gives
\begin{align}
    I_{SS} = \sum_{b\in{\rm SR}}\frac{1}{M_{\rm SR}^2\lambda_b} &= \frac{1}{B},
\end{align}
that is, the fluctuations of $\hat{S}$ are on the order of $\sqrt{B}$.

Assuming both that $B$ is large and $B \gg S$, we have $N_b \sim \lambda_b \approx B/M_{\rm SR}$, so the derivative is of order $B^{1-n}$.
In the Taylor expansion, each $(\hat{S}-S)^n$ is of the order Var$[\hat{S}]^{n/2} \sim B^{n/2}$, so the entire term is order $B^{1-n/2}$.
Therefore, the quadratic term is $\mathcal{O}(B^0)$, and the skew correction is $\mathcal{O}(B^{-1/2})$.
As $B\to\infty$, the skew (and all higher moments) approach zero, meaning that in this limit $\hat{S}$ is Gaussian distributed around $S$.

In the $B \to \infty$ limit at $S = 0$, the only surviving moment is the variance.
Thus, in this limit, we may write
\begin{align}
    t = \frac{\hat{S}^2}{\text{Var}[\hat{S}]} \equiv z^2,
\end{align}
which is precisely a $\chi^2$-distributed random variable.
Here, we have defined
\begin{align}
    z = \frac{\hat{S}}{\sqrt{\var[\hat{S}]}}
\end{align}
as the normalized observed signal.
We bound $\hat{S}$ below by zero, which (because fluctuations are approximately Gaussian) happens half the time, leading to the full $\frac{1}{2}\chi^2$ formula \cite{Chernoff:1954} of \Eq{Wilkes}.

There are two corrections at order $B^{-1/2}$: one from the cubic term of the likelihood, and one due to non-Gaussian fluctuations of $p(z)$.
Note that if the likelihood is correct, meaning that $\mathcal{L}$ is derived from $p(z)$, these two sources are the same.
However, we will keep track of them separately as it will inform us of what happens in the SPD-to-CPD approximation.

First, the cubic term of the Taylor expansion turns $t = z^2$ into
\begin{align}
    t = z^2 - \frac{\gamma_1}{3}z^3,
\end{align}
where $\gamma_1$ is a case-dependent skewness parameter, which is (by definition) the coefficient of the cubic term of \Eq{taylor}.
Second, $\hat{S}$ is not exactly Gaussian-distributed about $S$ since it is built from a (potentially compound) Poisson count.
This enters through the Edgeworth expansion~\cite{Hall:1992}  of $z$, which quantifies subleading corrections to the Central Limit Theorem.
Then, $z = \hat{S} / \sqrt{{\text{Var}[\hat{S}]}}$ is distributed as
\begin{align}
    p(z) = \phi(z)\left[1 + \frac{\expval{z^3}}{6}(z^3 - 3z)\right] + \mathcal{O}\left(B^{-1}\right)
\end{align}
where $\phi(x)$ is the PDF of a unit Gaussian.
When the likelihood is correct, $\gamma_1 = \expval{z^3}$ exactly, which can be seen by explicit computation of the higher-order terms.

We may then combine the two corrections with the change of variables $z \to t$, yielding, for $t \neq 0$
\begin{align}
    p(t) &= \frac{\phi(\sqrt{t})}{2\sqrt{t}} - \frac{\gamma_1}{12}\phi(\sqrt{t}) + \cO(B^{-1}) \nonumber \\ 
    &= \frac{1}{2}p_{\chi^2}^{(1)}(t)  - \frac{\gamma_1}{12}\sqrt{t}\,p_{\chi^2}^{(1)}(t) + \cO(B^{-1}). \label{eq:density_general}
\end{align}
Normalization  then forces the $t = 0$ delta function to be $p(t = 0) = \left[\frac{1}{2} + \frac{\gamma_1}{12}\sqrt{\frac{2}{\pi}}\right]\delta(t)$, which is exactly the form of \Eq{wilks_correction}.

If the likelihood is not correct, then there is a mismatch between $\gamma_1$ from the likelihood and $\expval{z^3}$ from data fluctuations, leading to a modification of \Eq{density_general} by
\begin{align}
    \Delta p(t) &= \bigg[\frac{ \expval{z^3} - \gamma_1}{12}\left(t^{3/2} - 3\sqrt{t} \right)\bigg]p_{\chi^2}^{(1)}(t) + \cO(B^{-1}), \label{eq:density_general_incorrect}
\end{align}
with a corresponding change to the delta function term at $t = 0$.
While this does scale with $\mathcal{O}(B^{-1/2})$, the $t^{3/2}$ scaling and a large skew mismatch can make this correction relatively large.

In the case of a degree-0 polynomial, it is possible to calculate $\gamma_1 = \expval{z^3}  \equiv \frac{\expval{\hat{S}^3}}{\text{Var}[\hat S]^{3/2}}$ from
\begin{align}
    {\rm Var}[\hat S] &=  \frac{B}{1-\rho}, \nonumber \\
    \expval{\hat S^3} &=  \frac{1-2\rho}{(1-\rho)^2}B. \label{eq:cumulants}
\end{align}
This gives
\begin{align}
    \gamma_1^{\rm Flat} = \frac{1 - 2\rho}{\sqrt{B(1-\rho)}},
\end{align}
as in \Eq{correction}.
This concludes our treatment of the calibration of the Cut-and-Count test.

Next, we turn to evaluating the calibration of the weighted test of \Sec{new_method} with the test statistic $t^{\rm SPD}$.
Unlike the Poisson test, \method{} has more unknowns, including  $\kappa_b$, with its own nuisance parameters in both fits.
Our strategy will be to first consider $\kappa$ fixed to its true value, show it is still calibrated, and then show that fluctuations due to profiling are subleading in the large $M_{\rm Bins}$ limit.

At a fixed value of $\kappa_b$ per bin, \Eq{spd_scale} makes $t^{\rm SPD}$ exactly equal to the Poisson test statistic of the rescaled sums $W_b/\kappa$.
Since the likelihood treats each as a Poisson count, $t = \hat S^2/{\rm Var}[\hat S]$ requires their variance to equal their mean.
With $\lambda_b$ as the expected sum of weights (recall we have absorbed a factor of $\expval{w}$ into $\lambda$), bin $b$ holds a Poisson number of events with mean $\lambda_b/\expval{w}_\bkg$.
We want to check that the mean and variance of the SPD are equal, given by (respectively)
\begin{align}
    \expval{\frac{W_b}{\kappa_b}} = \frac{\lambda_b}{\kappa_b}, \qquad {\rm Var}\left[\frac{W_b}{\kappa_b}\right] = \frac{\lambda_b\expval{w^2}_\bkg}{\kappa_b^2\expval{w}_\bkg}.
\end{align}
Equality is achieved exactly at $\kappa = \expval{w^2}_\bkg/\expval{w}_\bkg$ per bin, the definition of $\kappa$ (\Eq{kappa_def}), which is the value that SPD-to-CPD matching predicts.
Thus for $\kappa$ fixed to its true value, the SPD is truly just a Poisson test with the substitution $B \to W/\kappa$, so Wilks' theorem holds identically to the Poisson case in the $B \to \infty$ limit.

The coefficient of the $\mathcal{O}(B^{-1/2})$ correction receives contributions from the SPD likelihood's third moment not being equal to the true third moment of the CPD data, as in \Eq{density_general_incorrect}. 
The skew mismatch, $\expval{z^3} - \gamma_1$, leads to a correction of
\begin{align}
    \Delta p_{\rm SPD}^{\rm CPD}(t) 
    &= \frac{\gamma_1}{12}\left[\left(\frac{\expval{w}_\bkg\expval{w^3}_\bkg}{\expval{w^2}_\bkg^2} - 1\right) \right. \nonumber\\
    &\qquad\left. \times (t^{3/2} - 3\sqrt{t})\right] \,
    p_{\chi^2}^{(1)}(t).
    \label{eq:spd_correction}
\end{align}
This has the potential to be quite large, especially for the God-given $\ell$ weights of our high skew toys.
But as shown in \Fig{summary_null_high}, this dissipates with $B$ (albeit slowly).
The interesting exception is the Rayleigh toy, where the third moment is genuinely infinite, so this coefficient does not exist and the convergence is slower than $\mathcal{O}(B^{-1/2})$.

We now justify why profiling over $\kappa$ only has a subleading effect.
As a simplifying assumption, we will assume that $\kappa$ is constant across all bins (i.e $\kappa =\kappa_b$), rather than a generic polynomial. 
This is what is done with all tests presented in this paper, though in principle our framework allows this to be flexible.
This only has the effect of changing the $\mathcal{O}(M_{\rm Bins}^{-1})$ coefficients we calculate, but not the order of the corrections.
For this argument, we will only work to order $\mathcal{O}(B^0)$, and we will not compute the skew-related $\mathcal{O}(B^{-1/2})$ corrections.

When profiling over $\kappa$, we can incorporate it into the Fisher information matrix.
The mixed derivatives $\partial_\lambda \partial_\kappa \log \text{SPD}$, in the large $W_b / \kappa$ limit, have zero mean.
This implies that the off-diagonals $I_{\theta \kappa}$ and $I_{S\kappa}$ are zero --- thus, $\kappa$ adds nothing to $\rho$.

However, profiling \emph{can} change $t$.
In the large $W_b / \kappa$ limit (where we can apply Stirling's approximation to $\log\Gamma$), the observed value of $\hat{\kappa}$ at an observed fit $\hat{\lambda}$ (for either the null or the alternate) is given by
\begin{align}
    \hat\kappa = \frac{2}{M_{\rm Bins}}\sum_b\left[W_b \log \frac{W_b}{\hat\lambda_b} - (W_b - \hat\lambda_b)\right], \label{eq:kappa_hat}
\end{align}
which leads to the full test statistic
\begin{align}
    t^{\rm SPD} &= M_{\rm Bins}\log\left(1 + M_{\rm Bins}^{-1}\frac{\kappa}{\tilde\kappa}t^{\rm Pois}\right) \nonumber \\
    &= \frac{\kappa}{\tilde\kappa}\,t^{\rm Pois} - \frac{1}{2M_{\rm Bins}}\left(\frac{\kappa}{\tilde\kappa}\,t^{\rm Pois}\right)^2 + \cO(M_{\rm Bins}^{-2}). \label{eq:kappa_profiled}
\end{align}
Here, $\tilde\kappa$ is the observed $\hat\kappa_{\rm alt}$ specifically in the alternate term of the likelihood.
We put a tilde rather than a hat to help distinguish it from $\hat{k}_{\rm null}$.
The first term rescales $t^{\rm Pois}$ by $\kappa/\tilde\kappa$, and the second term is the cost of fitting $\kappa$ separately in the null and alternate fits, which is suppressed by $t^{\rm Pois}/M_{\rm Bins}$\footnote{That is, the cost of profiling is larger if the test statistic is already large}.
This changes the distribution of $t$ through the distribution of $\tilde{\kappa}$ and through the potential dependence of $\tilde{\kappa}$ with $t^{\rm Pois} = z^2$.

It is useful to expand upon \Eq{kappa_hat} for the alternate fit $\tilde\kappa$ as
\begin{align}
    \frac{M_{\rm Bins} \tilde\kappa}{\kappa} &= \sum_b \frac{(W_b - \hat{\lambda})^2}{\kappa \lambda_b}\left[1 + \mathcal{O}(B^{-1/2})\right],\label{eq:kappa_chi_squared}
\end{align}
that is, $\tilde\kappa$ is determined by the residuals of the $\lambda_b$ fit.
This alternate fit has $d + 2$ parameters: $d+1$ from the polynomial $\lambda$, and one more for $S$.

First, we establish that $\tilde{\kappa}$ is uncorrelated with $t^{\rm Pois} = z^2 $.
In the large $B$ limit, $\tilde \kappa$ is  a function of a vector over bins of Gaussian residuals $(W_b - \hat{\lambda}_b)$.
Because these residuals are uncorrelated with $\hat{S}$, $\tilde \kappa$ is also uncorrelated with $\hat{S}$. 
For Gaussian residuals, zero correlation implies independence, and therefore $\tilde \kappa$ is also uncorrelated with $z$ and $t^{\rm Pois}$ (in the large $B$ limit). 

So, only the distribution of $\tilde\kappa$ matters at leading order in $B$.
The combination on the left hand side of \Eq{kappa_chi_squared} is exactly a $\chi^2$ distribution with $M_{\rm Bins} - (d + 2)$ degrees of freedom (a sum of $M_{\rm Bins}$ unit Gaussians, but $d+2$ of them are fixed by the $\hat\lambda$ fit).
Defining, for simplicity
\begin{align}
    k &\equiv \frac{M_{\rm Bins} \tilde \kappa}{\kappa}; \\ 
    \nu &\equiv M_{\rm Bins} - (d + 2)
\end{align}
and using the fact that we now know the distributions of $k$ and $t^{\rm Pois}$, we may combine them to calculate the distribution of $t^{\rm SPD}$ using \Eq{kappa_profiled} in the $B \to \infty$ limit as
\begin{align}
    p_{\SPD}(t^{\SPD}) = &\int_0^\infty dk \, p_{\chi^2}^{(\nu)}(k) \, \int_0^\infty dt^{\rm Pois} \frac{1}{2}p_{\chi^2}^{(1)}(t^{\rm Pois}) \nonumber \\
    &\times \delta\left(t^{\rm SPD} - M_{\rm Bins}\log(1 + \frac{t^{\rm Pois}}{k})\right).
\end{align}
This integral can be performed exactly and expanded as a series in $M_{\rm Bins}^{-1} as$\footnote{This distribution is related to the ``Student $t$'' distribution~\cite{Student:1908}.}

\begin{align}
    p_{\SPD}(t) &= \frac{\Gamma(\frac{\nu + 1}{2})}{\Gamma(\frac{\nu}{2})} \frac{e^{-(\nu-1)t / (2M_{\rm Bins})}}{2M_{\rm Bins}\sqrt{\pi (e^{t/M_{\rm Bins}} - 1)}} \nonumber \\
    &= \frac{1}{2}p_{\chi^2}^{(1)}(t) \left[1 + \frac{(2d+5)(t-1)}{4M_{\rm Bins}}\right] + \mathcal{O}(M_{\rm Bins}^{-2}).
\end{align}
Thus, we have shown that the distribution is only modified by a factor of $M_{\rm Bins}^{-1}$ when profiling.
The weighted \method{} test therefore follows the expected asymptotic $\frac{1}{2}\chi^2$ distribution in the large $B$ and large bins limit, as desired.

\subsection{The Median Test Statistic}\label{app:median_t}

We begin by evaluating the distribution of the test
statistic in the presence of signal, i.e.\ $S > 0$, for the Cut-and-Count tests.
With a signal $S > 0$, the distribution of $t$ characterizes the power of the test.
As a simple scalar summary, we will focus on the median value of the test statistic, $\text{med}[t]$, the \emph{expected significance} of \Sec{significance_poisson}.

We define $t$ below, adding and subtracting the likelihood $-2\log \cL(S, \theta)$ for convenience:
\begin{align}
    t = {} & -2\left[\max_\theta\log\cL(0, \theta) - \max_\theta\log\cL(S, \theta)\right] \nonumber \\
    & -2\left[\max_\theta\log\cL(S, \theta) - \max_\theta\log\cL(\hat S, \theta)\right]. \label{eq:t_split}
\end{align}
The first term compares two hypotheses at a distance $S$ from each other, which is not small.
The second term involves only the small distance $S - \hat{S} \sim \sqrt{\text{Var}[\hat{S}]}$, which is subleading in the limit of large $B$.

We start by expanding the first term around the \emph{Asimov dataset} for which every count equals its expectation ($N_b = \lambda_b$) at the true $S$ and $\theta$, and on which the alternate fit returns $\hat{S} = S$.
We will call this statistic $t_A$.
It is convenient to replace these means with \emph{medians}, as medians commute through computations.
Thus, we are computing $\text{med}[t_A]$.

On the Asimov dataset, the alternate fit sits at the true rates $\lambda_b$ and the null fit at the background $\lambda_{\bkg,b}(\theta)$.
We expand \Eq{t_split} to second order in the difference between the alternate and null, writing $\lambda_b$ for the alternate-fit bins (including $S$) and $\lambda_{\bkg, b}$ for the null-fit bins (excluding $S$) as
\begin{align}
    t_A &= \min_\theta\, 2\sum_b\left[\lambda_b\log\frac{\lambda_b}{\lambda_{\bkg,b}(\theta)} - \lambda_b + \lambda_{\bkg,b}(\theta)\right] .
\end{align}
With $\theta$ measured from its true value, the background-only model misses the data in bin $b$ by
\begin{align}
    \lambda_b - \lambda_{\bkg,b}(\theta) = S\partial_S\lambda_b - \theta\cdot\partial_\theta\lambda_b.
\end{align}

Expanding to second order in $\cO(S/B)$, we recover

\begin{align}    
    t_A &= \min_\theta\sum_b\frac{\left(S\partial_S\lambda_b - \theta\cdot\partial_\theta\lambda_b\right)^2}{\lambda_b}  \nonumber \\
    &= \min_\theta\left[S^2 I_{SS} - 2S\,\theta\cdot I_{\theta S} + \theta\cdot I_{\theta\theta}\,\theta\right] \nonumber \\
    &= S^2\left(I_{SS} - I_{S\theta}I^{-1}_{\theta\theta}I_{\theta S}\right) \nonumber\\
    &= \frac{S^2}{{\rm Var}[\hat S]} \nonumber \\
    &= \frac{S^2}{B}(1-\rho). \label{eq:asimov}
\end{align}
This is the final expected median power of \Eq{median_t}.
This concludes our treatment of the power of the Cut-and-Count test.

We now wish to calculate the median significance of using weights with \method{}.
As in \App{wilks}, our strategy will be to first consider a fixed $\kappa$, then show that profiling it has only subleading effects.

At fixed $\kappa$, \Eq{spd_scale} makes the weighted $t$ the Poisson test statistic of the rescaled sums $W_b/\kappa$, so the derivation above applies to them unchanged.
On the Asimov dataset their signal and background are
\begin{align}
    S \to \frac{S\expval{w}_\sig}{\kappa}, \qquad B \to \frac{B\expval{w}_\bkg}{\kappa} = \frac{B\expval{w}_\bkg^2}{\expval{w^2}_\bkg},
\end{align}
by \Eq{kappa_def}.
As in \App{wilks}, $\rho$ is unchanged by profiling $\kappa$ and \Eq{asimov} gives
\begin{align}
    t_A^w = \frac{S^2\expval{w}_\sig^2}{B\expval{w^2}_\bkg}(1-\rho)\left[1 + \cO\left(\frac{S\expval{w}_\sig}{B\expval{w}_\bkg}\right)\right],
    \label{eq:median_t_weighted}
\end{align}
which provides the \method{} significance $z_w$ of \Eq{z_weights}.

As in the calibration, profiling over $\kappa$ will only affect this power by a relative order of $M_{\rm Bins}^{-1}$, though the correction itself grows with the signal strength $t$.
Defining $t^w$ to be the test statistic of the unprofiled likelihood evaluated on weighted counts, then in analogy to \Eq{kappa_profiled}, profiling modifies the test statistic to
\begin{align}
    t^{\rm SPD} &= M_{\rm Bins}\log(1 + M_{\rm Bins}^{-1}\frac{\kappa}{\tilde \kappa}t^w) \nonumber \\
    &= \frac{\kappa}{\tilde{\kappa}}t^w - \frac{1}{2}M_{\rm Bins}^{-1} (\frac{\kappa}{\tilde{\kappa}}t^w)^2 + \mathcal{O}(M_{\rm Bins}^{-2})
\end{align}
where $\tilde \kappa$ is again the observed $\hat{\kappa}_{\rm alt}$ of the alternate fit.
Rather than checking the entire distribution, we will just reason about how the expected value of $t$ changes.
Since $\log(1+x) \le x$, the first line gives $t^{\rm SPD} \le \frac{\kappa}{\tilde\kappa}t^w$ on every dataset, so profiling can only lower the test statistic (as expected).

To estimate the size of this loss, we take the expectation value\footnote{In this case, means are easier than medians, and we are only being approximate} of the second line.
Unlike the null case, the presence of signal changes the ``true'' $\kappa$ value in the SR to
\begin{align}
    \kappa_{\rm SR} &= \frac{B\expval{w^2}_\bkg + S\expval{w^2}_\sig}{B\expval{w}_\bkg + S\expval{w}_\sig}.
\end{align}
However, this does not change the scaling of the mean:
\begin{align}
    \expval{\kappa/\tilde\kappa} = 1 + \mathcal{O}(M_{\rm Bins}^{-1})
\end{align}
Using Jensen's inequality, $\expval{(t^w)^2} \ge \expval{t^w}^2$, we may bound:
\begin{align}
    \expval{t^{\rm SPD}} \le \expval{\frac{\kappa}{\tilde\kappa}}\expval{t^w}\left(1 - \frac{\expval{t^w}}{2M_{\rm Bins}}\right) + \mathcal{O}(M_{\rm Bins}^{-2}).
\end{align}
where the quadratic $\frac{\kappa}{\tilde\kappa}$ can be ignored to this order.
The first factor is just a signal-independent rescaling, already absorbed in calibration.
The second term is a power loss that grows with the signal size.
As long as $t^w \ll M_{\rm Bins}$, this matters little, though for the extremely high-$\mu \sim 10\%$ LHCO examples, where $\sqrt{t} \sim \mathcal{O}(20)$, these corrections can be appreciable.

\section{The Full \method{} Procedure}
\label{app:full_test}

In this section, we describe the full operational procedure for the toy analysis in \Sec{toy_experiments} and the LHCO analysis in \Sec{lhco_example}.

\subsection{Data and Binning}

We are given a dataset of $N$ events, each consisting of a mass variable $m$ and features $x$.
We bin the events in $m$ and delineate the SR and SB regions.
Independently of this detected dataset, we will need some way of generating background-like data in the SR.
This dataset will be used as the background-only sample to train the BDTs, and it will also be used to determine FPR cutoffs. 
There is a large body of work on constructing realistic background samples for resonant anomaly detection \cite{hepmllivingreview}.
However, in this work we prefer to not consider the mismodeling errors and extra compute time that these background construction methods introduce.
Instead, we use a set of background samples that is generated i.i.d. from the same distribution as the detected background.
In the literature, a binary classifier trained in this way is sometimes called the ``idealized anomaly detector''~\cite{Hallin:2021wme}. 

In our toys, $m$ is uniform on $[-1, 1]$, in $M_{\rm Bins } = 501$ equal bins, the central $M_{\rm SR} = 5$ of which form the SR, so $\rho = 5/501$.
Each bin holds a Poisson number of background events with mean $B / M_{\rm SR}$, and each SR bin holds a Poisson number of signal events with mean $S/M_{\rm SR}$, where $S = \mu B / (1-\mu)$.
Each event carries one feature $x$, drawn from $p_{\bkg}$ or $p_{\sig}$ respectively, independently of $m$.
We take the background fit to be a degree-0 (flat) polynomial.

For the LHCO dataset, we bin the mass window [2.9, 4.1] TeV into 225 equally sized bins, and we take the central 75 bins (across [3.3, 3.7] TeV) to be the SR.
There are 121,352 background events in the SR and 278,787 background events in the SB, for a total of 400,139 background events.
We take the background fit to be a degree-7 polynomial in the Legendre basis.
Signals can be injected at a desired fraction $\mu$.
When doing calibration studies, we subsample without replacement across the entire SB-SR-SB window to create pseudoexperiments, where each pseudoexperiment has a Poisson mean of 40,014 events (10\% of the entire pool).
When doing power studies, we inject a number of signal events across the SB-SR-SB mass range such that $S = \mu B/ (1 - \mu)$ is the mean number of events in the SR (with $B$ = 121,352).
Unlike in the toy examples, the LHCO example contains some amount of ``signal leakage'' ($\approx 20\%$ of the injected signal events go into the SB), which is an effect that often occurs in real data.

\subsection{The Poisson Test}

First, we define the ordinary Poissonian counting test on the binned mass data using the likelihood in \Eq{test_statistic_poisson}.
To do so, we must determine the profile likelihood $-2\log\cal{L}$  for both the ``alternate'' and ``null'' terms of \Eq{test_statistic_poisson}, each of which requires a fit over nuisance parameters and $S$.
We use the SLSQP~\cite{Kraft:1988} minimizer of SciPy~\cite{Virtanen:2019joe}
 with a tolerance of $10^{-12}$, subject to $S \geq 0$ and $B \geq 0$ in every bin.
The null term fit is seeded by an ordinary least squares fit to the sideband counts, and the alt term fit is seeded from the null term fit.
To reduce the chances of the likelihood of being stuck in local minima, for both fits the initial parameters are also jostled by $0.1$ standard deviations (derived from the fit covariance matrix) five times.
We keep the fit with the lowest $-2\log\cal{L}$ across all fit initializations.

\subsection{Weight Calculations and Splits}

Next, we prepare the feature-based tests.
First, we build test, training, and validation sets.
We define $f$ to be the test set fraction.
It is important, for the sake of ensuring Poissonian statistics, that the events are selected binomially: every event has a probability $f$ of landing in the test set, rather than an exact proportion $f$ of the dataset being the test set.
The Cut-and-Count tests and all weighted tests will only use the test set data.
The remaining $1-f$ events are used to train and validate a machine learning model, which is trained  to discriminate the observed SR data and the constructed SR background and thus learn their likelihood ratio.
In the toys, we take $f = 0.75$, though we have experimented with $f = 0.5$ and $f = 0.9$ and not found appreciable differences.
In the LHCO study, we take $f = 0.7$.
We also considered $f = 0.5$ and $f= 0.9$, which gave qualitatively similar but quantitatively slightly worse results. 

For our machine learning model, we train an ensemble of Boosted Decision Tree (BDT) classifiers (implemented with \textsc{XGBoost}~\cite{Chen_2016}) with the binary cross-entropy loss to separate the training set in the SR (label 1) from a background-like dataset (label 0).
The background-like dataset comes from a held-out idealized sample.
To aid in training, we ``oversample'' the background-like dataset by a factor of $5\times$ for the toys and $2\times$ for the LHCO to minimize the statistical errors due to the background model.
The classes are weighted so that the BDTs see balanced classes.
The specific BDT settings we choose are summarized in \Tab{bdt_settings}, motivated by our own tunings and similar BDTs used in the literature. 
The toy examples are simple enough that anything but a lightweight BDT overfits.
The choice of BDT architecture for the LHCO example is specifically inspired by the architecture from \cite{Finke:2023ltw}; while we tried a more lightweight architecture, we found it to be less powerful.

\begin{table}[tbp]
\centering
\caption{Settings of the XGBoost BDT ensembles of the toys and of the LHC Olympics data. }
\begin{tabular}{l c c}
\hline
 & Toys & LHCO \\
\hline
Members & 30 & 50 \\
Trees per member & $\leq 100$ & $\leq 200$ \\
Tree depth & 1 & unlimited \\
Leaves per tree & 2 & $\leq 31$ \\
Learning rate & 0.1 & 0.1 \\
Subsampling per tree & 70\% & None \\
Early stopping & 10 rounds & 10 rounds \\
Validation fraction & 0.2 & 0.5 \\
Inputs & $x$ & $m_{J_1}$, $\Delta m_{JJ}$, $\tau_{{21}_{J_1}}$, $\tau_{{21}_{J_2}}$ \\
Oversampling & $5\times$ & $2\times$ \\

\hline
\end{tabular}
\label{tab:bdt_settings}
\end{table}

Additionally, we re-run the Poissonian analysis solely on the train and validation set to extract an estimate $\hat{\mu}$.
This can be used to construct the weight functions $\hat{r}$ and $\hat{\ell}$, which are evaluated on the test set.
It is possible for $\hat{\ell}$ to be negative on some test set events; these weights are zeroed out, which is equivalent to a mild cut.
When $\hat\mu$ is at or below a threshold $\mu_{\rm min} = 10^{-6}$, we assume that the estimate of $\mu$ is consistent with zero.
In this case, we use the $\hat r$ weights in place of the $\hat\ell$ weights, since the $\hat r$ are well-defined in the background-only case.

Before using the weights to calculate any test statistic, it is convenient to first rescale all weights such that the mean of the background-only weights is 1.
While the test statistic is scale-invariant, this is numerically useful and makes interpreting the weights easier, especially since a ``perfect'' BDT should have achieved this mean weight of 1 on background-only events.
For the toy studies done in \Sec{toy_experiments}, this is done by rescaling by the SB weight means.
For the LHCO studies done in \Sec{lhco_example}, we must take another approach since the SB has some amount of signal contamination. 
Instead, we rescale by the mean weights of a held-out set of background samples (events from the same distribution as the non-detected-data class used to train the BDT). 

\subsection{Cut-And-Counts and Weighted Tests}

Next, we carry out the calculation of the test statistics for the Cut-and-Count, $r$-weights, and $\ell$-weights analyses.
The Cut-and-Counts use the same Poissonian test statistic of \Eq{test_statistic_poisson} on the reduced dataset, while the weighted tests use the SPD-based likelihood of \Eq{test_statistic_spd}.
For the weighted tests, we must profile over an additional nuisance parameter $\kappa$.
The minimization procedure is otherwise identical to the Poissonian test.

For the Cut-and-Counts, it is necessary to specify FPR thresholds $\epsilon_\bkg$.
This is done by estimating the efficiency of cuts on a small held-out SR background sample (events from the same distribution as the non-detected-data class used to train the BDT) until the desired efficiency threshold is reached.

\subsection{Well-Tempered Likelihoods}

For the LHCO analysis, the degree-7 polynomial is an imperfect fit for the background.
Moreover, since the statistics are so high, any mismodeling will cause Wilks' theorem to drastically fail, with the mean test statistic scaling with $N$.

To combat this, we use the \emph{well-tempered likelihood}, introduced in \cite{nachman2026welltemperedlikelihoodhonestconfidence}.
The tempered test-statistic $t'$ is given by
\begin{align}
    t' = \frac{t}{\gamma}\qquad \gamma = \max(1, \frac{\chi^2_P}{n_{\rm bins} - n_{\rm par}}),
\end{align}
where
\begin{align}
    \chi^2_P &= \sum_b \frac{(W_b - \hat{\lambda_b})^2}{\kappa \hat{\lambda_b}}.
\end{align}
These parameters are evaluated on the alt fit with $\kappa = 1$ for the unweighted tests.
$n_{\rm bins}$ is the total number of bins used in the fit; recall that in the likelihood, the SR is treated as one bin.
On data whose background is well-described by the chosen fit, $\chi_P^2$ is small and therefore the test statistic is unaltered.
Otherwise, $\chi^2_P$ scales with $N$ and the mismodeling tends to cancel out, at the price of lower \emph{apparent} power. The actual power is unchanged, as the higher apparent power is caused by miscalibration from failing to satisfy the conditions of Wilks' theorem.
Our tests have shown that a degree-7 polynomial on its own is not well-calibrated, but a well-tempered one is and scales nicely with $N$.
We have also seen that a degree-11 polynomial is flexible enough to cover any mismodeling, but is in fact so flexible that it eats up all the power, making for a poor test.
The final reported results are calibrated test statistics for each test.

\section{Compound and Scaled Poisson Distributions for Sums of Weights}\label{app:sum_of_weights}

In this appendix, we review the statistics of sums of weighted Poisson counts. 
Suppose we have a Poisson random variable $N$ with mean $\lambda$ describing an observed number of events. 
Each event $i$ carries a feature $x_i$, distributed according to $p_x(x)$. 
We are interested in computing the distribution of
\begin{align}
    W = \sum_{i = 1}^N w(x_i),
\end{align}
where $w$ is some weighting function.
We will consider three cases:
\begin{itemize}
    \item \textbf{Poisson}: The trivial case of $w(x) = 1$. 
    \item \textbf{Cut-and-Count}: The case where $w(x) = \Theta(f(x) - f_0)$, i.e.\ where the weights are always 0 or 1.
    \method{} should reduce to a Cut-and-Count in this limit. 
    \item \textbf{Generalized Weights}: The case of interest for \method{}.
    This includes the case where $w(x) = r(x)$ or $w(x) = \ell(x)$, either for the true likelihoods or their approximations.
\end{itemize}
 
The exact distribution of $p(W | \lambda; w, p_x)$ is called the \emph{Compound Poisson Distribution} (CPD) --- note that it depends on the choices of functions $w$ and $p_x$.
Calculating the density for the CPD is typically intractable, so instead we use the \emph{Scaled Poisson Distribution} (SPD)~\cite{Bohm:2013gla} as an approximation.
We review both below.

\subsection{The Compound Poisson Distribution}\label{app:CPD}

The log-probability for a set of $N$ observed weights $w_i$ is given by\footnote{It is technically redundant to refer to $N$ separately when we have $\{w_i\}$, as the cardinality of that set is already $N$. Nevertheless, we will write both $\{w_i\}$ and $N$ to emphasize that $N$ has a special role.} 
\begin{align}
    \log(p(\{w_i\}, N)) &= \sum_{i = 1}^N \log(p_w(w_i)) + \log({\rm Pois}(N; \lambda)), \label{eq:marked_poisson}
\end{align}
where we have defined
\begin{align}
    p_w(w_i) = p_x(w^{-1}(w_i)) \left|\frac{dx}{dw}\right|
\end{align}
as the probability density of observing a single weight $w_i$.

The probability of observing $W = \sum_{i = 1}^N w_i$ is then a simple change-of-variables formula over $\{w_i\}$ and $N$ as
\begin{align}
    p_W(W | \lambda; p_w) = \sum_{N = 0}^\infty \int \Pi_{i = 1}^N \left[ dw_i \right]\,p(\{w_i\}, N) \,\delta(W - \sum_{i = 1}^N w_i). 
\end{align}
This is the full Compound Poisson Distribution.
We emphasize that it implicitly depends on $\lambda$ and the distribution $p_w$ through the notation $p(W | \lambda; p_w)$.

For general $p_w$, this is intractable, and even worse, we often have limited knowledge of $p_w$ in the first place.
We can, however, make statements about the moments and cumulants of the CPD. 
We may write the characteristic function $\varphi_w$ of $p_w(w)$ and its expansion about zero as
\begin{align}
    \varphi_w(s) &\equiv \bE_{p_w}[e^{isw}] \nonumber \\
    &= \sum_{n = 0}^\infty \frac{(is)^n\expval{w^n}}{n!}.
\end{align}
Then, the characteristic function $\varphi_W$ of the sum-of-weights density $p_W(W)$ is given by
\begin{align}
    {\varphi}_W(s) &\equiv \bE_{p_W}[e^{isW}] \nonumber \\
    &= e^{\lambda(\varphi_w(s) - 1)}.
\end{align}
This relates moments of the original weight distribution, $p_w$, to moments of the sum-of-weights distribution, $p_W$.
We can also compute the cumulant generating function (CGF) as
\begin{align}
     {\rm{CGF}}_W(s) &\equiv \log({\varphi}_W(s)) \nonumber \\
    &= \lambda\left(\sum_{n = 1}^\infty \frac{(is)^n\expval{w^n}}{n!}\right).
\end{align}
Note the sum begins at $n = 1$ rather than $n = 0$.
It is now easy to read off cumulants of $W$ in terms of moments of $w$ as coefficients of the expansion of the CGF:
\begin{align}
    \text{(Mean)}: \kappa_1 &= \lambda \expval{w}; \\
    \text{(Variance)}: \kappa_2 &= \lambda \expval{w^2}; \\
    \text{(Skewness} \times \sigma^3): \kappa_3 &= \lambda \expval{w^3}; \\
    (\text{Cumulant } n): \kappa_n  &= \lambda \expval{w^n} .
\end{align}
These cumulants will aid us in constructing the Scaled Poisson Distribution approximation to the CPD.

The Cut-and-Count analysis, where $w\sim \Theta$, is a special case where the CPD is exactly tractable.
Indeed, the Cut-and-Count reduces to \emph{exactly} a simple Poisson analysis on a reduced dataset.
For background events, let $\epsilon_\bkg \equiv p_w(w = 1)$ be the (true) cut efficiency.
Because $\Theta^n = \Theta$, all moments of $w$, $\expval{w^n}$ are simply $\epsilon_\bkg$, and thus all cumulants of $W$ are simply $\lambda \epsilon_\bkg$, which is characteristic of a Poisson distribution.
Thus, the Cut-and-Count is identical to a Poisson analysis on a reduced dataset with mean $\lambda \epsilon_\bkg$, which is in line with our intuition about performing bump hunts after cuts.

\subsection{The Scaled Poisson Distribution}
\label{app:spd_app}

To approximate the intractable CPD, we use the Scaled Poisson Distribution (SPD), which uses only the first two moments of $p_w$ and is a closer approximation than a simple Gaussian approximation.

The SPD is given by (copied from \Eq{spd} exactly for reference)
\begin{align}
    \log(\SPD)(W | \lambda, \kappa) &= -\frac{\lambda \expval{w}}{\kappa} + \frac{W}{\kappa}\log\left(\frac{\lambda \expval{w}}{\kappa}\right) \nonumber \\ &- \log\Gamma\left(\frac{W}{\kappa } + 1\right) - \log\left(\kappa\right).
    \label{eq:spd2}
\end{align}
where
\begin{align}
    \kappa &\equiv \frac{\kappa_2}{\kappa_1} \nonumber \\
    &= \frac{\expval{w^2}}{\expval{w}}
\end{align}
is the ``Fano factor'' of \Eq{kappa_def}, characterizing the second moment of $p_w$ and the variance of the sum-of-weights $W$.
This is the distribution of a Poisson random variable $W_{\rm Eff} = W/\kappa$ with mean $\lambda_{\rm Eff} = \frac{\lambda \expval{w}}{\kappa}$, hence the name ``Scaled Poisson''.

The SPD only requires knowledge of the first two moments of the underlying weight distribution $p_w$.
In the likelihood, $\lambda$ and $\expval{w}$ only appear in combination.
For our purposes, since $\lambda$ is a parameter derived via fit, $\expval{w}$ may be effectively absorbed into it, leaving only the single constant $\kappa$ of $p_w$ unknown to be profiled.

The first two cumulants of $W$ under the SPD match the first two cumulants of $W$ under the corresponding CPD exactly.
The third cumulant of $W$ under the SPD is
\begin{align}
    \kappa_3 = \lambda \frac{\expval{w^2}^2}{\expval{w}},
\end{align}
which is \emph{not equal} to the CPD third cumulant and is generically an underestimate.
Nevertheless, it is a strictly better estimate than the corresponding Gaussian approximation, whose third cumulant is always zero.
This is our primary motivation for using the SPD throughout this paper.\footnote{Additionally, it only makes sense to have positive weights since likelihood ratios are positive. The SPD is guaranteed to have support only for $W \geq 0$, whereas the Gaussian approximation does not have this guarantee.}

\begin{figure*}
    \centering
    \includegraphics[width=0.99\linewidth]{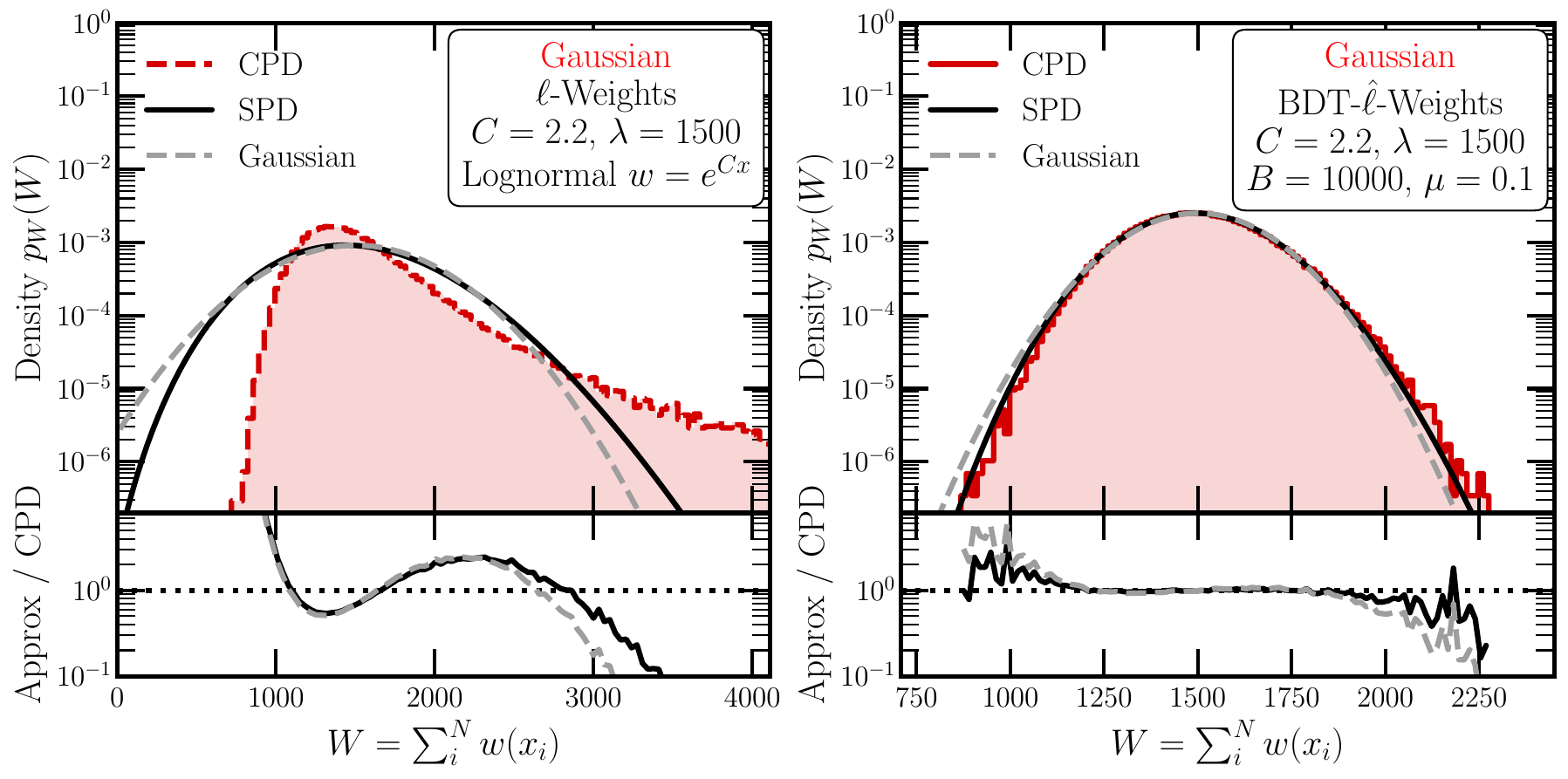}
    \caption{Example of a heavy-tailed CPD distribution (red), corresponding to the sum-of-weights of the $C = 2.2$ Gaussian example on background-only samples (i.e.\ $\log w$ is Gaussian with mean $-C^2/2$ and standard deviation $C$). On the left, we show the sum-of-weights of true God-given $\ell$ distribution, while on the right we show the equivalent for the BDT-$\hat{\ell}$ distribution. The corresponding SPD approximation (black) and Gaussian approximation (gray) are shown. The CPD is estimated via Monte Carlo. Note that the God-given weights are highly skewed, causing the SPD to be a relatively poor approximation, but the BDT derived weights are regulated and well-described by the SPD. }
    \label{fig:cpd_spd_gaussian}
\end{figure*}

If the third moment differs significantly (i.e.\ the weight distribution has a heavy tail), then the SPD may fail to be a good approximation to the CPD. 
In \Fig{cpd_spd_gaussian}, we show a comparison between the SPD and the full CPD.
We show the full CPD distribution (estimated via Monte Carlo) for a heavy-tailed distribution, where $p_x(x)$ is a Gaussian with $\mu = -\frac{C}{2}$ and $\sigma = 1$, and $w(x) = e^{Cx}$, which corresponds to the Gaussian background-only toy used throughout the text.
We choose $C = 2.2$, an example with extremely high skew.
We also show the corresponding Gaussian with identical first two cumulants for comparison.
The SPD is a generically better approximation, both in the bulk and in the tails.
In the left panel, we show the SPD with the God-given $\ell$ weights, and in the right panel, we show BDT derived $\hat{\ell}$ weights.
The BDT acts as a natural regulator, tempering the high skew of the true weights. 
We note, however, that even if the skew is badly approximated, none of our calibrations are ruined in the asymptotic limit --- it merely acquires a larger $\cO (B^{-1/2})$ correction.

\section{Why Weights and not Neyman-Pearson? Robustness}\label{app:np}

Given that we are already making use of the fact that classifiers learn likelihood ratios, why do we bother with weights at all?
Why not skip directly to the most powerful test statistic according to Neyman-Pearson:
the likelihood ratio of the two hypotheses?\footnote{Because our hypotheses are technically compound hypotheses with nuisance parameters, the Neyman-Pearson lemma does not immediately apply, but the profile likelihood ratio nevertheless approaches the most powerful test.}

The reason is that this test statistic's calibration is highly non-robust.
That is, if $\hat{\ell} \neq \ell$ (which always happens in practice!), then the distribution of the test statistic $p(t)$ under the null hypothesis will deviate far from a $\frac{1}{2}\chi^2$. 
Worse, the deviation is $B$ dependent and will \emph{get worse} with $B$~\cite{Cranmer:2015bka}.

To see this, we begin with \Eq{marked_poisson}, which is the full likelihood of a single hypothesis.
The (asymptotically) optimal test statistic to distinguish between the null hypothesis with $\lambda = \lambda_\bkg$ and feature distribution $p_{\bkg}(x)$ from the alternative hypothesis with $\lambda = \lambda_\bkg + \lambda_\sig$ and feature distribution $(1-\mu)p_{\bkg}(x) + \mu p_\sig(x)$ is:
\begin{align}
    t_{\rm NP} &= 2\sum_i \log \left(1-\mu + \mu \,\ell(x_i)\right) + t_{\rm Pois}, \label{eq:full_np_test}
\end{align}
with $\mu$ at its best-fit value.
Here, $t_{\rm Pois}$ is shorthand for the Poissonian-only part of the test, as we are only interested in the first term.

\begin{figure*}[tph]
    \centering
    \includegraphics[width=0.45\linewidth]{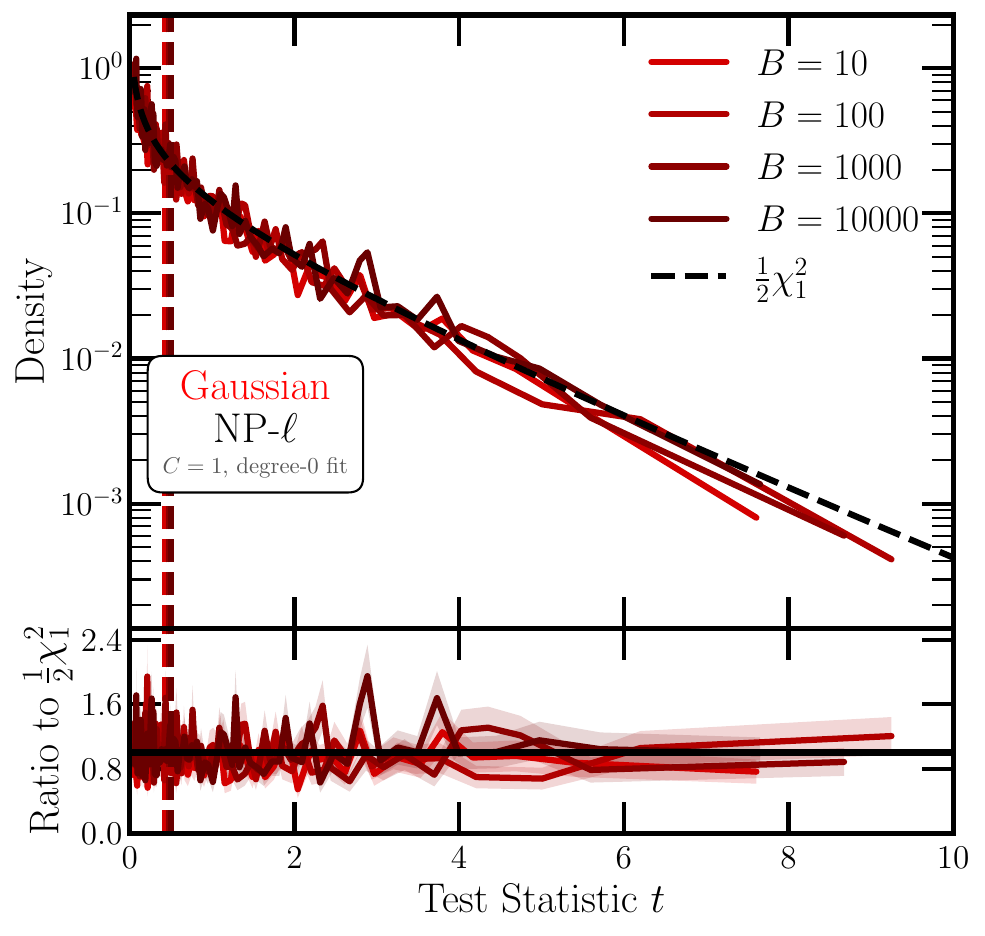}
    \includegraphics[width=0.45\linewidth]{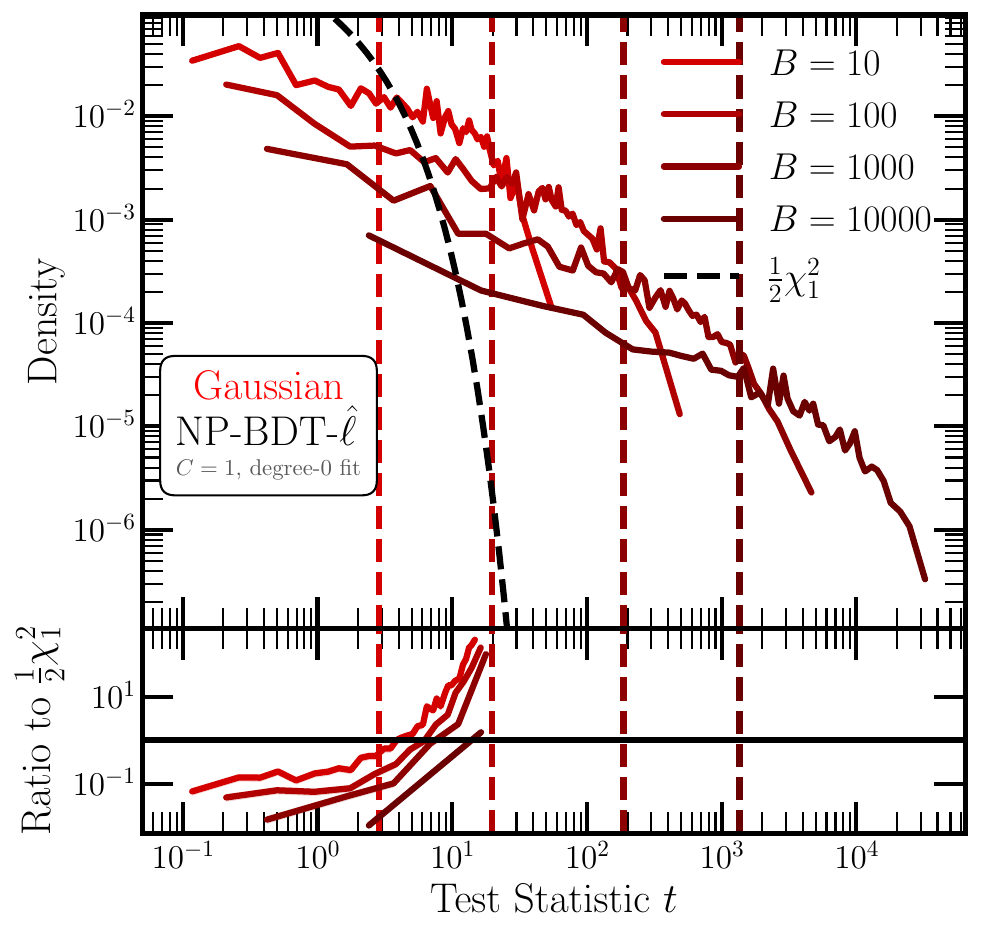}
    \caption{Distribution of the null test statistic for the Neyman-Pearson test (\Eq{full_np_test}) as described in \App{np}, using the true likelihood $\ell$ (left) and a BDT learned likelihood $\hat{\ell}$ (right). For each plot, different true background counts $B$ are shown. The expected $\frac{1}{2}\chi^2$ distribution is shown as a black dashed line, and the mean test statistic is shown as colored vertical dashed lines. Note that the two plots have vastly different axis ranges.}
    \label{fig:np_tests}
\end{figure*}

Wilks' Theorem and its variants promise that as long as the likelihood ratio is not mismodeled --- that is, we know $\ell$ --- the test statistic distribution is guaranteed to be a $\frac{1}{2}\chi^2$.
We see this on the left hand side of \Fig{np_tests}, where this test is shown and is well-calibrated up to $\cO(B^{-\frac{1}{2}})$ corrections for all $B$ on our Gaussian toy.

However, Wilks' theorem breaks badly if the likelihood is misspecified.
Using \Eq{full_np_test} with $\hat{\ell}$ instead of $\ell$ causes the test statistic to be miscalibrated, which can be seen in the right-hand side of \Fig{np_tests}.
Not only does $p(t)$ deviate far from the expected null distribution, but it also does not even do so in a $B$-universal way: the mean of $p(t)$ scales linearly with $B$.

Our weights method completely avoids this misspecification issue. 
While \Eq{full_np_test} \emph{only} works if $\ell$ is actually the true likelihood, the weighted test statistic is always valid regardless of what the weights actually are as long as they are not extremely heavy tailed at finite $B$.
A poor choice of weights only loses power.

\section{Comparison to Standard LHCO studies}
\label{app:standard_lhco}

In this section, we hope to address possible confusions that readers may have when comparing the LHCO power results shown in \Sec{lhco_power_results} with other results in the LHCO anomaly detection literature \cite{Kasieczka:2021xcg, hepmllivingreview}.
We summarize the main differences below:

\begin{enumerate}
    \item The vast majority of the LHCO analyses cite significances for models that are \textit{trained} on some test set with $\mu > 0$, but \textit{tested} on a ``standard test set'' of 320,000 background and 20,000 signal events in the SR which has a signal fraction not generically equal to the training $\mu$. In \Fig{lhco_power}, the significances are shown on a test set with the same $\mu$ as the train set.
    \item In the same vein, such analyses do not account for the fact that given a set of detected data, we will generally have to both train and evaluate networks on that same set, and so we must split the dataset into train and test sets and therefore lose statistics.
    \item The quoted metric is often the maximum of the SIC (\Eq{naive_sic}) taken over all TPRs, which cannot be known a priori. It is rare to see the FPR cutoff corresponding to the maximum SIC be checked for calibration. In our work, we have shown that low FPR cuts can easily lead to uncalibrated test statistics.
\end{enumerate}

\begin{figure}
    \centering
    \includegraphics[width=\linewidth]{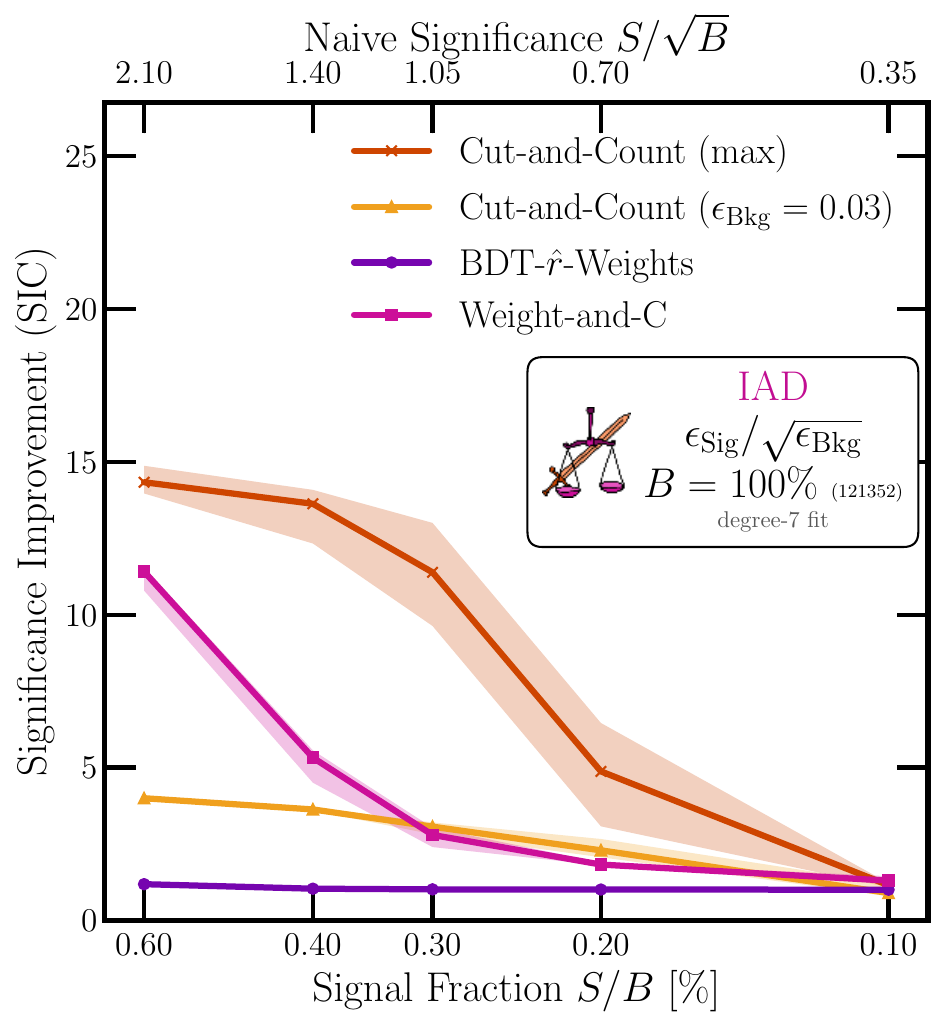}
    \caption{Significance improvement characteristic for a range of signal strengths $\mu$ for the LHCO dataset. We compare significance improvements for \method{} with the BDT-$\hat{\ell}$- and $\hat{r}$ weights- (which are cut-independent), the Cut-and-Count analysis maximized over all cuts $\epsilon_\bkg$, and the Cut-and-Count analysis at $\epsilon_\bkg = 0.03$. Errorbands represent 25-75 percentile spreads across the 10 signal injection bootstraps. Note that while our signal region training data contains 121,352 background events (and some amount of injected signal), the test set is a set of 320k background + 20k signal events.}
    \label{fig:lhco_max_sic}
\end{figure}

In \Fig{lhco_max_sic}, we show maximum SIC (over all $\epsilon_\bkg$'s we consider) and the SIC at $\epsilon_\bkg = 0.03$ (the lowest calibrated cutoff) for the BDT Cut-and-Count tests.
We also provide curves for the BDT-$\hat{\ell}$ and $\hat{r}$ weights using \Eq{si_method}, which is FPR-cut-independent.
Looking at the maximum SIC values in \Fig{lhco_max_sic}, we see that the BDT Cut-and-Count analyses appear to be the most powerful (and we recover maximum SIC values consistent with the literature).
However, if we consider only calibrated FPRs (fixing to $\epsilon_\bkg = 0.03$), the recovered significances for the BDT Cut-and-Count analysis are much lower and are outperformed by the BDT-$\hat{\ell}$ test for all signal strengths.

We hope that this plot is useful for contextualizing our LHCO results, and in particular that it provides a convincing example of why maximum SIC should not be used as the only evaluation metric when introducing new bump hunting techniques.

\section{Toy Experiments Supplementary Plots}

\subsection{Calibration}
\label{app:toy_calib_plot_dump}

\begin{figure*}
    \centering
    \includegraphics[width=0.85\linewidth]{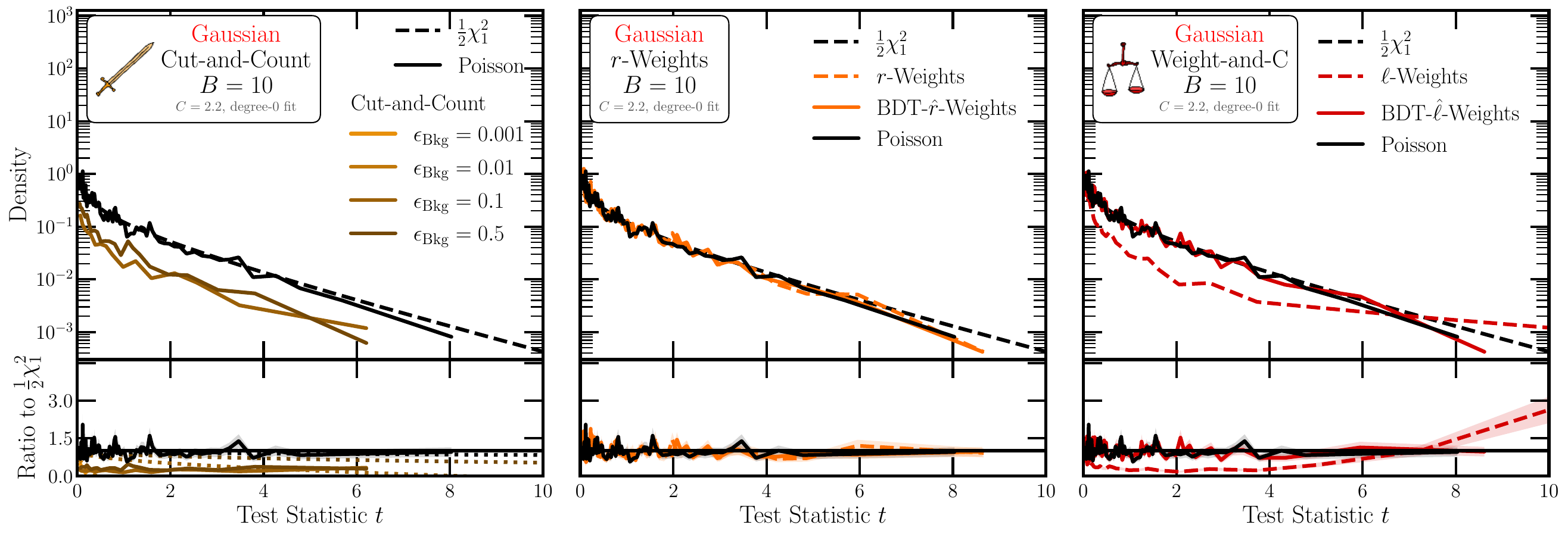}
    \includegraphics[width=0.85\linewidth]{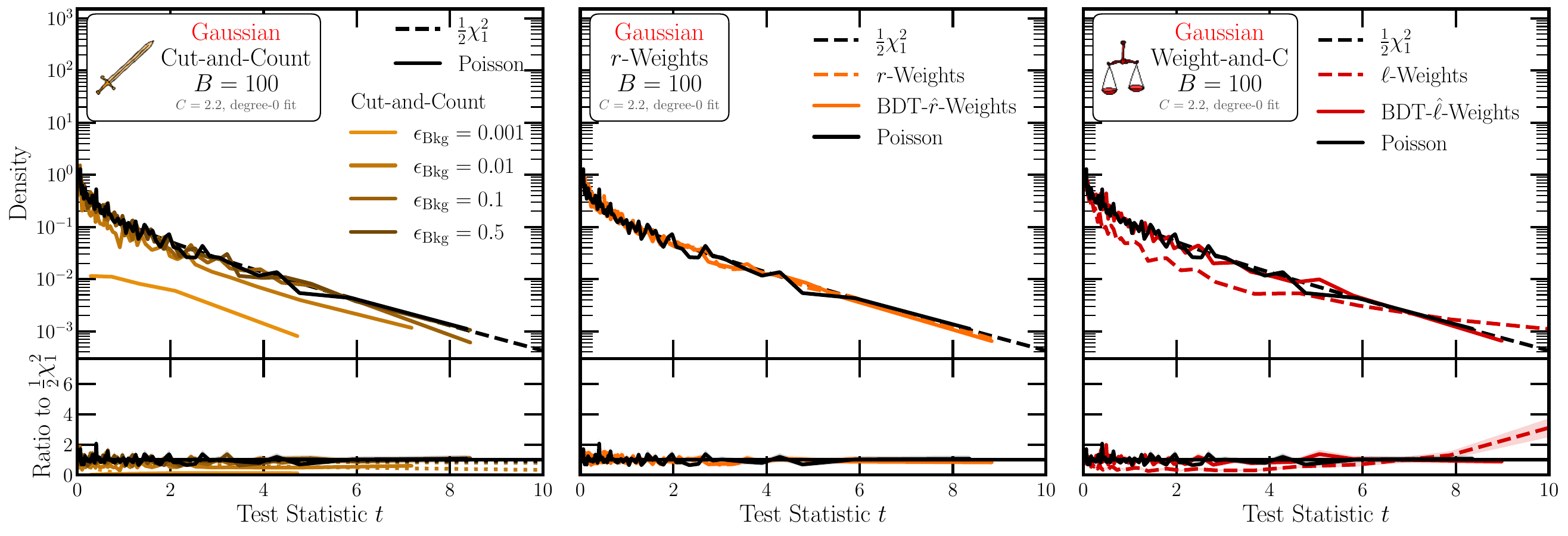}
    \includegraphics[width=0.85\linewidth]{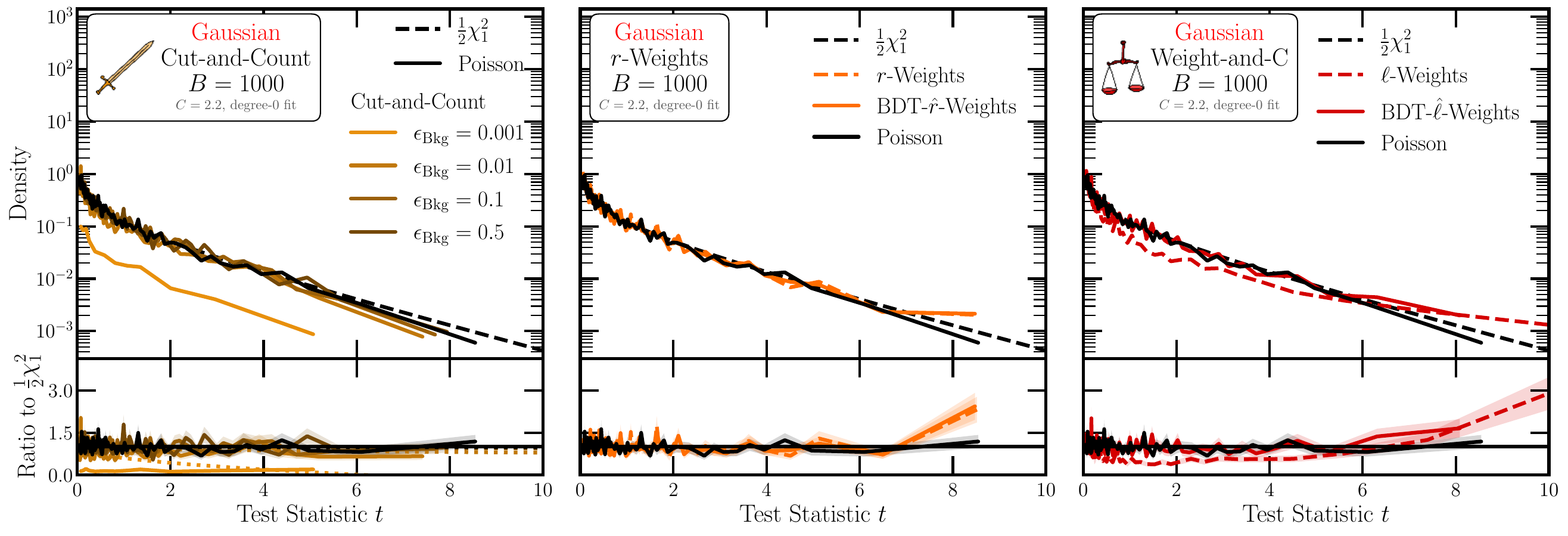}
    \includegraphics[width=0.85\linewidth]{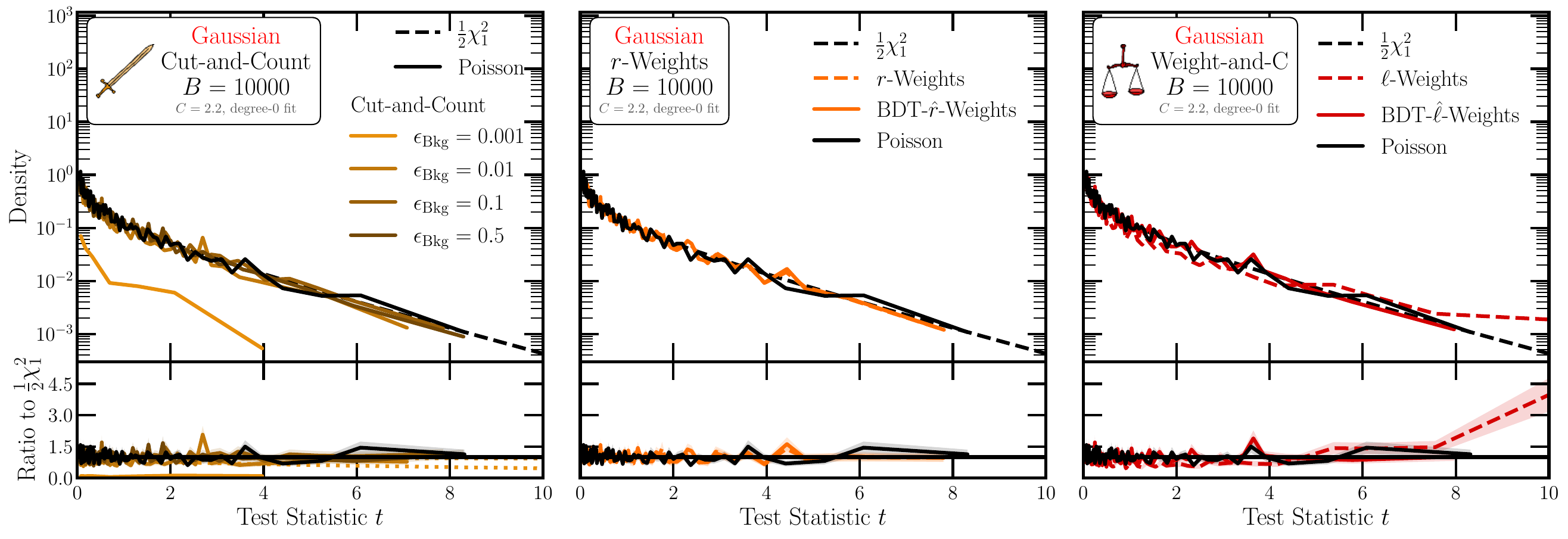}
    \caption{Test statistic $t$ distribution for the {\color{red}\textbf{Gaussian Features}} toys with $C = 2.2$ for \emph{no signal} (the null distribution). Each row has progressively more background events: $B = 10, 100, 1000,$ and $10000$. The left column shows the power for the Cut-and-Count analyses at various False Positive Rates $\epsilon_\bkg$. The middle and right columns show the $r$-weights and $\ell$-weights analyses respectively, with the idealized weights (dashed), BDT derived weights (solid), and the asymptotically-expected $\frac{1}{2}\chi^2_1$ distribution (black dashed).}
    \label{fig:Gaussian_veryhighC_null}
\end{figure*}

\begin{figure*}
    \centering
    \includegraphics[width=0.85\linewidth]{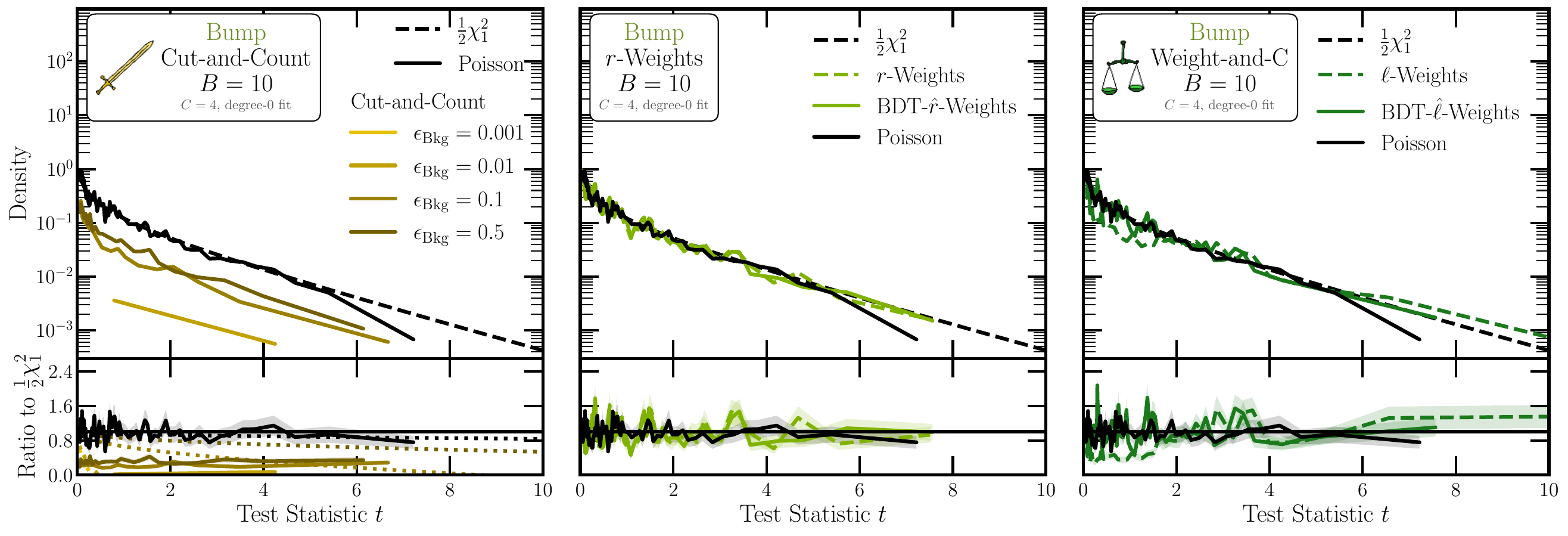}
    \includegraphics[width=0.85\linewidth]{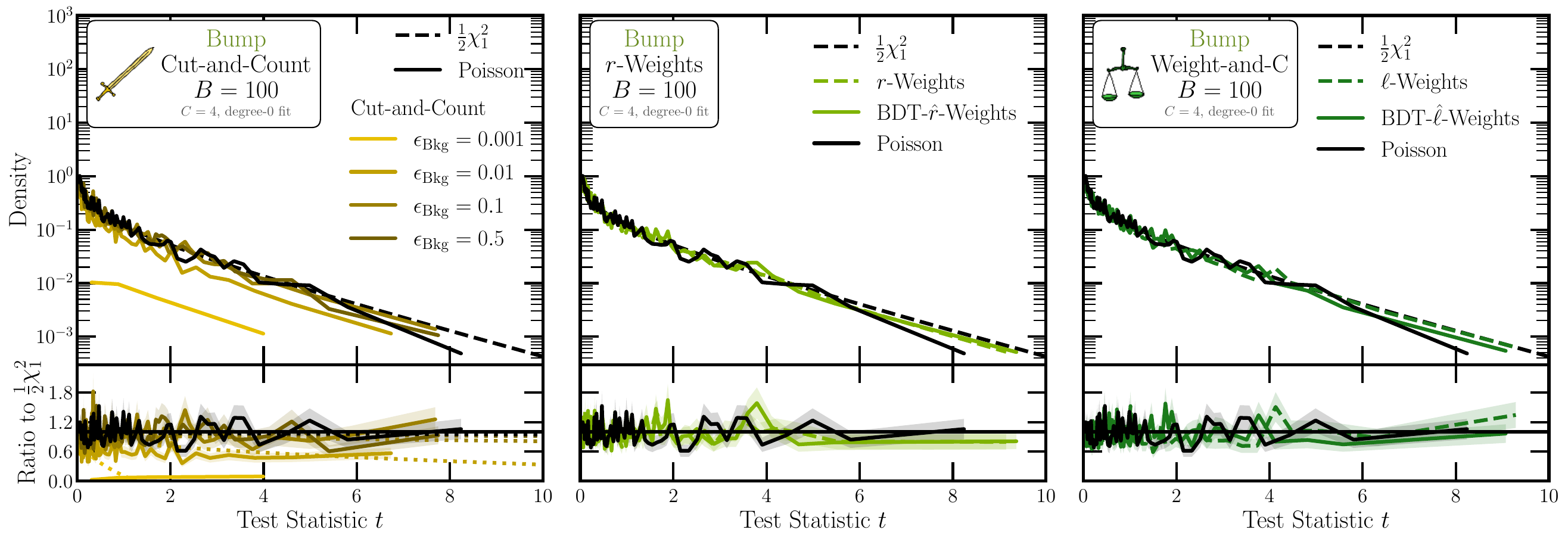}
    \includegraphics[width=0.85\linewidth]{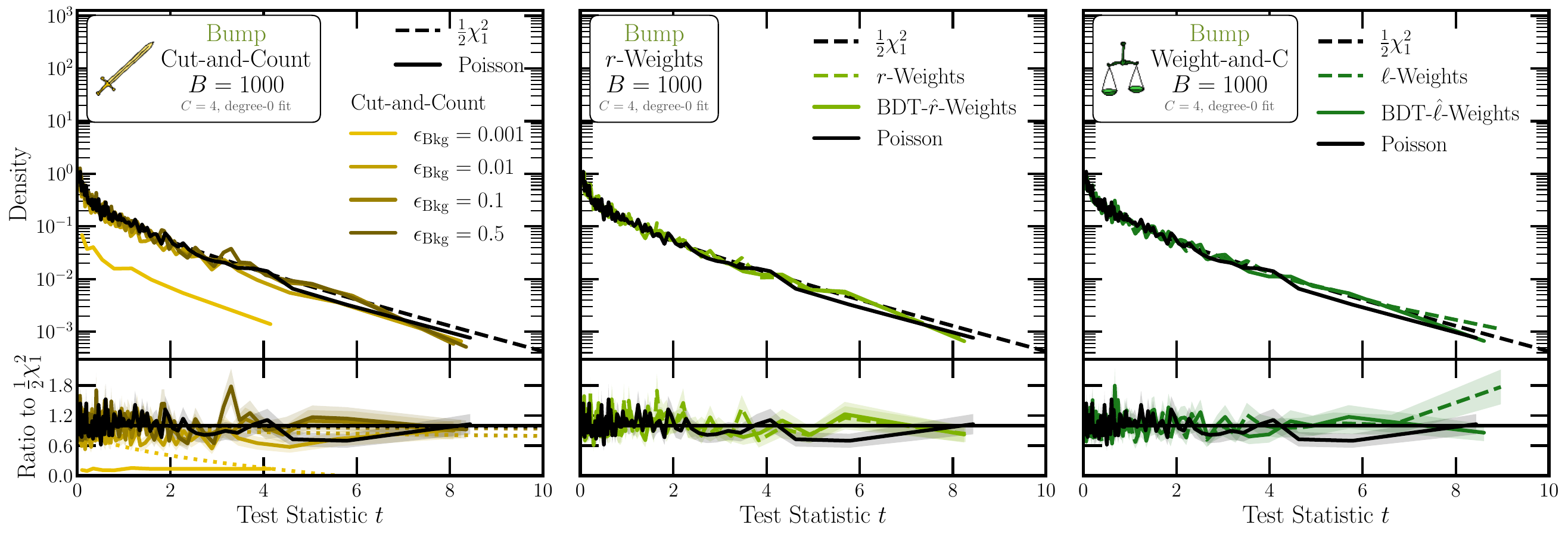}
    \includegraphics[width=0.85\linewidth]{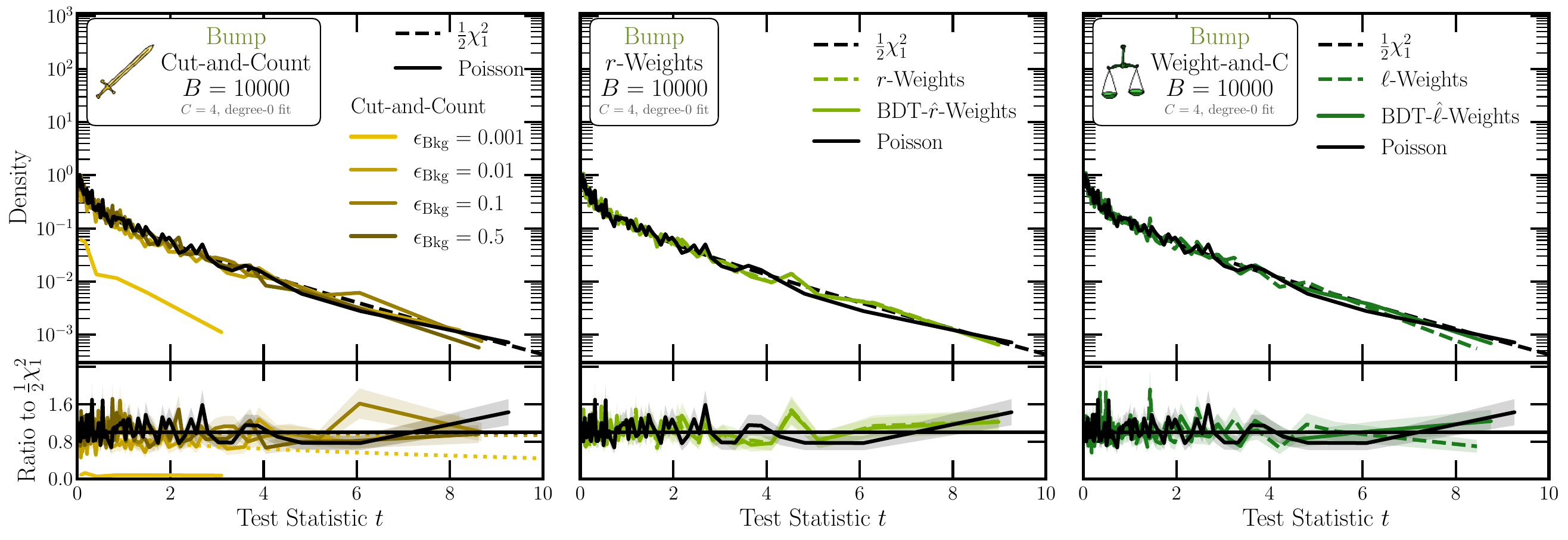}
    \caption{Test statistic $t$ distribution for the \textbf{\color{Green}Bump Features} toys with $C = 4$ for \emph{no signal} (the null distribution). Each row has progressively more background events: $B = 10, 100, 1000,$ and $10000$. The left column shows the power for the Cut-and-Count analyses at various False Positive Rates $\epsilon_\bkg$. The middle and right columns show the $r$-weights and $\ell$-weights analyses respectively, with the idealized weights (dashed), BDT derived weights (solid), and the asymptotically-expected $\frac{1}{2}\chi^2_1$ distribution (black dashed).}
    \label{fig:bump_veryhighC_null}
\end{figure*}

\begin{figure*}
    \centering
    \includegraphics[width=0.85\linewidth]{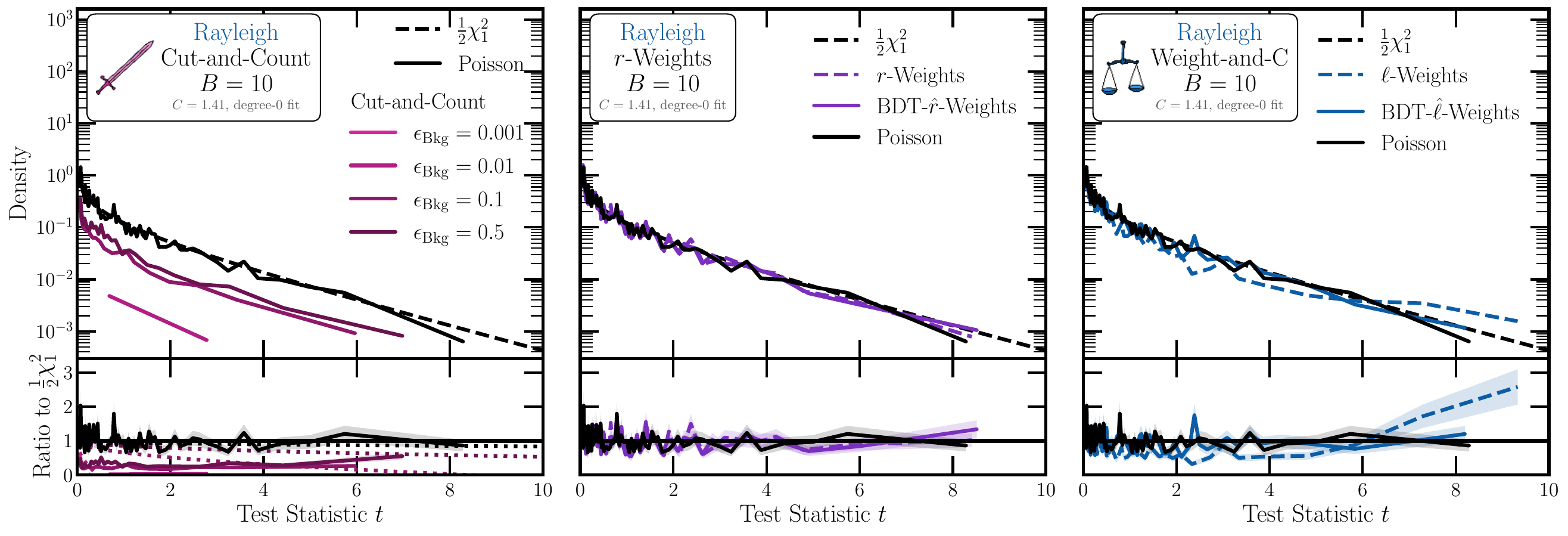}
    \includegraphics[width=0.85\linewidth]{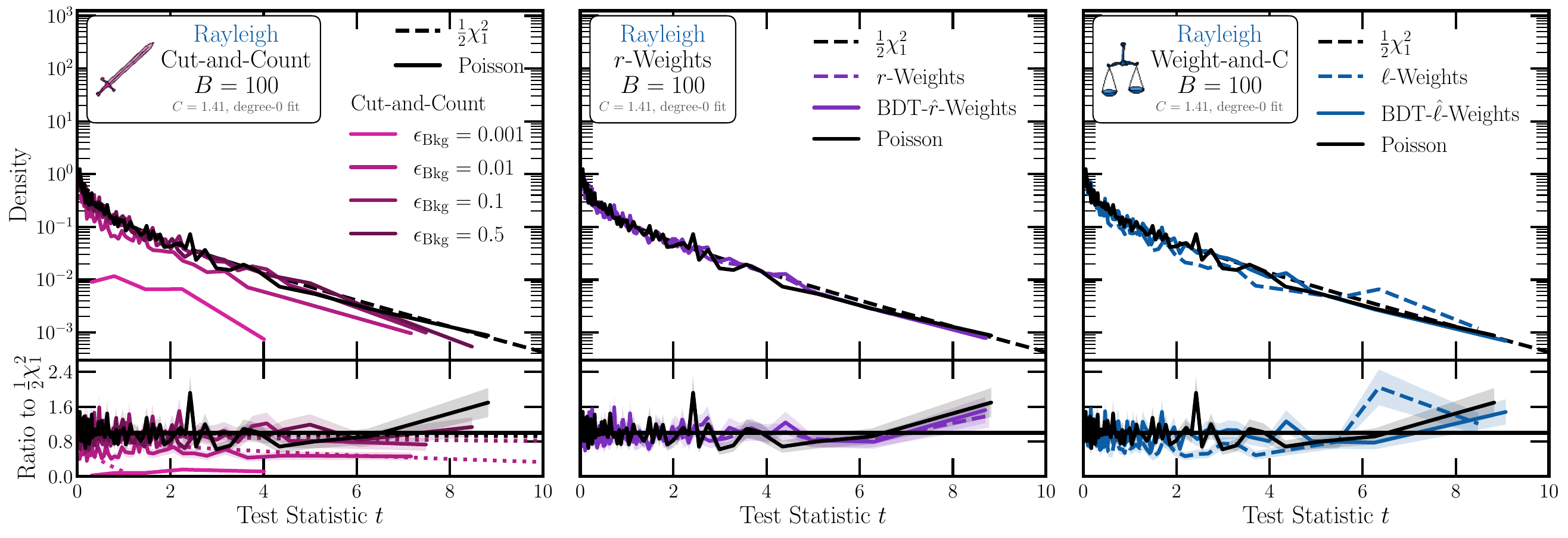}
    \includegraphics[width=0.85\linewidth]{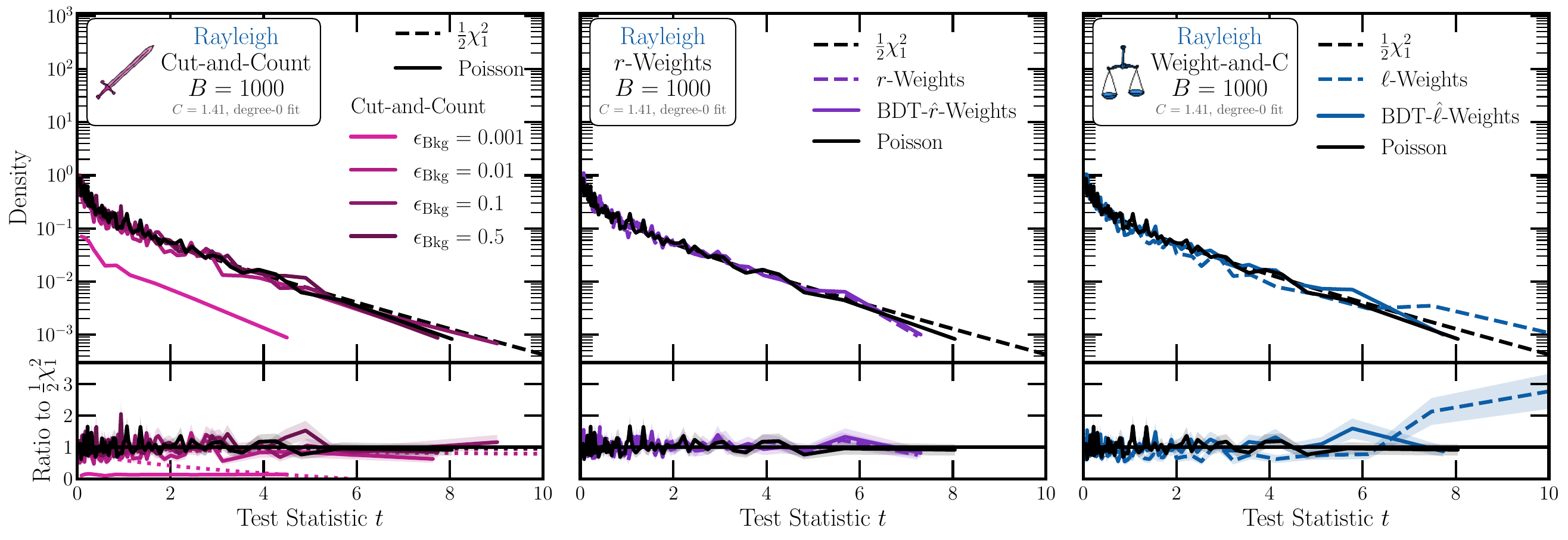}
    \includegraphics[width=0.85\linewidth]{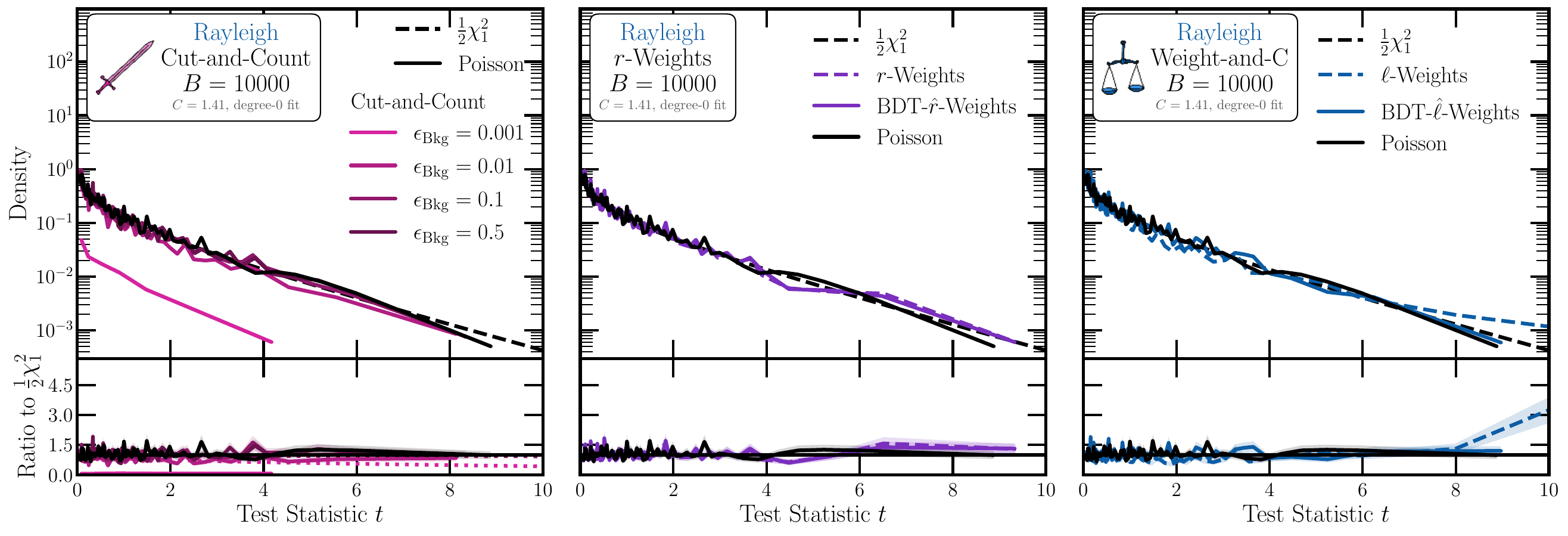}
    \caption{Test statistic $t$ distribution for the \textbf{\color{blue}Rayleigh Features} toys with $C = 1.41$ for \emph{no signal} (the null distribution). Each row has progressively more background events: $B = 10, 100, 1000,$ and $10000$. The left column shows the power for the Cut-and-Count analyses at various False Positive Rates $\epsilon_\bkg$. The middle and right columns show the $r$-weights and $\ell$-weights analyses respectively, with the idealized weights (dashed), BDT derived weights (solid), and the asymptotically-expected $\frac{1}{2}\chi^2_1$ distribution (black dashed).}
    \label{fig:Rayleigh_veryhighC_null}
\end{figure*}

In this section, we provide supplementary plots to the toy dataset calibration study done in \Sec{toy_calibration}.
For each of the toy signal and background models, we show histograms of the test statistic over 5000 null pseudoexperiments. 
We also show the histograms for a Poisson analysis, and we provide the curves for a $\frac{1}{2}\chi^2$ distribution as the target for a calibrated test.
Each row corresponds to a different mean number of background events in the SR; each column corresponds to a different set of tests (Cut-and-Count, $r$-weights and variations, $\ell$-weights and variations).
Results for the Gaussian signal are shown in \Fig{Gaussian_veryhighC_null}, results for the Bump signal are shown in \Fig{bump_veryhighC_null}, and results for the Rayleigh signal are shown in \Fig{Rayleigh_veryhighC_null}.

\subsection{Significance}
\label{app:toy_power_plot_dump}

\begin{figure*}
    \centering
    \includegraphics[width=0.85\linewidth]{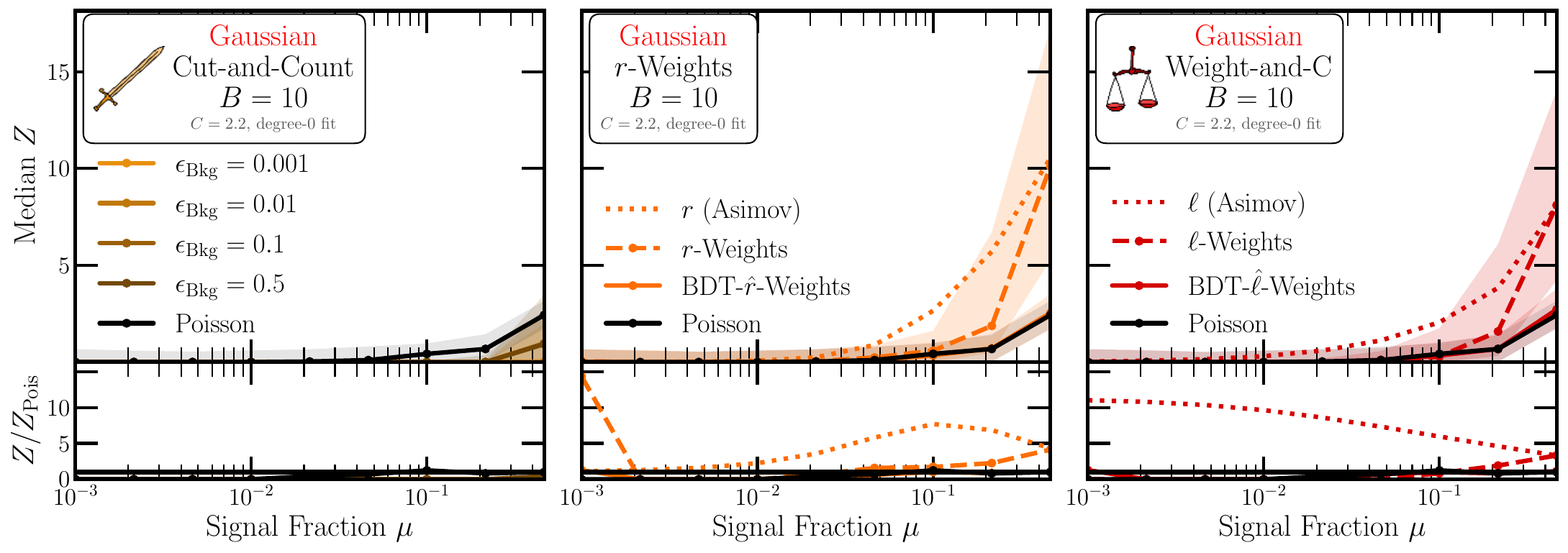}
    \includegraphics[width=0.85\linewidth]{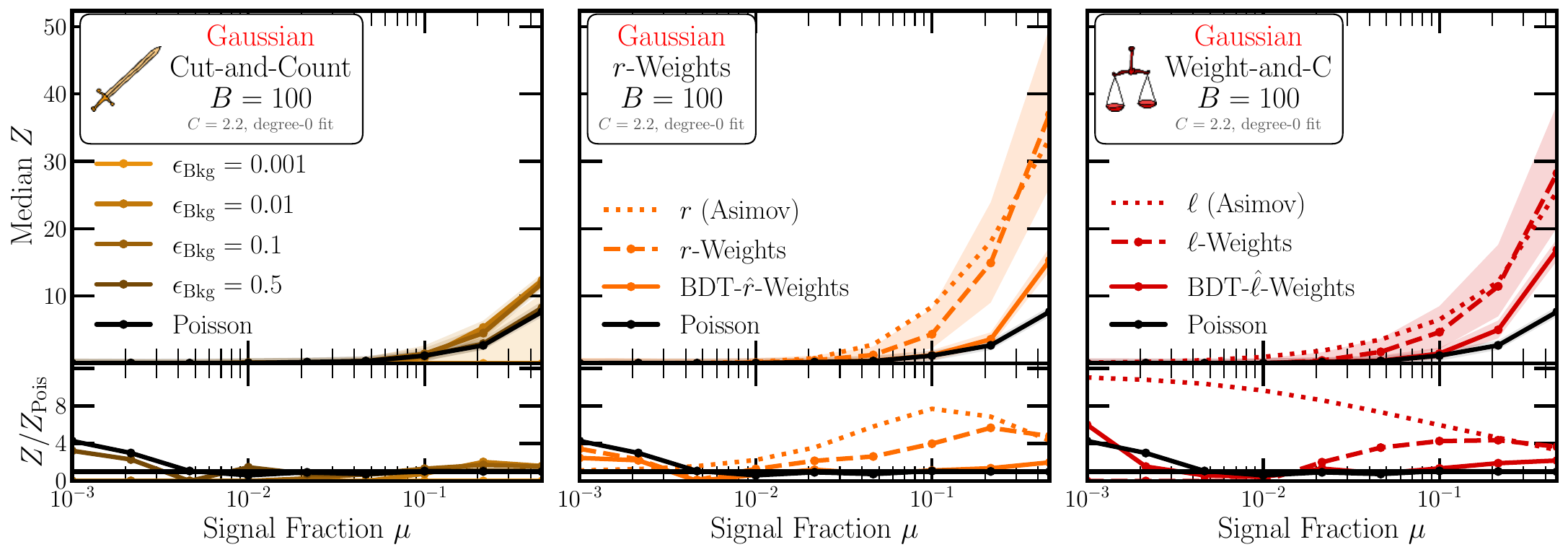}
    \includegraphics[width=0.85\linewidth]{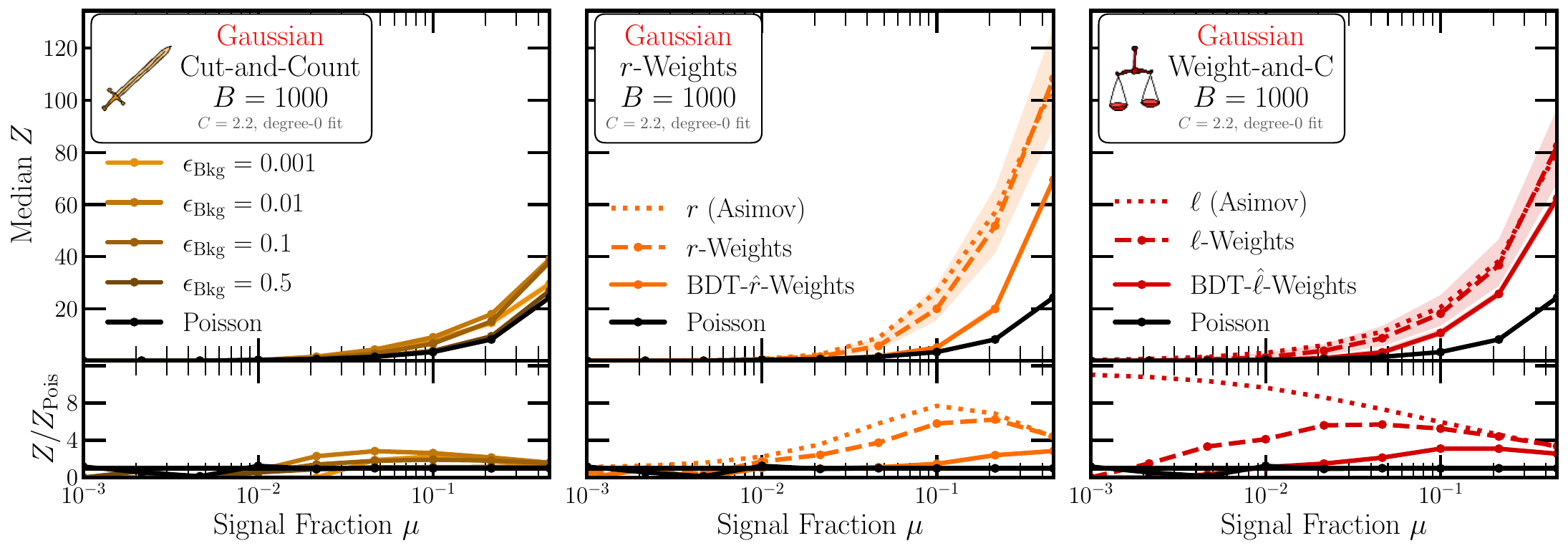}
    \includegraphics[width=0.85\linewidth]{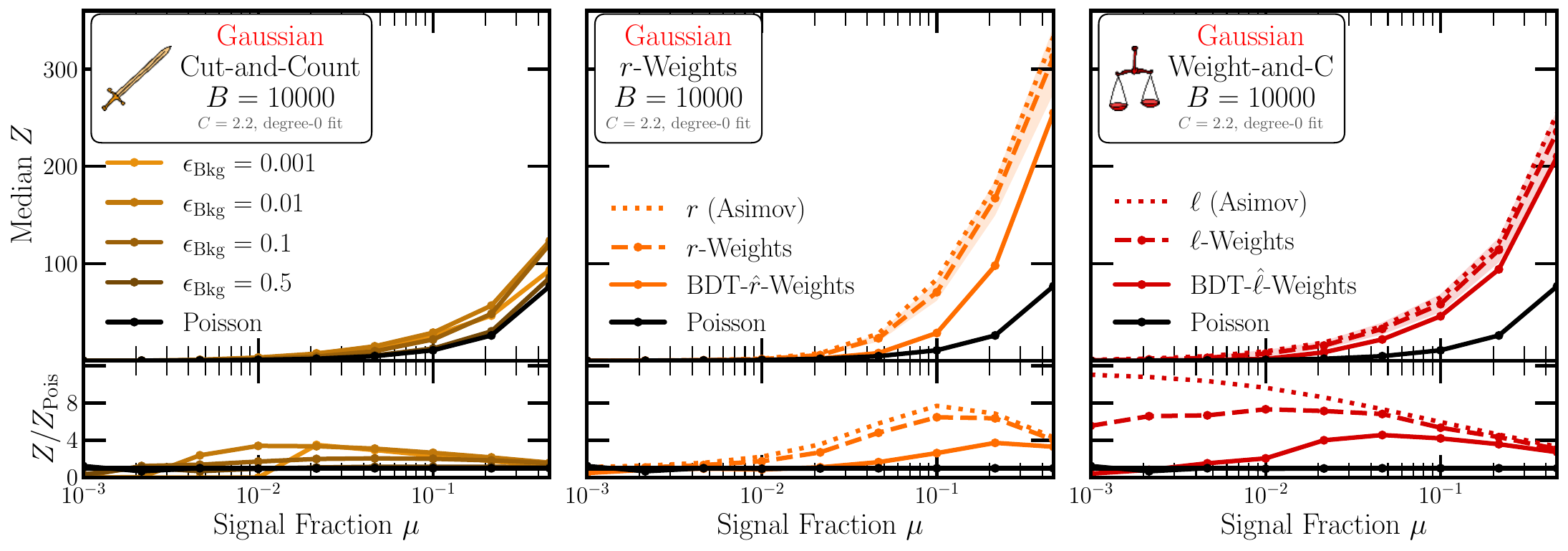}
    \caption{Sensitivity ($Z = \sqrt{t}$) for the {\color{red}\textbf{Gaussian Features}} toys with $C = 2.2$ as a function of the signal fraction $\mu$. Each row has progressively more background events: $B = 10, 100, 1000,$ and $10000$. The left column shows the power for the Cut-and-Count analyses at various False Positive Rates $\epsilon_\bkg$. The middle and right columns show the $r$-weights and $\ell$-weights analyses respectively, with the idealized weights (dashed), BDT derived weights (solid), and theoretical asymptotic predictions (dotted).}
    \label{fig:Gaussian_veryhighC_power}
\end{figure*}

\begin{figure*}
    \centering
    \includegraphics[width=0.85\linewidth]{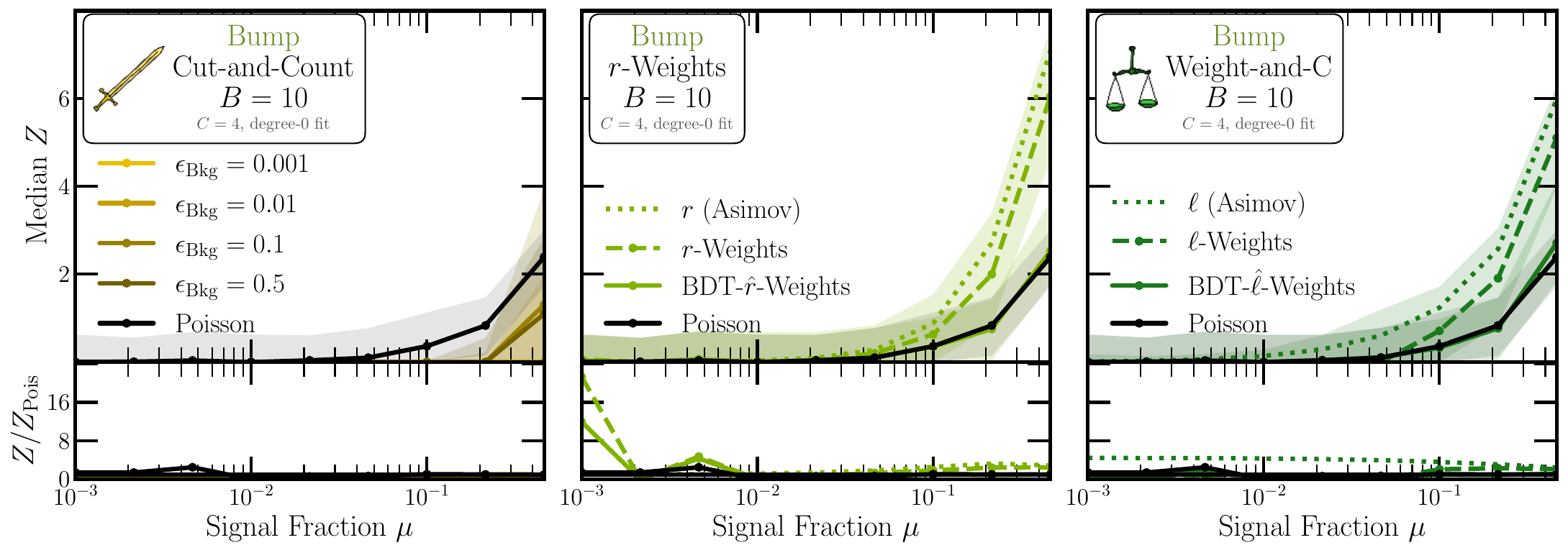}
    \includegraphics[width=0.85\linewidth]{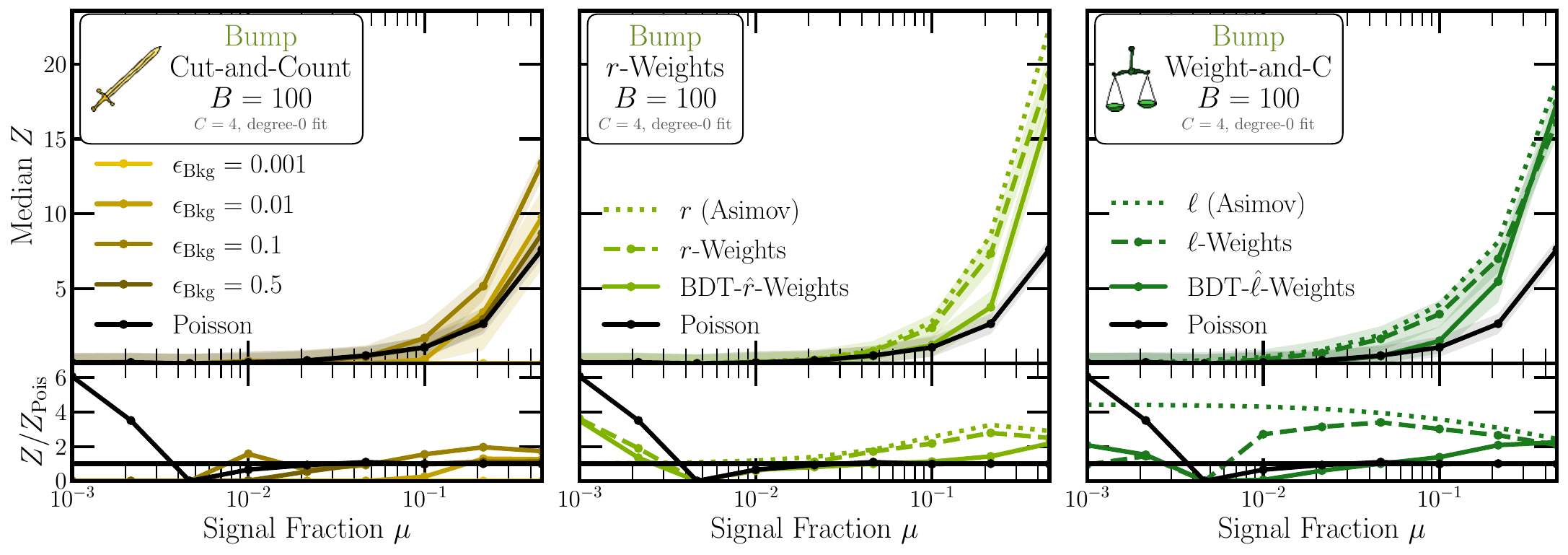}
    \includegraphics[width=0.85\linewidth]{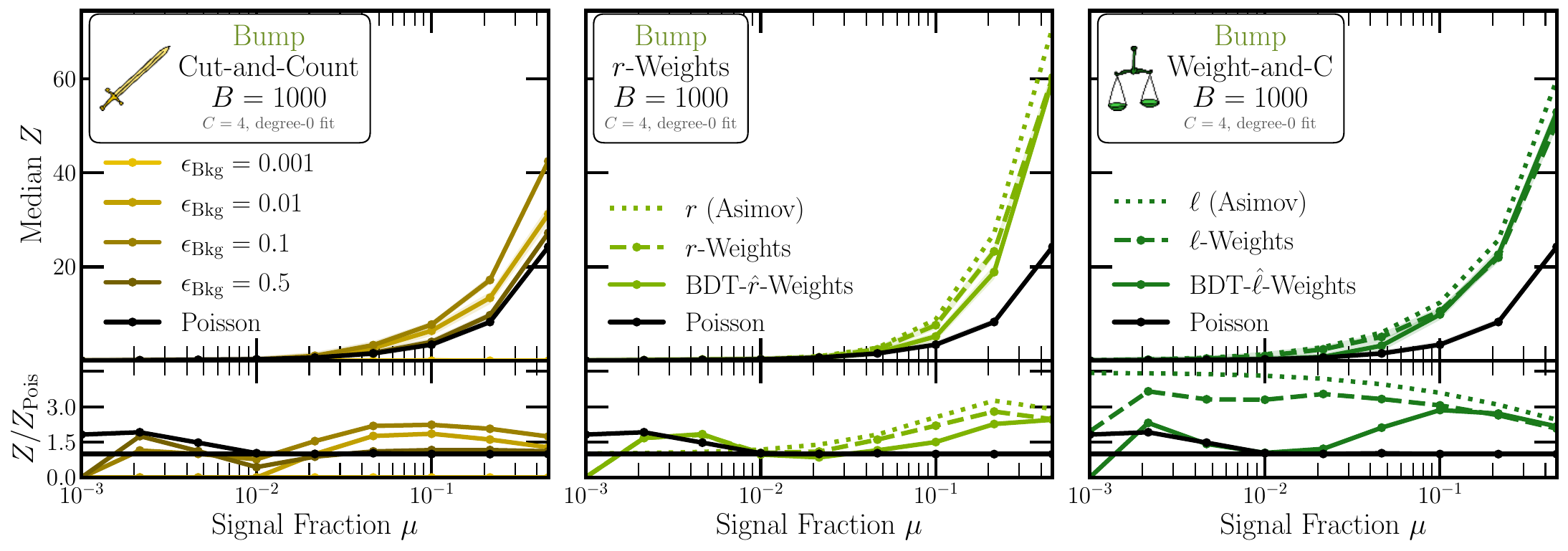}
    \includegraphics[width=0.85\linewidth]{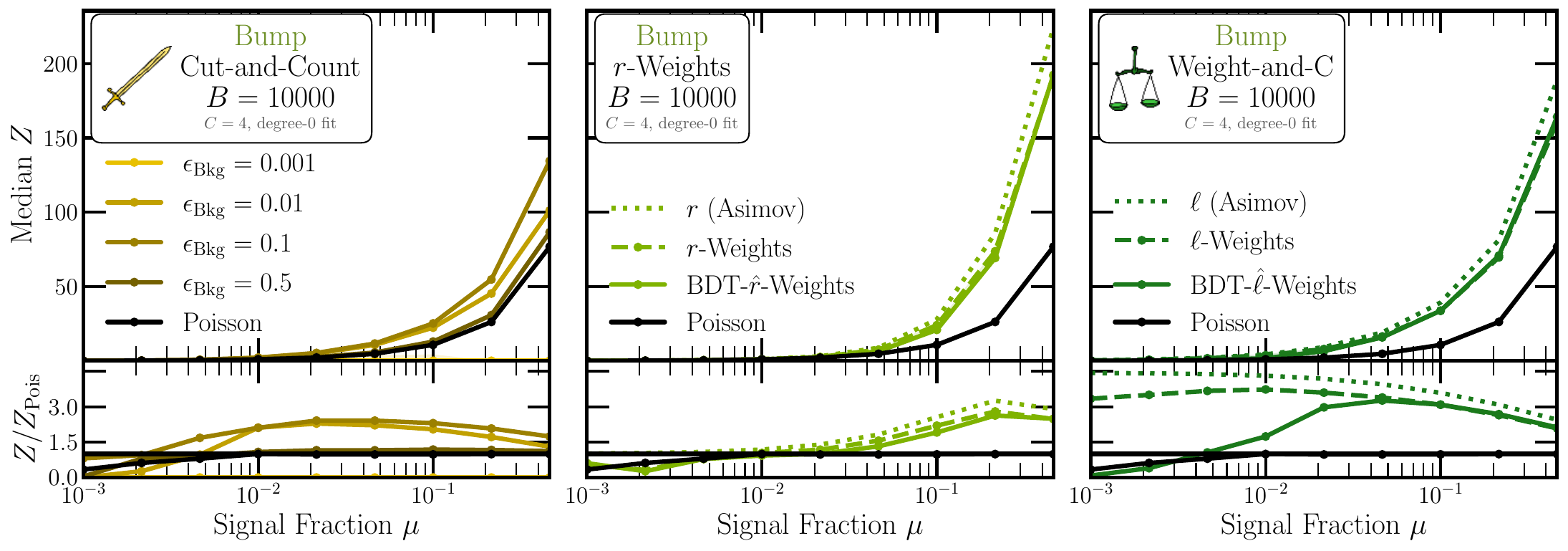}
    \caption{Sensitivity ($Z = \sqrt{t}$) for the \textbf{\color{Green}Bump Features} toys with $C = 4$ as a function of the signal fraction $\mu$. Each row has progressively more background events: $B = 10, 100, 1000,$ and $10000$. The left column shows the power for the Cut-and-Count analyses at various False Positive Rates $\epsilon_\bkg$. The middle and right columns show the $r$-weights and $\ell$-weights analyses respectively, with the idealized weights (dashed), BDT derived weights (solid), and theoretical asymptotic predictions (dotted).}
    \label{fig:bump_veryhighC_power}
\end{figure*}

\begin{figure*}
    \centering
    \includegraphics[width=0.85\linewidth]{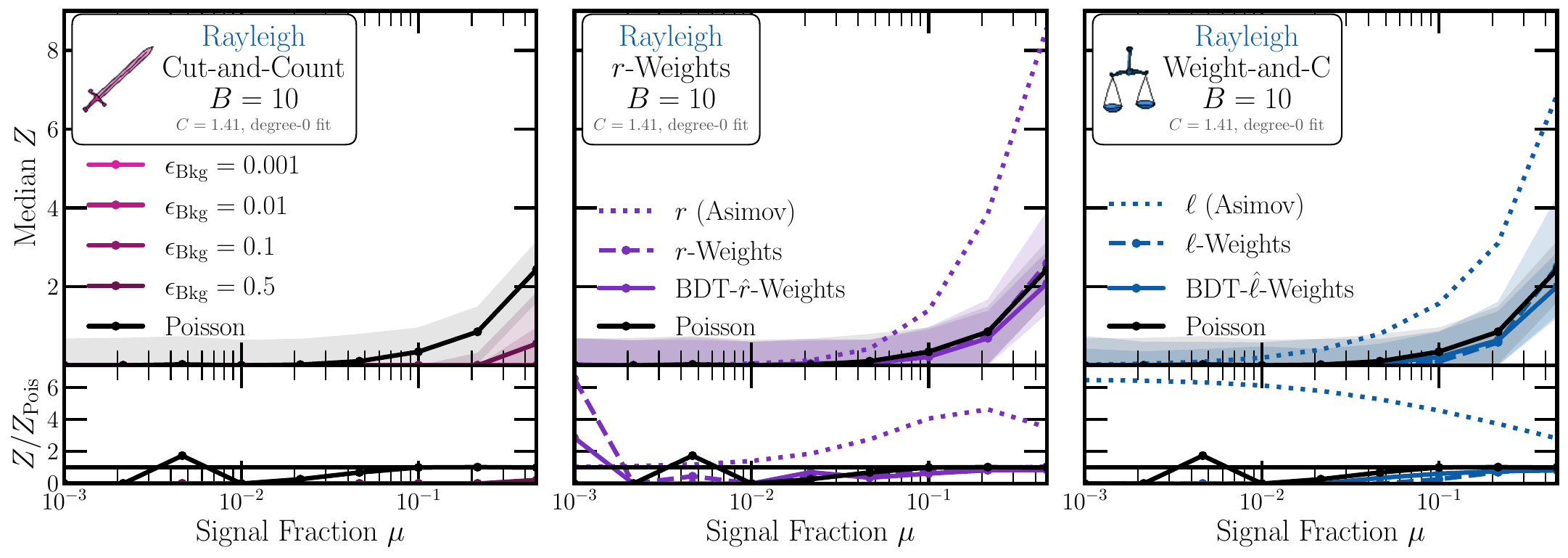}
    \includegraphics[width=0.85\linewidth]{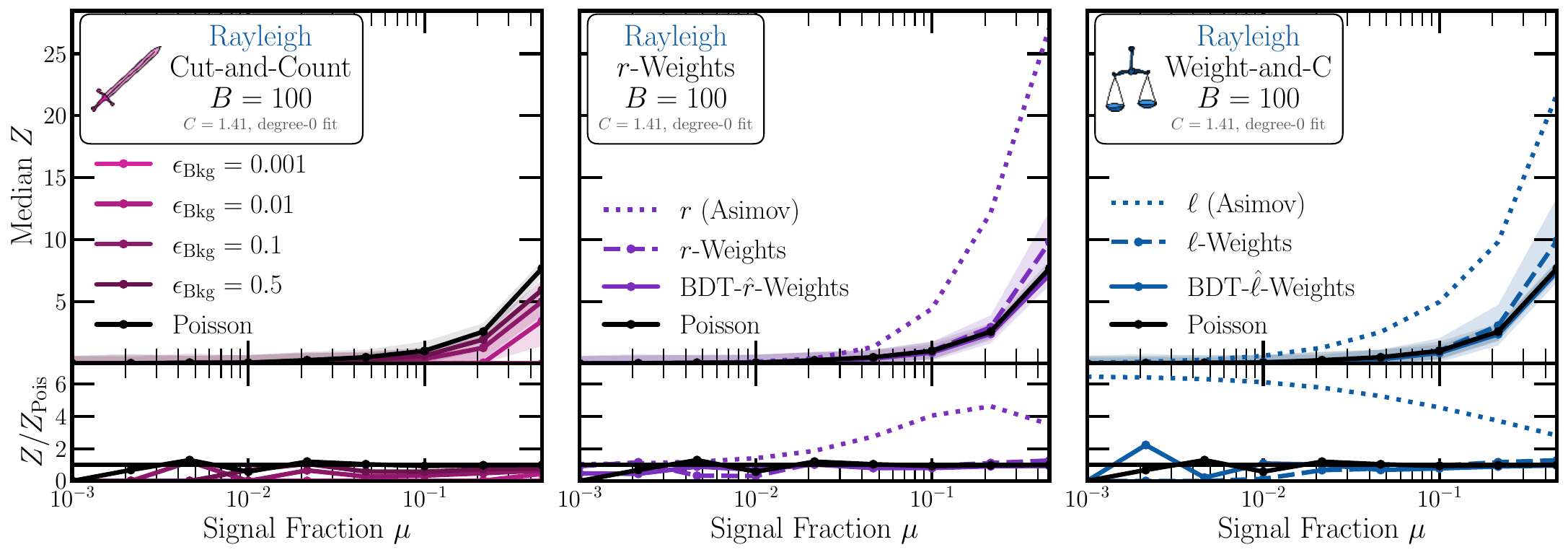}
    \includegraphics[width=0.85\linewidth]{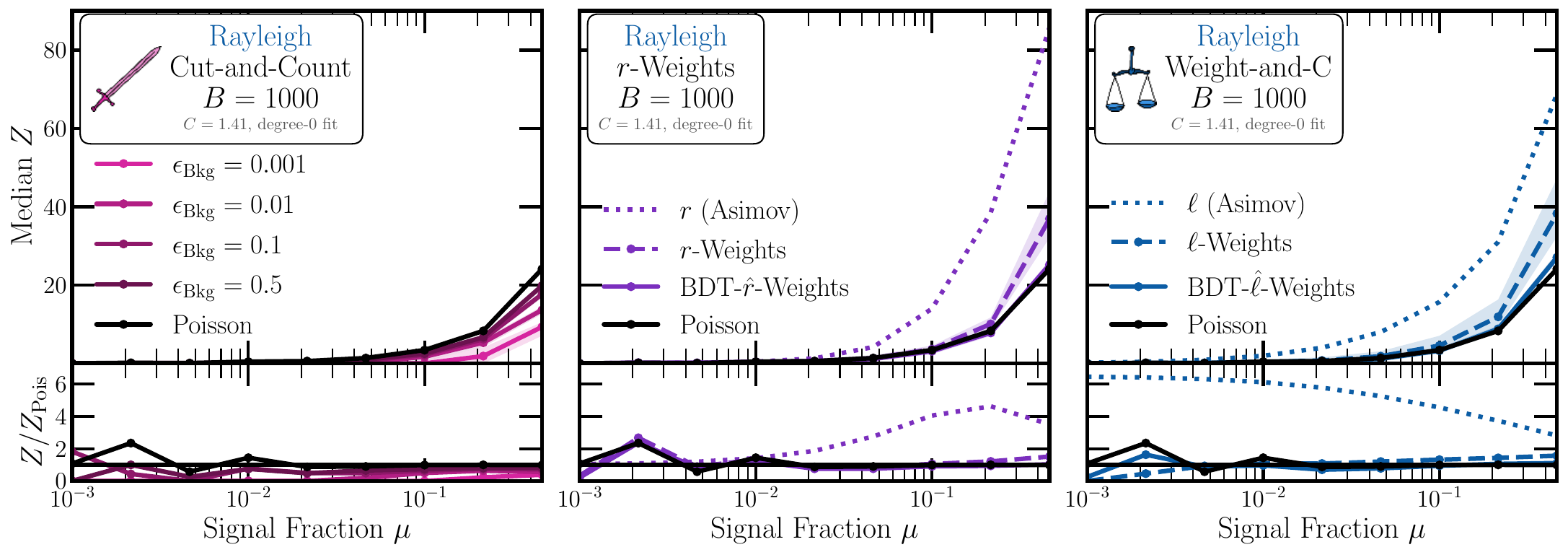}
    \includegraphics[width=0.85\linewidth]{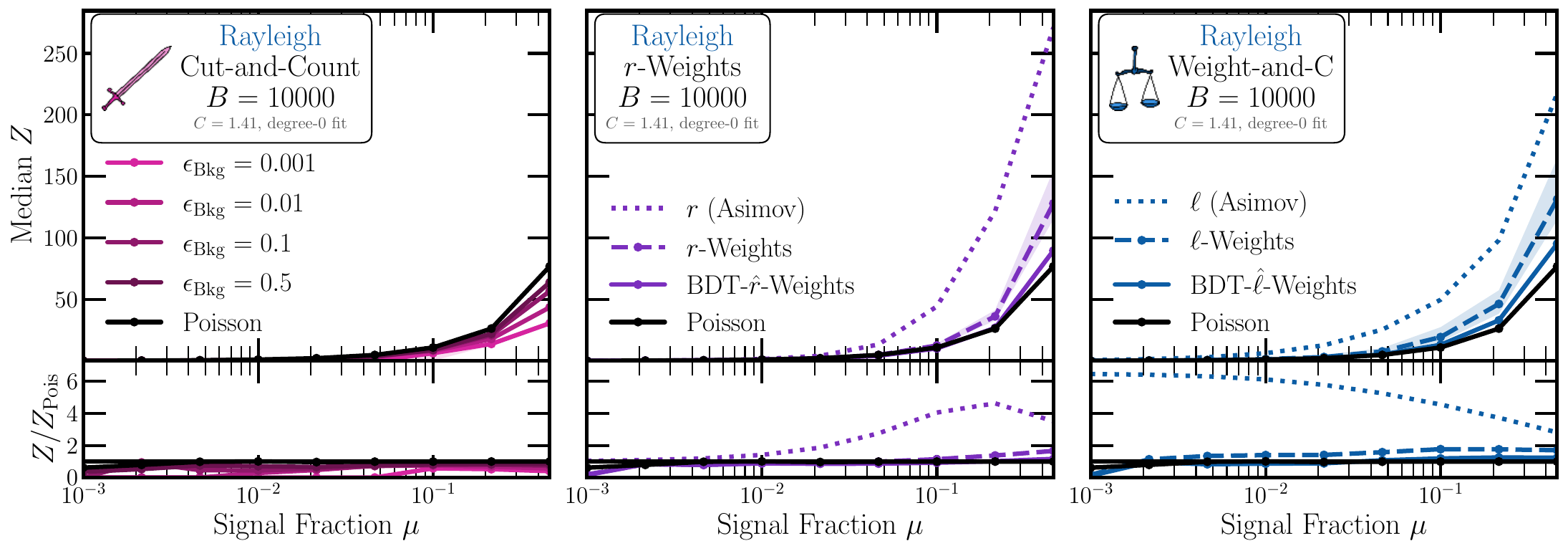}
    \caption{Sensitivity ($Z = \sqrt{t}$) for the \textbf{\color{blue}Rayleigh Features} toys with $C = 1.41$ as a function of the signal fraction $\mu$. Each row has progressively more background events: $B = 10, 100, 1000,$ and $10000$. The left column shows the power for the Cut-and-Count analyses at various False Positive Rates $\epsilon_\bkg$. The middle and right columns show the $r$-weights and $\ell$-weights analyses respectively, with the idealized weights (dashed), BDT derived weights (solid), and theoretical predictions asymptotic (dotted).}
    \label{fig:Rayleigh_veryhighC_power}
\end{figure*}

In this section, we provide supplementary plots to the toy dataset significance study done in \Sec{toy_power}.
For each of the toy signal and background models, we show the median significance Z as a function of signal injection $\mu$ in the SR, over 500 pseudoexperiments.
We also show the histograms for a Poisson analysis.
Each row corresponds to a different mean number of background events in the SR; each column corresponds to a different set of tests (Cut-and-Count, $r$-weights and variations, $\ell$-weights and variations).
Results for the Gaussian signal are shown in \Fig{Gaussian_veryhighC_power}, results for the Bump signal are shown in \Fig{bump_veryhighC_power}, and results for the Rayleigh signal are shown in \Fig{Rayleigh_veryhighC_power}.

\clearpage

\bibliography{myrefs,HEPML}

\end{document}